\newcommand{\wgroot}{}
\IfFileExists{WG 2027/socg-lipics-v2021.cls}{\renewcommand{\wgroot}{WG 2027/}}{}
\makeatletter
\edef\input@path{{\wgroot}}
\makeatother
\ifdefined\wganonymous
  \PassOptionsToClass{anonymous}{socg-lipics-v2021}
\else
  \PassOptionsToClass{nolineno}{socg-lipics-v2021}
\fi
\documentclass[a4paper,UKenglish,cleveref,autoref,thm-restate]{socg-lipics-v2021}
\hideLIPIcs
\title{Telephone Broadcast on Split and Interval Graphs}
\titlerunning{Telephone Broadcast on Split and Interval Graphs}
\author{Souvik Saha}
  {Chennai Mathematical Institute, Chennai, India}
  {souviksaha41@gmail.com}{https://orcid.org/0000-0001-8322-0639}{}
\author{Prafullkumar Tale}
  {Department of Mathematics, Indian Institute of Science Education and Research, Pune, India}
  {prafullkumar@iiserpune.ac.in}{https://orcid.org/0000-0001-9753-0523}{}
\authorrunning{S. Saha and P. Tale}
\Copyright{Souvik Saha and Prafullkumar Tale}
\funding{Souvik Saha acknowledges support from the Anusandhan National Research
  Foundation (ANRF), Government of India, through the National Post Doctoral
  Fellowship (N-PDF), File No.~PDF/2026/005409.}
\usepackage{amsmath}
\usepackage{amssymb}
\usepackage{xspace}
\usepackage{graphicx}
\usepackage{float}
\usepackage{needspace}
\usepackage{placeins}
\usepackage[svgnames]{xcolor} % loaded before tikz to avoid an option clash
\usepackage{tikz}
\usetikzlibrary{positioning,arrows.meta,fit,backgrounds}
\providecommand{\NP}{\textsf{NP}}
\usepackage{algorithm}
\usepackage{algpseudocode}
\algrenewcommand\algorithmicrequire{\textbf{Input:}}
\algrenewcommand\algorithmicensure{\textbf{Output:}}

\newcommand{\vect}[1]{\boldsymbol{#1}}
\newcommand{\bt}{\mathsf{b}}
\newcommand{\TB}{\textnormal{\textsc{Telephone Broadcast}}\xspace}

\newcommand{\calT}{\mathcal{T}}

\newcommand{\yes}{\textnormal{\textsc{Yes}}}

\newcommand{\defproblem}[3]{%
  \par\smallskip\noindent #1\par\nobreak
  \noindent\textbf{Input.} #2\par\nobreak
  \noindent\textbf{Question.} #3\par\smallskip
}

\ExplSyntaxOn
\ior_new:N \g_wg_bib_in
\iow_new:N \g_wg_bib_out
\newcommand{\wgBibliography}{
  \tl_if_empty:NTF \wgroot
    { \bibliography{references} }
    {
      \ior_open:Nn \g_wg_bib_in { \wgroot references.bib }
      \iow_open:Nn \g_wg_bib_out { wg2027-references.bib }
      \ior_str_map_inline:Nn \g_wg_bib_in
        { \iow_now:Nn \g_wg_bib_out {##1} }
      \ior_close:N \g_wg_bib_in
      \iow_close:N \g_wg_bib_out
      \bibliography{wg2027-references}
    }
}
\ExplSyntaxOff

\begin{document}
\raggedbottom
\maketitle
\begin{abstract}
% !TEX root = ./main.tex
In the \TB\ problem, the input consists of an undirected connected graph
$G$ on $n$ vertices, a designated vertex $s$, called the source, and a
nonnegative integer $t$. The goal is to determine whether a message initially known
only to the source $s$ can be broadcast to all vertices of $G$ within
$t$ rounds. In each round, every informed vertex may call at most one
uninformed neighbour.

Jansen and M{\"u}ller (TCS 1995) proved that \TB\ is \NP-complete on
chordal graphs. Does this hardness persist on split graphs and interval
graphs, two classical subclasses of chordal graphs?

On split graphs, Jansen and M{\"u}ller also studied the multiple-source
variant, in which a prescribed set of vertices is initially informed.
They proved that even deciding whether two rounds suffice is \NP-complete.
They left open whether the single-source problem on split graphs admits
a polynomial-time algorithm. Three decades later, Egami et al.\
(MFCS 2025) raised the same question.

We resolve this question by giving an $O(n^4)$-time algorithm for
single-source \TB\ on split graphs.

On interval graphs, we prove that \TB\ remains \NP-complete even with
a single universal source whose deletion leaves a disjoint union of
paths. The graphs in our reduction have feedback vertex set number
one, pathwidth two, and diameter two.

\end{abstract}

% !TEX root = ./main.tex
\section{Introduction}
\label{sec:intro}
In the classical telephone model of broadcasting~\cite{DBLP:journals/networks/HedetniemiHL88},
a single vertex, the \emph{source}, knows a message initially.
In each synchronous round, every informed vertex may call at most one
uninformed neighbour. A vertex that receives the message can start
making calls in the next round.

\defproblem{\textsc{Telephone Broadcast}}{A connected undirected graph $G$ on $n$ vertices, a source $s\in V(G)$, and a nonnegative integer $t$.}{Can a broadcast from $s$ inform all vertices of $G$ within $t$ rounds?}

\TB\ is polynomial-time solvable on trees and \NP-complete on general
graphs~\cite{DBLP:journals/siamcomp/SlaterCH81}. In 1995, Jansen and
M{\"u}ller~\cite{DBLP:journals/tcs/JansenM95} proved that the problem
remains \NP-complete on chordal graphs. We study the complexity of
\TB\ on two classical subclasses of chordal graphs, \emph{split graphs}
and \emph{interval graphs}.

\subparagraph*{One source or several?}
On split graphs, Jansen and M{\"u}ller~\cite{DBLP:journals/tcs/JansenM95}
also studied the multiple-source variant, in which the input specifies
a set of initially informed vertices. They proved that even deciding
whether two rounds suffice is \NP-complete.

With a single source, at most four vertices can know the message after
two rounds. Jansen and M{\"u}ller left open the complexity of the
single-source problem on split graphs for an arbitrary deadline.

In 2023, Harutyunyan and Hovhannisyan~\cite{DBLP:conf/ciac/HarutyunyanH23}
gave a factor-$2$ approximation for the minimum broadcast time on split
graphs. At MFCS 2025, three decades after the original hardness result,
Egami et al.~\cite{DBLP:conf/mfcs/EgamiGHKLMNOV025} drew attention
to the still unresolved single-source problem on split graphs.
Bringolf et~al.~\mbox{\cite[Theorem~6.2]{DBLP:journals/corr/abs-2510-20026}}
subsequently improved the approximation factor to $1.76$, leaving
the following question open.

\begin{quote}
\emph{Given a split graph $G$, a single source $s$, and a deadline $t$,
can we decide in polynomial time whether a broadcast from $s$ can
reach every vertex within $t$ rounds?}
\end{quote}

\subparagraph*{Our results.}
We resolve this 30-year-old question by giving an $O(n^4)$-time
algorithm for single-source \TB\ on split graphs
(Theorem~\ref{thm:intro-split}). The algorithm constructs a broadcast
meeting the deadline whenever one exists.

On interval graphs, we prove that \TB\ remains \NP-complete even
when the single source is adjacent to every other vertex and deleting
it leaves a disjoint union of paths (Theorem~\ref{thm:interval-NP}).
The graphs in our reduction have feedback vertex set number one,
pathwidth two, and diameter two.

Galby et al.~\cite[Section~8]{DBLP:journals/algorithmica/GalbyMSST24}
asked whether there is a natural problem that is polynomial-time
solvable on split graphs but \NP-complete on interval graphs.
Our two results show that single-source \TB\ is such a problem.

\subparagraph*{Related work.}
For background on broadcasting, we refer to the
surveys~\cite{fraigniaud1994methods,DBLP:journals/networks/HedetniemiHL88,hromkovivc1996dissemination}
and Khanlari's thesis~\cite{khanlari2023broadcasting}.
Polynomial-time algorithms are known for unicyclic
graphs~\cite{DBLP:journals/jco/HarutyunyanM08}, fully connected
trees~\cite{DBLP:journals/join/GholamiHM23}, restricted families of
cactus graphs~\cite{DBLP:journals/jco/CevnikZ17}, and graphs of bounded
cutwidth~\cite{DBLP:journals/corr/abs-2510-20026}. For the multiple-source
variant, Middendorf~\cite{DBLP:journals/ipl/Middendorf93} proved
\NP-completeness on cubic planar graphs for every fixed deadline of
at least two rounds.

Approximation algorithms for the minimum broadcast time are known for
general graphs~\cite{DBLP:journals/siamcomp/Bar-NoyGNS00,DBLP:journals/jcss/ElkinK06,DBLP:journals/siamdm/KortsarzP95,DBLP:conf/focs/Ravi94}
and restricted graph classes~\cite{DBLP:conf/caldam/BhabakH15,DBLP:journals/join/BhabakH19,DBLP:conf/ciac/HarutyunyanH23}.
Fomin et al.~\cite{DBLP:conf/wg/FominFG23} initiated the study of the
parameterised complexity of \TB. Subsequent work established
\NP-completeness on graphs of feedback vertex set number
one~\cite{DBLP:journals/tcs/Tale25}, on cactus graphs of pathwidth
two~\cite{DBLP:conf/icalp/AminianKJS25}, and on cactus graphs that
become a path forest after deleting one
vertex~\cite{DBLP:conf/mfcs/EgamiGHKLMNOV025}.

\subparagraph*{Organisation.}
Section~\ref{sec:prelims} introduces the notation and the broadcast
model. Section~\ref{sec:technical-overview} outlines the two proofs.
Section~\ref{sec:split-graphs} gives the split-graph algorithm and its analysis.
Section~\ref{sec:interval-graphs} proves \NP-completeness on interval
graphs. Section~\ref{sec:conclusion} discusses open questions.

\subparagraph*{Use of generative AI.}
While developing the split-graph algorithm, the authors supplied
observations and guided the discussion with ChatGPT. They developed
the main ideas of the interval-graph reduction and used ChatGPT to help
present the argument and prepare figures. Claude assisted with selected
illustrations for both results. The authors used Codex to integrate the
manuscript sections, review the proofs, test small instances, and revise
the exposition. They retain full responsibility for the correctness of
the manuscript.

% !TEX root = ./main.tex
\section{Preliminaries}
\label{sec:prelims}
We write $[q]=\{1,\ldots,q\}$ for a nonnegative integer $q$, with
$[0]=\emptyset$, and let $\mathbb N$ include zero. We generally use
lowercase letters for numerical quantities and bold lowercase letters
for vectors, as in $\vect{p}=(p_v)_{v\in K}$. We typically use uppercase
letters for graphs, sets and other combinatorial objects.

\subparagraph*{Graphs.}
All graphs are simple and undirected; inputs to \TB\ are connected.
We use $n=|V(G)|$ and write $N_G(v)$ for the open neighbourhood of
$v$; we omit the subscript when $G$ is clear.
The distance between two vertices is the length of a shortest path
between them.  The diameter of a connected graph is the maximum distance
between two of its vertices.
Path length always counts edges; a path on one vertex (and no edge) is allowed.
A vertex is \emph{universal} if it is adjacent to every other vertex.

For a graph class $\mathcal G$, the \emph{vertex-deletion distance} of
$G$ to $\mathcal G$ is the minimum size of a set $S\subseteq V(G)$ such that
$G-S\in\mathcal G$.  A \emph{feedback vertex set} is a set $S\subseteq V(G)$
such that $G-S$ is a forest; the minimum size of such a set is the
\emph{feedback vertex set number} of $G$.
A \emph{tree decomposition} of $G$ is a tree $T$ together with bags
$(X_a)_{a\in V(T)}$ such that every vertex of $G$ belongs to a bag, the
endpoints of every edge of $G$ occur together in a bag, and the nodes whose
bags contain any fixed vertex induce a connected subtree of $T$.  Its width
is $\max_{a\in V(T)}|X_a|-1$.  The \emph{treewidth} of $G$ is the minimum
width of a tree decomposition.  A \emph{path decomposition} is a tree
decomposition in which $T$ is a path, and the \emph{pathwidth} of $G$ is the
minimum width of a path decomposition.

A graph is \emph{chordal} if it has no induced cycle on at least four
vertices.

A \emph{split graph} is a graph $G$ whose vertex set can be partitioned
into a clique $K$ and an independent set $I$. Such a partition
$V(G)=K\mathbin{\dot\cup}I$ is called a \emph{split partition}.
We can find one in $O(n^2)$ time by solving a \textsc{2-SAT} instance.
Let $x_v$ indicate that $v$ belongs to $K$. For each pair of distinct
vertices $u,v$, include the clause $x_u\lor x_v$ if $uv$ is an edge
and $\neg x_u\lor\neg x_v$ otherwise. These clauses say exactly that
$I$ is independent and $K$ is a clique. The formula has size $O(n^2)$
and can be solved in linear time in its size~\cite{AspvallPlassTarjan79}.

An \emph{interval graph} is a graph $G$ whose vertices can be assigned
closed intervals $I_v=[l_v,r_v]$ such that two distinct vertices are
adjacent if and only if their intervals intersect. Such an assignment
is called an \emph{interval representation} of $G$.
The representation is \emph{proper} if no interval properly contains
another; a graph admitting such a representation is a
\emph{proper interval graph}.

We follow Diestel~\cite{Diestel12} for standard graph terminology. 

\subparagraph*{Broadcast protocols.}
Only the source $s$ is informed at time zero.  In each round an informed
vertex may call at most one uninformed neighbour, and a vertex informed in
round $i$ may first call in round $i+1$. If several calls reach the same
vertex in the round in which it first learns the message, we retain one
of them arbitrarily and discard the others. This preserves every informing
time. In a successful broadcast the retained calls form a spanning tree
$\calT$ rooted at $s$, called the
\emph{broadcast tree}. 
For each vertex, order its
children by the rounds in which it calls them. Conversely, a rooted spanning tree
with an ordering of each vertex's children defines a protocol in which
each vertex with children calls them in that order in consecutive rounds,
beginning in the round after it is informed. The following observation justifies
restricting attention to protocols of this form.

\Needspace{6\baselineskip}
\begin{observation}[No waiting]
\label{obs:no-waiting}
Every successful broadcast can be rescheduled, preserving its broadcast
tree and the order of each vertex's children, so that each vertex with
children calls them in consecutive rounds beginning in the round after
it is informed. The new schedule informs every vertex no later than in
the original broadcast.
\end{observation}

\begin{proof}
Fix a successful broadcast with tree $\calT$, and let
$\tau_0(v)$ denote the round in which vertex $v$ is informed, with
$\tau_0(s)=0$. For each vertex $u$, list its children as
$v_1,\ldots,v_k$ in their original call order.

Define $\tau(s)=0$ and, recursively along $\calT$, set
$\tau(v_j)=\tau(u)+j$ for $j=1,\ldots,k$.
In the new schedule, $u$ calls $v_j$ in round $\tau(u)+j$.
Each vertex therefore calls its children in distinct rounds, all
strictly after its own informing time. Since each non-source vertex
has exactly one parent, induction on the rounds shows that this
schedule is valid and informs each vertex $v$ in round $\tau(v)$.
By construction, each vertex with children starts calling in the round
after it is informed and never skips a round while it still has a child to call.

It remains to show that $\tau(v)\le\tau_0(v)$ for every vertex $v$.
This holds for the root. Suppose it holds for $u$, and let $v_j$ be
its $j$-th child. In the original protocol, $u$ can make at most one
call per round and can start calling only after round $\tau_0(u)$.
Consequently, $\tau_0(v_j)\ge\tau_0(u)+j$.
Hence $\tau(v_j)=\tau(u)+j\le\tau_0(u)+j\le\tau_0(v_j)$.
Induction on the depth in $\calT$ completes the proof.
\end{proof}

The \emph{broadcast time} $\bt(G,s)$ is the minimum number of rounds
in a broadcast protocol from source $s$ that informs every vertex of $G$.
In a decision instance, $t$ denotes the deadline by which every vertex must
be informed.

% !TEX root = ./main.tex
\section{Technical Overview}
\label{sec:technical-overview}
% !TEX root = ./main.tex
\subsection{Overview of the Polynomial-time Algorithm for Split Graphs}
\label{sec:overview-split}

We first outline our algorithm for \TB\ on a split graph \(G\) with split partition \((K,I)\), where \(K\) is a clique and \(I\) is an independent set. A structural lemma of Bringolf et al.~\cite[Lemma~6.1]{DBLP:journals/corr/abs-2510-20026}, proved below as Lemma~\ref{lem:-leaf-normal-form}, allows us to restrict attention to protocols in which every vertex of \(I\setminus\{s\}\) is a leaf of the broadcast tree. Accordingly, put \(J=I\setminus\{s\}\). A \emph{leaf assignment} is a function \(\alpha:J\to K\) such that \(\alpha(x)\) is adjacent to \(x\) for every \(x\in J\); a broadcast \emph{respects} \(\alpha\) if each \(x\in J\) is informed by \(\alpha(x)\) and makes no calls. The number \(p_v=|\alpha^{-1}(v)|\) is called the \emph{load} of \(v\in K\).

It is natural to distinguish the cases \(s\in K\) and \(s\in I\). The former can, in principle, be reduced to the latter. Given an instance \((G,s,t)\) with \(s\in K\), form \(G'\) by adding a new pendant vertex \(s'\) adjacent only to \(s\), take \(s'\) as the new source, and set \(t'=t+1\). The source \(s'\) can first inform \(s\), leaving \(t\) rounds for the original instance; conversely, any successful broadcast from \(s'\) must first reach the rest of the graph through \(s\). Hence, \((G,s,t)\) is a \yes-instance if and only if \((G',s',t+1)\) is a \yes-instance.

We nevertheless treat the two cases separately because the algorithm for \(s\in K\) is the central subroutine for the case \(s\in I\). When \(s\in I\), each direct call made by \(s\) starts a \emph{branch}, and the called neighbour in \(K\) is the \emph{root} of that branch. If \(s\) informs a root \(r_j\) in round \(j\), then the branch rooted at \(r_j\) has \(t-j\) rounds in which to inform its share of the clique and the vertices of \(J\) assigned to that share. Once these shares have been determined, the branches proceed in parallel, and each of them is completed using the clique-source algorithm.

This description leads to the following natural questions:
\begin{enumerate}
    \item How do we find a leaf assignment?
    \item How do we solve the case when \(s \in K\)?
    \item When \(s\in I\), which neighbours of \(s\) should be chosen as roots, in what order should \(s\) call them, and which loads should they receive?
    \item For an ordered list of roots \(r_1,\ldots,r_d\), how do we partition \(K\) into branches so that the branch rooted at \(r_j\) completes within its remaining \(t-j\) rounds?
\end{enumerate}

To answer the first question, we avoid searching through arbitrary leaf assignments. We begin with the \emph{clique capacity test} described below, which characterises whether a fixed leaf assignment can be completed within a given number of rounds when the source is in the clique. In this test, a clique vertex \(v\) with load \(p_v\) is viewed as having \emph{weight} \(2^{p_v}\). We then call a leaf assignment \emph{balanced} if its load vector minimises
\(\varphi(\vect{p})=\sum_{v\in K}p_v^2\)
over all leaf assignments. Informally, such an assignment distributes the loads over \(K\) as evenly as the adjacencies between \(I\) and \(K\) permit. We prove below that balanced assignments are exactly those minimising
\(\mu(\vect{p})=\sum_{v\in K}2^{p_v}\),
the total weight appearing in the clique capacity test, and that a balanced assignment can be computed by a minimum-cost flow. More importantly, if there exists a broadcast meeting the deadline, then there exists one meeting the same deadline that respects a balanced assignment. Thus, it suffices to consider assignments having these properties rather than arbitrary leaf assignments.

We answer the second question using a recursive algorithm. 
We first reformulate the question in the following manner: given a leaf assignment, a clique \(Q\subseteq K\), a source \(r\in Q\), and a remaining deadline \(h\), how do we decide whether \(Q\) and its assigned leaves can be informed within \(h\) rounds?
Moreover, how do we construct such a broadcast if one exists?
The \emph{clique capacity test} checks whether the total weight of the vertices in \(Q\) is at most \(2^h\). We prove that this condition is both necessary and sufficient for informing \(Q\) and its assigned leaves within \(h\) rounds. When the test succeeds, we construct a broadcast recursively. If \(Q=\{r\}\), then \(r\) informs its assigned leaves in consecutive rounds. Otherwise, if the total weight already fits within capacity \(2^{h-1}\), we decrease \(h\) by one and repeat the test. If it does not, we partition \(Q\) into two nonempty groups, each of total weight at most \(2^{h-1}\), with \(r\) in one group. The source \(r\) calls a vertex in the other group, after which the two groups broadcast in parallel for the remaining \(h-1\) rounds. The fact that all weights are powers of two guarantees that the required partition can be found whenever the clique capacity test holds. Thus, the test not only decides the feasibility of the fixed leaf assignment for this clique-source subproblem, but also yields a corresponding broadcast in polynomial time.

To answer the third question, first recall why a single balanced assignment suffices when \(s\in K\). 
In that case, we compute one balanced assignment and apply the clique capacity test to its loads.
One of the useful properties of balanced assignments, which we prove later, is that they all have the same sorted list of loads and hence the same total weight. Since the clique capacity test depends only on this total weight, it gives the same outcome for every balanced assignment.
Consequently, for the purpose of this test, it does not matter which clique vertex receives which load. This is no longer true when \(s\in I\). 
Only a vertex in \(A=N(s)\) can be called directly by \(s\) and become a root, and a root called in round \(j\) must have a load that fits within its remaining \(t-j\) rounds. 
Thus, choosing an arbitrary balanced assignment may place unsuitable loads on the possible roots, even though another balanced assignment would lead to a feasible broadcast. 
Instead of fixing one load for each vertex of \(A\), we therefore compute a range of loads that it can receive while the assignment remains balanced. 
More precisely, we obtain an interval \([a_v,b_v]\) for every \(v\in A\).
Every simultaneous choice of one integer load from each interval can be realised by a balanced assignment and these intervals capture all possibilities relevant to root selection (up to permuting loads among the neighbours of \(s\)). 
We then choose the roots greedily in the order in which \(s\) will call them. In round \(j\), a neighbour \(v\) is eligible if it has not already been chosen and \(a_v\le t-j\). 
Among the eligible neighbours, we choose one whose interval permits the largest load that fits within the remaining \(t-j\) rounds, breaking ties by larger \(a_v\), and prescribe that load to the chosen root. 
After each choice, we apply the \emph{multi-root packing test} described next. This test is the multi-branch counterpart of the clique capacity test. Whereas the clique capacity test determines whether one prescribed set \(Q\) can complete a broadcast within a given number of rounds, the multi-root packing test asks whether \(K\) can be partitioned into branches \(Q_1,\ldots,Q_d\) such that \(r_j\in Q_j\) and every branch \(Q_j\) passes the clique capacity test with its remaining deadline \(t-j\). Equivalently, it asks whether all the resulting clique-source subproblems can satisfy their capacity constraints simultaneously.
The algorithm therefore tests successive prefixes of a single greedy sequence. If the test fails for the current prefix, we keep all previously selected roots and their prescribed loads, append the next greedy choice, and test the enlarged prefix. This is safe because we prove that, if any choice and ordering of \(d\) roots can lead to a feasible broadcast respecting a balanced assignment, then the prefix consisting of the first \(d\) roots of the full greedy sequence also passes the multi-root packing test. Thus, the failure of a shorter prefix indicates that more branches may be needed, rather than that an earlier greedy root must be replaced. We stop when a prefix passes the test or when no further root can be selected.

To answer the fourth question, suppose that \(s\) calls the ordered roots \(r_1,\ldots,r_d\) in rounds \(1,\ldots,d\), with \(p_{r_j}\le t-j\) for each \(j\). Branch \(j\) then has \(t-j\) rounds remaining and is represented by a bin of capacity \(2^{t-j}\). Each clique vertex \(v\) is an item of weight \(2^{p_v}\), and the item \(r_j\) is required to lie in bin \(j\). We call such a placement a \emph{multi-root packing}. The multi-root packing test checks, at every relevant power-of-two scale, that sufficiently many bins can accommodate the large roots and that the total weight of the large items fits after reserving space for the smaller roots. Because both item sizes and bin capacities are powers of two, these conditions are not only necessary but also sufficient, and a packing can be constructed greedily in polynomial time. Once the test succeeds, we realise a balanced leaf assignment with the prescribed root loads and let \(Q_j\) be the clique vertices packed with \(r_j\). The source \(s\) calls \(r_j\) in round \(j\), and the clique-source construction from the second question broadcasts within \(Q_j\) and informs its assigned leaves in the remaining \(t-j\) rounds. Since the branches are vertex-disjoint, these broadcasts run in parallel and finish by the original deadline.

In the remainder of this subsection, we expand on these ideas in more detail.
The formal statements and the proofs of the lemmas are given in Section~\ref{sec:split-graphs}.

\subsubsection{Tools and Techniques}

\subparagraph*{Testing a given assignment when the source is in the clique.}
Consider a clique $Q\subseteq K$, a source $r\in Q$, and the leaves
assigned to the vertices of $Q$. At the start of this broadcast,
only $r$ is informed. For a nonnegative integer $h$, the
\emph{clique capacity test} is
\(\sum_{v\in Q}2^{p_v}\le 2^h\).
The proof of Lemma~\ref{lem:-one-root-packing} shows that this
inequality holds if and only if $Q$ and its assigned leaves can
be informed within $h$ rounds, with each $v\in Q$ informing its
assigned leaves and those leaves making no calls. Whenever it
holds, we can construct such a broadcast in polynomial time.
We call $2^{p_v}$ the \emph{weight} of $v$.
For the full clique with $s\in K$, take $Q=K$, $r=s$, and $h=t$.

\subparagraph*{Choosing a balanced assignment.}
We must find an assignment that passes the clique capacity test
whenever any assignment does. Define
\(\varphi(\vect{p})=\sum_{v\in K}p_v^2\),
and \(\mu(\vect{p})=\sum_{v\in K}2^{p_v}\).

The objective $\mu$ is the star-matching cost introduced by
Hovhannisyan~\cite[Definition~3.3.4]{Hovhannisyan24}.
Building on this approach, we prove exactly when a fixed
assignment permits a broadcast within a given number of rounds.
We also show how to find an assignment minimising $\mu$ in
polynomial time and extend the method to sources in the independent set.

Call an assignment \emph{balanced} if it minimises $\varphi$ over
all leaf assignments. In Section~\ref{subsec:balanced-leaf-assignment},
we show that these are exactly the assignments minimising $\mu$.
We also show that all balanced assignments have the same loads
when sorted from smallest to largest. Write this common list as
$\ell_1\le\cdots\le\ell_k$, where $k=|K|$.
These properties follow from the balancing results of Frank and
Murota~\cite[Theorems~3.3 and~6.2]{FrankMurota22} by the exchange
property in Claim~\ref{claim:-simultaneous-exchange}. We give direct proofs for leaf
assignments.

We also prove that restricting attention to balanced assignments
preserves feasibility for either source location. Every assignment
that is not balanced permits a valid reassignment decreasing $p_u$
by one and increasing $p_v$ by one for some $u,v\in K$ with
$p_u\ge p_v+2$, while leaving the other loads unchanged. This
operation, called a \emph{tightening}, decreases $\varphi$ by
$2(p_u-p_v-1)>0$. If the original assignment admits a broadcast
meeting the deadline, the proof of Lemma~\ref{lem:-balanced-assignment-equivalence}
shows that the new assignment does too. Repeated tightening
terminates because $\varphi$ is a nonnegative integer. Thus any
broadcast meeting the deadline can be replaced by one respecting
a balanced assignment. The next step computes such an assignment
in polynomial time.

\subparagraph*{Computing the assignment by flow.}
Put $m=|J|$, and enumerate $J=\{x_1,\ldots,x_m\}$ and
$K=\{v_1,\ldots,v_k\}$. Construct a directed network with a node
for each vertex of $J\cup K$, a flow source $z$, and a sink $z'$.
Its directed edges, called \emph{arcs}, are as follows:
\begin{itemize}
\item An arc from $z$ to each $x\in J$.
\item An arc from $x\in J$ to $v\in K$ whenever $x$ and $v$ are adjacent.
\item For each $v\in K$, $m$ parallel arcs from $v$ to $z'$, with
costs $2i-1$ for $i=1,\ldots,m$.
\end{itemize}
Every arc has capacity one, and all arcs except those from $K$ to
$z'$ have cost zero. A \emph{flow} assigns a nonnegative amount
to each arc, at most its capacity, with equal total incoming and
outgoing amounts at every node except $z$ and $z'$. Its
\emph{value} is the total amount leaving $z$, and its \emph{cost}
is the sum of each arc's cost times the amount on that arc.
A flow is \emph{integral} if all these amounts are integers.

An integral flow of value $m$ sends one unit from $z$ through each
$x\in J$ to exactly one adjacent vertex $v\in K$, and then to
$z'$. Set $\alpha(x)=v$. This gives a leaf assignment, and every
leaf assignment gives such a flow. For a fixed load $p_v$, the
cheapest choice of outgoing arcs at $v$ has cost \(\sum_{i=1}^{p_v}(2i-1)=p_v^2\).
An integral minimum-cost flow of value $m$ therefore computes a
balanced assignment in $O(n^4)$ time
(Lemma~\ref{lem:-balanced-assignment-algorithm}). If $m=0$,
the assignment is empty and all loads are zero. Figure~\ref{fig:-assignment-network} shows the network.

% !TEX root = ./main.tex
% The assignment network N used to compute a balanced load vector on a split
% graph.
% Requires (already in preamble): \usetikzlibrary{positioning,arrows.meta,fit,backgrounds}

\definecolor{nsrc}{RGB}{206,98,10}    % source/sink (orange)
\definecolor{nleaf}{RGB}{31,95,196}   % independent-set leaf nodes (blue)
\definecolor{nclq}{RGB}{22,132,88}    % clique nodes K (green)
\definecolor{ngray}{RGB}{120,120,120}

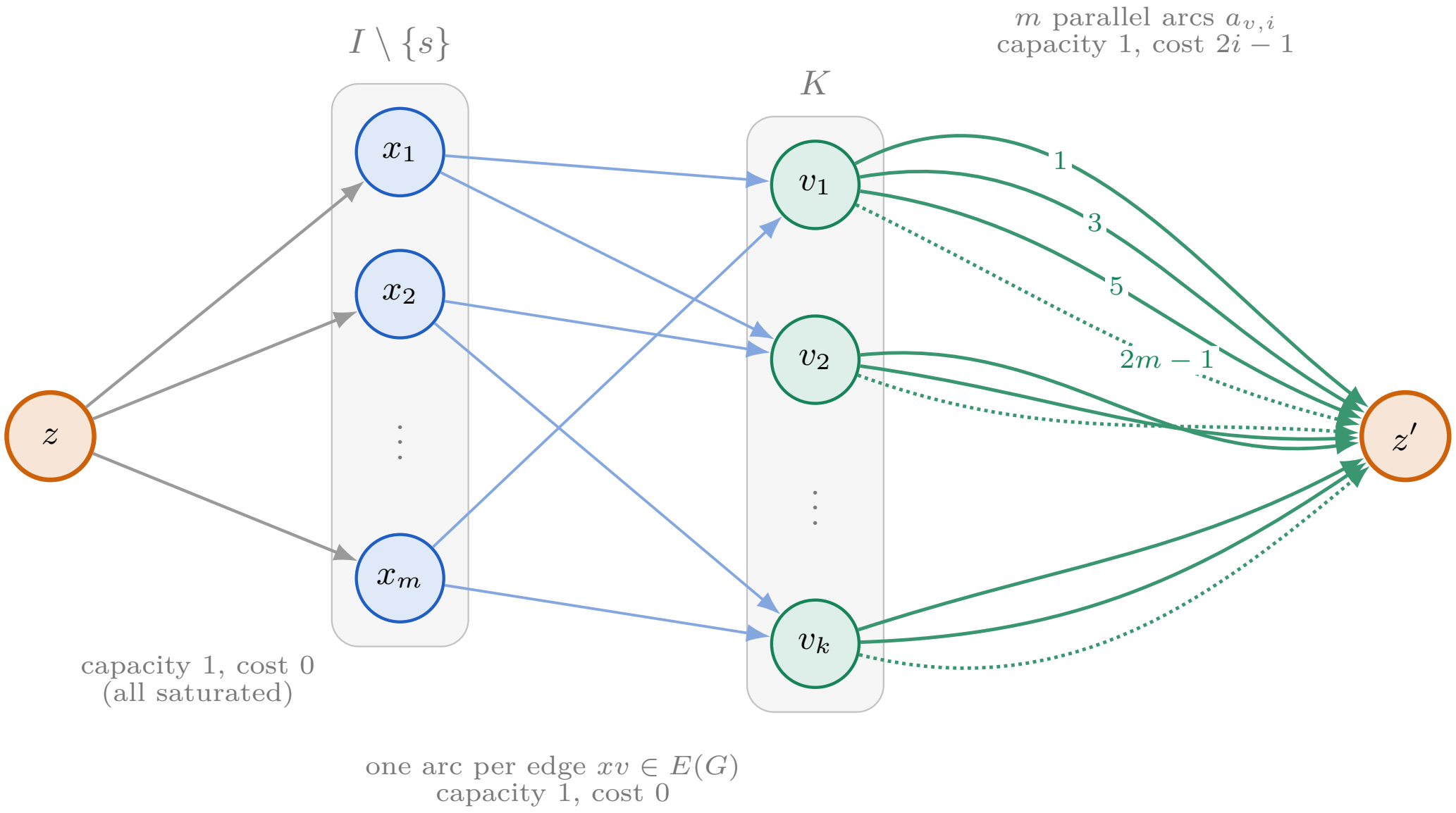
\begin{figure}[t]
\centering
\resizebox{0.97\textwidth}{!}{%
\begin{tikzpicture}[
  term/.style={circle,draw=nsrc,fill=nsrc!16,very thick,minimum size=8mm,
               inner sep=0pt,font=\small},
  leaf/.style={circle,draw=nleaf,fill=nleaf!14,thick,minimum size=8mm,
               inner sep=0pt,font=\small},
  clq/.style={circle,draw=nclq,fill=nclq!14,thick,minimum size=8mm,
              inner sep=0pt,font=\small},
  arc/.style={-{Latex[length=2.2mm]},ngray!75,line width=0.8pt},
  matcharc/.style={-{Latex[length=2.2mm]},nleaf!55,line width=0.7pt},
  costarc/.style={-{Latex[length=2.2mm]},nclq!85,line width=0.9pt},
  dots/.style={font=\small,text=ngray},
  lab/.style={font=\scriptsize,text=ngray,inner sep=1.5pt},
  clab/.style={font=\scriptsize,text=nclq,inner sep=1pt,fill=white},
  band/.style={rounded corners=7pt,draw=ngray!45,fill=ngray!7},
  bandlab/.style={font=\small\bfseries,text=ngray}
]

%%%%%%%%%%%%%%%%%%%%%%%%%%%%%%%%%%%%%%%%%%%%%%%%%%%%%%%%%%%%%%%%%%%%%%%%%%%%
% Nodes
%%%%%%%%%%%%%%%%%%%%%%%%%%%%%%%%%%%%%%%%%%%%%%%%%%%%%%%%%%%%%%%%%%%%%%%%%%%%

% source z
\node[term] (z) at (0,0) {$z$};

% leaf layer  (x in I minus the source)
\node[leaf] (x1) at (3.2, 2.6) {$x_1$};
\node[leaf] (x2) at (3.2, 1.3) {$x_2$};
\node[dots] (xd) at (3.2, 0.05) {$\vdots$};
\node[leaf] (xm) at (3.2,-1.3) {$x_m$};

% clique layer (v in K)
\node[clq] (v1) at (7.0, 2.3) {$v_1$};
\node[clq] (v2) at (7.0, 0.7) {$v_2$};
\node[dots] (vd) at (7.0,-0.55) {$\vdots$};
\node[clq] (vk) at (7.0,-1.9) {$v_k$};

% sink z'
\node[term] (zp) at (12.4,0) {$z'$};

%%%%%%%%%%%%%%%%%%%%%%%%%%%%%%%%%%%%%%%%%%%%%%%%%%%%%%%%%%%%%%%%%%%%%%%%%%%%
% Background bands labelling the two vertex layers
%%%%%%%%%%%%%%%%%%%%%%%%%%%%%%%%%%%%%%%%%%%%%%%%%%%%%%%%%%%%%%%%%%%%%%%%%%%%
\begin{scope}[on background layer]
  \node[band,fit=(x1)(x2)(xd)(xm),inner sep=6pt] (Ibox) {};
  \node[band,fit=(v1)(v2)(vd)(vk),inner sep=6pt] (Kbox) {};
\end{scope}
\node[bandlab,above=2pt of Ibox] {$I\setminus\{s\}$};
\node[bandlab,above=2pt of Kbox] {$K$};

%%%%%%%%%%%%%%%%%%%%%%%%%%%%%%%%%%%%%%%%%%%%%%%%%%%%%%%%%%%%%%%%%%%%%%%%%%%%
% Stage 1:  z -> x,  capacity 1, cost 0   (saturated by a flow of value m)
%%%%%%%%%%%%%%%%%%%%%%%%%%%%%%%%%%%%%%%%%%%%%%%%%%%%%%%%%%%%%%%%%%%%%%%%%%%%
\draw[arc] (z) -- (x1);
\draw[arc] (z) -- (x2);
\draw[arc] (z) -- (xm);
\node[lab,align=center] at (1.35,-2.25)
      {capacity $1$, cost $0$\\[-1pt] (all saturated)};

%%%%%%%%%%%%%%%%%%%%%%%%%%%%%%%%%%%%%%%%%%%%%%%%%%%%%%%%%%%%%%%%%%%%%%%%%%%%
% Stage 2:  x -> v  for xv in E(G),  capacity 1, cost 0
%%%%%%%%%%%%%%%%%%%%%%%%%%%%%%%%%%%%%%%%%%%%%%%%%%%%%%%%%%%%%%%%%%%%%%%%%%%%
\draw[matcharc] (x1) -- (v1);
\draw[matcharc] (x1) -- (v2);
\draw[matcharc] (x2) -- (v2);
\draw[matcharc] (x2) -- (vk);
\draw[matcharc] (xm) -- (v1);
\draw[matcharc] (xm) -- (vk);
\node[lab,align=center] at (4.6,-3.15)
      {one arc per edge $xv\in E(G)$\\[-1pt] capacity $1$, cost $0$};

%%%%%%%%%%%%%%%%%%%%%%%%%%%%%%%%%%%%%%%%%%%%%%%%%%%%%%%%%%%%%%%%%%%%%%%%%%%%
% Stage 3:  v -> z',  m parallel arcs a_{v,i} of capacity 1 and cost 2i-1
%%%%%%%%%%%%%%%%%%%%%%%%%%%%%%%%%%%%%%%%%%%%%%%%%%%%%%%%%%%%%%%%%%%%%%%%%%%%
% v1 : fan of parallel arcs, individually labelled
\draw[costarc] (v1) to[out=28,in=142]  node[clab,pos=0.38] {$1$}      (zp);
\draw[costarc] (v1) to[out=10,in=150]  node[clab,pos=0.44] {$3$}      (zp);
\draw[costarc] (v1) to[out=-8,in=158]  node[clab,pos=0.50] {$5$}      (zp);
\draw[costarc,densely dotted] (v1) to[out=-26,in=166]
      node[clab,pos=0.64] {$2m-1$} (zp);
\node[lab,align=center,anchor=west] at (8.6,3.7)
      {$m$ parallel arcs $a_{v,i}$\\[-1pt] capacity $1$, cost $2i-1$};

% v2 and vk : bundled, drawn as a single decorated arc
\draw[costarc] (v2) to[out=6,in=-172]  (zp);
\draw[costarc] (v2) to[out=-8,in=-178] (zp);
\draw[costarc,densely dotted] (v2) to[out=-20,in=176] (zp);

\draw[costarc] (vk) to[out=18,in=-152]  (zp);
\draw[costarc] (vk) to[out=2,in=-146]   (zp);
\draw[costarc,densely dotted] (vk) to[out=-14,in=-140] (zp);

\end{tikzpicture}%
}
\caption{The assignment network $\mathcal N$. An integral flow $f$ of
value $m=|I\setminus\{s\}|$ saturates every arc out of $z$ and sends one
unit through each leaf $x$ to a single neighbour $\alpha_f(x)\in K$.
The $m$ parallel arcs from $v$ to $z'$ cost $1,3,\ldots,2m-1$.
For a fixed load $p_v(f)$, using the cheapest $p_v(f)$ arcs costs
$p_v(f)^2$. An integral minimum-cost flow of value $m$ therefore
minimises $\varphi(\vect{p}(f))=\sum_{v\in K}p_v(f)^2$ and yields
a balanced assignment.}
\label{fig:-assignment-network}
\end{figure}

\subsubsection{Case when \(s \in K\)}

When $s\in K$, compute a balanced assignment and test
$\mu(\vect{p})\le2^t$. If the test fails, no assignment can meet
the deadline, since the computed assignment minimises $\mu$.
If it succeeds, use the following recursive construction.

Each recursive call has a clique $Q$, source $r\in Q$, and a
deadline $h$ satisfying $\sum_{v\in Q}2^{p_v}\le2^h$.
If $Q=\{r\}$, then $p_r\le h$, so $r$ calls its leaves in
consecutive rounds. If $|Q|\ge2$ and the total weight is at most
$2^{h-1}$, decrease $h$ by one and repeat the test.
Otherwise, divide $Q$ into two nonempty sets, each of total weight
at most $2^{h-1}$. To find this division, regard each set as a
\emph{bin}, meaning a group of vertices whose total weight cannot
exceed a specified \emph{capacity}. Place the vertices in decreasing
weight order into two bins of capacity $2^{h-1}$;
the proof of Lemma~\ref{lem:-one-root-packing} guarantees that this succeeds.
Let $r$ call any vertex of the other group in round one. The two
groups then broadcast in parallel for the remaining $h-1$ rounds,
each with its own source. This constructs the required broadcast
in $O(n^4)$ time (Section~\ref{subsec:-source-clique}).

\subsubsection{Case when \(s \in I\)}

\subparagraph*{Testing an assignment and source calls when $s\in I$.}
Let $A$ be the set of neighbours of $s$; all of them lie in $K$.
Each direct call by $s$ starts a \emph{branch}, consisting of
the called vertex and all vertices subsequently informed through it.
Call that vertex the \emph{root} of the branch. If the source
calls $d$ roots, we may move these calls to rounds $1,\ldots,d$
in their original order, since this informs no root later.
Write the roots as $r_1,\ldots,r_d$, with $s$ calling $r_j$ in
round $j$. After the trivial cases of Section~\ref{sec:split-graphs}, necessarily $1\le d\le\min\{t,|A|\}$.

Branch $j$ has $t-j$ rounds remaining. By the clique capacity
test, a broadcast respecting the assignment exists with these
source calls if and only if $K$ can be partitioned into sets
$Q_1,\ldots,Q_d$ such that
\[
 r_j\in Q_j,
 \qquad
 \sum_{v\in Q_j}2^{p_v}\le2^{t-j}
 \quad(1\le j\le d).
\]
Thus each vertex $v\in K$ is an item of size $2^{p_v}$, and
branch $j$ is a bin of capacity $2^{t-j}$. A placement of all
items within these capacities, with exactly one selected root
in each bin, is called a \emph{multi-root packing}.

For a given assignment and a root set $R\subseteq A$ of size $d$,
we test whether some ordering of $R$ admits a multi-root packing.
First reject if any load is at least $t$, since its item is
larger than the largest bin, of capacity $2^{t-1}$.
For each integer $q\in\{0,\ldots,t-1\}$, define
\[
\begin{aligned}
 h_q&=\min\{d,t-q\},
 &\eta_q&=|\{v\in R:p_v\ge q\}|,\\
 d_q&=\sum_{\substack{v\in K\\p_v\ge q}}2^{p_v-q},
 &c_q&=\sum_{j=1}^{h_q}2^{t-j-q}.
\end{aligned}
\]
Here $h_q$ counts the bins of capacity at least $2^q$, and
$\eta_q$ counts roots of size at least $2^q$. These roots need
distinct bins, so $\eta_q\le h_q$. Measured in units of $2^q$,
$d_q$ is the total size of the items of size at least $2^q$,
and $c_q$ is the total capacity of the bins that can hold them.
Each of the other $h_q-\eta_q$ such bins contains a smaller
root, making at least one unit unavailable to these larger items.
Hence $d_q+(h_q-\eta_q)\le c_q$ is necessary.
The proof of Lemma~\ref{lem:-rooted-packing} shows that
these conditions are also sufficient: the test succeeds exactly
when
\[
 \max\{0,d_q+h_q-c_q\}\le\eta_q\le h_q
 \qquad(0\le q<t).
\]
It also gives a polynomial-time construction of the packing.

\subparagraph*{Describing the possible loads on the source's neighbours.}
The remaining task is to choose the assignment and the roots.
Balanced assignments have the same sorted clique loads, but
can give different loads to the neighbours of $s$. In
Section~\ref{subsec:balanced-assignemt-independent}, we describe the
choices needed for root selection.

Use the assignment network to compute two balanced assignments
$\beta$ and $\gamma$ minimising and maximising, respectively,
the total load $\psi(\vect{p})=\sum_{v\in A}p_v$ on $A$.
Put $M=m+1$, multiply each cost on an arc from $K$ to $z'$ by
$M$, and add one to the cost of each such arc from a vertex
of $A$ for the first computation, or subtract one for the second.
For a fixed load vector, the minimum flow costs are
$M\varphi(\vect{p})+\psi(\vect{p})$ and
$M\varphi(\vect{p})-\psi(\vect{p})$. Since $0\le \psi(\vect{p})\le m$,
both first minimise $\varphi$, and then minimise or maximise $\psi$
among balanced assignments.

By reassigning leaves, we transform $\beta$ into a balanced
assignment $\delta$ with the same sorted loads on $A$, and
with each neighbour's load at most its load in $\gamma$.
For every $v\in A$, let $a_v$ and $b_v$ be its loads in
$\delta$ and $\gamma$, respectively.
Lemma~\ref{lem:-neighbour-load-choices} proves that
$b_v\in\{a_v,a_v+1\}$ and gives two further guarantees:
\begin{itemize}
\item Every choice of integer loads $c_v\in[a_v,b_v]$ for all
$v\in A$ can be realised simultaneously by a balanced assignment.
\item Every sorted list of loads on $A$ from a balanced assignment
can be obtained by these choices, possibly giving the loads to
different neighbours.
\end{itemize}
We retain $\delta$ and $\gamma$ to construct an assignment
once the root loads have been chosen.

\subparagraph*{Choosing roots and their loads.}
Reject if $\ell_k\ge t$, since no balanced assignment can then
fit its largest item in the largest bin. Otherwise, a neighbour
$v\in A$ is \emph{eligible} in round $j$ if it has not been selected
and $a_v\le t-j$. The largest load in its interval that fits the bin
for this round is $\min\{b_v,t-j\}$. Choose an eligible neighbour $r_j$
maximising this value, breaking ties by larger $a_v$, and prescribe
its load as $g_j=\min\{b_{r_j},t-j\}$. Each new root has load at
most the previous one, since both the eligible set and the limit
$t-j$ shrink.
For example, at load limit $2$, choose a neighbour with interval
$[2,2]$ before one with interval $[1,2]$. In the next round, the
limit is $1$, and the latter neighbour can still be chosen.

After selecting $d$ roots, apply the multi-root packing test using
their prescribed loads $g_1,\ldots,g_d$. The interval guarantees
provide a balanced assignment with these root loads. Its sorted
clique loads are $\ell_1,\ldots,\ell_k$, so we can compute
\[
 d_q=\sum_{\substack{1\le i\le k\\\ell_i\ge q}}2^{\ell_i-q},
 \qquad
 \eta_q=|\{j\in\{1,\ldots,d\}:g_j\ge q\}|,
\]
before assigning individual leaves. The values $h_q$ and $c_q$
are determined by $d$ and $t$ as above.
If the test succeeds, retain these roots and loads. Otherwise,
keep the current choices and select one more root. Return
\textsc{No} if no eligible neighbour remains or all tests fail
after $\min\{t,|A|\}$ selections.

Section~\ref{subsec:-greedy} proves that whenever any
balanced assignment admits a multi-root packing with $d$ roots,
the first $d$ choices of the full greedy sequence also pass the test. The reason
for maximising root loads is explicit in the inequalities:
for fixed $d$, the values $d_q,h_q,c_q$ are fixed, and larger
root loads can only increase $\eta_q$. The restrictions
$g_j\le t-j$ ensure $\eta_q\le h_q$. The proof shows that
the selection rule gives at least as large a load at each
position as any successful choice of $d$ roots from the intervals, after ordering
both lists from largest to smallest. Thus some tested list succeeds
whenever a broadcast within $t$ rounds exists.

\subparagraph*{Constructing the broadcast from the selected roots.}
Once a list of $d$ roots passes the test, construct a balanced
assignment with load $g_j$ at each selected root $r_j$ and
load $a_v$ at each unselected neighbour $v\in A$
(Lemma~\ref{lem:-neighbour-load-choices}, part~1). The resulting
loads give the same values in the packing test.

To form the branches, place $r_j$ in bin $j$. If $g_j<t-j$,
divide the unused capacity of that bin into portions of sizes
$2^{t-j-1},\ldots,2^{g_j}$, whose sum is
$2^{t-j}-2^{g_j}$. Each portion remains part of bin $j$.
Place the other clique vertices in decreasing load order,
putting each item in a portion with enough unused capacity.
The packing test guarantees that every item can be placed
(Algorithm~\ref{alg:-rooted-packing}).

Let $Q_j$ be the clique vertices placed in bin $j$. The source
calls $r_j$ in round $j$, and the recursive clique construction
informs $Q_j$ and its assigned leaves within the remaining
$t-j$ rounds. The branches have disjoint vertex sets, so their
calls run in parallel and every vertex is informed by round $t$
(Section~\ref{subsec:-independent-algorithm}).
A careful analysis gives an overall running time of $O(n^4)$ for either source location (Theorem~\ref{thm:intro-split}).

\FloatBarrier
% !TEX root = ./main.tex
\subsection{Overview of \NP-completeness on Interval Graphs}
\label{sec:overview-interval}
Theorem~\ref{thm:interval-NP} establishes \NP-completeness on interval
graphs even when the source $s$ is universal and $G-s$ is a disjoint
union of paths. We outline the reduction from Section~\ref{sec:interval-graphs}.

In \textsc{Numerical Matching with Target Sums} (\textsc{NMTS}),
the input consists of three sets $A,B,C$, each containing $m\ge1$
positive integers, with $\sum A+\sum B=\sum C$.
We ask whether there exist \(m\) triples
$(a,b,c)\in A\times B\times C$ satisfying $a+b=c$, using every number
exactly once.
We use instances in which all numbers are even and distinct,
every number in $A\cup B$ is smaller than every number in $C$,
and two numbers from $A\cup B$ can sum to a member of $C$ only if one
comes from each set.
Lemma~\ref{lem:nmts-structured} shows that this restriction is \NP-hard
even when all numbers are given in unary.

\subparagraph*{Construction.}
Set $t=\min(C)/2$ and
$R=\{a/2:a\in A\}\cup\{b/2:b\in B\}$.
The assumptions give $R\subseteq[t-1]$ and $|R|=2m$. For every $c\in C$,
create a \emph{target path} on $c$ vertices. We call a vertex
informed directly by $s$ an \emph{entry}. A matching triple $a+b=c$
is intended to give this path two entries with $a/2$ and $b/2$ rounds
remaining.
An entry with $r\ge1$ rounds remaining can cover at most $2r$
vertices of its path, so the two entries have capacities $a$ and $b$,
whose sum is $c$.
To account for the other source rounds, add a \emph{filler path} on $2r$
vertices for every $r\in[t-1]\setminus R$, and an isolated vertex $w_0$
for the final round. Add $s$ adjacent to every other vertex.
To represent the resulting graph by intervals, place the paths and
$w_0$ in separate regions of the line and let the interval for $s$
cover all these regions.

Deleting $s$ leaves a forest, and the universal source gives
diameter at most two.  Ordering the edge bags of each path consecutively,
adding $s$ to each bag, and appending the bag $\{s,w_0\}$ after
the last path gives a path decomposition of width at most two.  A target-path edge together with
$s$ forms a triangle, while $w_0$ is nonadjacent to every target-path vertex.
Hence the constructed graphs have feedback vertex set number one,
pathwidth two and diameter two.

\subparagraph*{Correctness overview.}
In a broadcast that finishes by round $t$, consider an entry informed
by $s$ with $r$ rounds remaining.
For $r=0$, its subtree contains only the entry.  For $r\ge1$, the first
remaining round can add at most one vertex and each later round can extend
the informed path segment at both ends, so the subtree contains at most
$2r$ vertices. To attain this bound on a segment of $2r$ vertices,
start at one of its two middle vertices. It calls the other middle
vertex in the first remaining round, and the two ends of the informed
segment then extend outwards in parallel for $r-1$ rounds.
Hence all source calls together can account for at most
$1+\sum_{r=1}^{t-1}2r=t(t-1)+1$ vertices outside $s$.  On the other hand,
the sum condition gives
$|V(G)\setminus\{s\}|=\sum_{c\in C}c+
\sum_{r\in[t-1]\setminus R}2r+1=t(t-1)+1$.
Consequently, every broadcast finishing by round $t$ uses every source round
and every entry attains its individual capacity.

We next show why each target path receives exactly two source calls.
Each filler path and the vertex $w_0$ require at least one call apiece.
Every target path needs at least two, since it has at least $2t$ vertices
whereas one entry accounts for at most $2t-2$. There are $t-1-2m$ fillers, so these
requirements already use all $1+(t-1-2m)+2m=t$
available source calls. Each filler therefore receives exactly one
call, and each target path exactly two.

Since every entry attains its capacity, $w_0$ must be called in the
final round, and the unique entry of the filler on $2r$ vertices must have
exactly $r$ rounds remaining. The values of $r$ still available for target paths
are precisely those in $R$. If a target
path on $c$ vertices receives entries with $r_1,r_2$ rounds remaining,
their disjoint subtrees give $2r_1+2r_2=c$.
Writing $u=2r_1$ and $v=2r_2$, the numerical restrictions force one
of $u,v$ to belong to $A$ and the other to $B$.
Every remaining time is used once, so these pairs recover
a matching.

Conversely, a matching divides each target path into consecutive
segments of sizes $a$ and $b$. Use the path schedule above, with source
calls in rounds $t-a/2$ and $t-b/2$. Since the numbers in $A\cup B$
are distinct, all these calls occur in different rounds. In each remaining
round $t-r$ before $t$, the source calls a middle vertex of the filler
on $2r$ vertices. It calls $w_0$ in round $t$. This informs every vertex
by the deadline.
Figure~\ref{fig:interval-hardness} illustrates the construction
and the source calls for one matching triple.

\FloatBarrier

% !TEX root = ./main.tex
% Keep these links outside restatable so they appear only at the first statement.
\newcommand{\deferredproof}[2][The proof]{%
  \nopagebreak\noindent
  \hyperref[#2]{\emph{#1 appears in Section~\ref*{#2}.}}\par
}
\FloatBarrier
\section{Polynomial-time Algorithm for Split Graphs}
\label{sec:split-graphs}

In this section, we prove the following theorem.

\begin{theorem}
\label{thm:intro-split}
Given an $n$-vertex split graph $G$, a source $s$ and a deadline $t$,
we can decide \TB\ in $O(n^4)$ time and, whenever the answer is
\yes, construct a broadcast from $s$ within $t$ rounds in the same time.
\end{theorem}

We use the notation and broadcast model of Section~\ref{sec:prelims}.
We find a split partition $(K,I)$ in $O(n^2)$ time as described there
and keep it fixed throughout. Write $n=|V(G)|$.
With this fixed partition, we write
$(G,s\in K,t)$ and
$(G,s\in I,t)$
for instances whose source lies in the clique and the independent set, respectively.
We first give the structural results used in both cases, then present the
algorithms for sources in $K$ and in $I$. We defer selected proofs to
Section~\ref{subsub:defered-proofs}.

\subparagraph*{Deadlines and running times.}
A single vertex needs no calls. For $n>1$ a deadline of zero is
infeasible. If $t\ge n-1$, we can inform one new vertex per round
along a spanning tree rooted at $s$, visiting each parent before its
children. We handle these cases first, so the remaining instances have
$n\ge2$ and $1\le t<n-1$. A recursive subproblem may have deadline zero.
We can cap $t$ at $n-1$ before forming any powers of two. For a binary
deadline without leading zeros, we may stop reading as soon as the prefix
value reaches $n-1$.

We use a word RAM with $\Theta(\log n)$-bit words. Vertex indices, loads,
flow costs and shortest-path distances occupy a constant number of words.
Packing capacities and their sums can have $O(n)$ bits. We allow $O(n)$
time for each addition, subtraction, comparison or shift of such integers.

\subsection{Balanced assignments}
\label{subsec:balanced-leaf-assignment}
Hovhannisyan~\cite[Lemma~3.3.1]{Hovhannisyan24} proved the leaf normal
form for a source in the clique. Bringolf et al.~\cite[Lemma~6.1]{DBLP:journals/corr/abs-2510-20026}
proved it for either source location.

\begin{restatable}[Leaf normal form]{lemma}{leafNormalForm}
\label{lem:-leaf-normal-form}
Consider an instance \((G, s, t)\) of \TB.
If it is a \yes-instance, i.e. it admits a broadcast from $s$ within \(t\) rounds, then it has such a broadcast in which every vertex of $I\setminus\{s\}$ is a leaf of the broadcast tree.
\end{restatable}
\deferredproof[An alternative proof]{subsubsec:-leaf-normal-form-proof}
 
Thus, throughout the remainder of the section, we
only consider the broadcasting protocols in which every vertex of $I\setminus\{s\}$ is a leaf informed by an adjacent clique vertex.
This naturally motivates the following notions.

\begin{definition}[Leaf assignments and load vectors]
\label{def:leaf-assignment} Consider an instance \((G, s, t)\) of \TB.
\begin{itemize}
\item A \emph{leaf assignment} is a function
$\alpha:I\setminus\{s\}\to K$ such that $\alpha(x)\in N(x)$ for every
$x\in I\setminus\{s\}$.

\item The \emph{load vector of the assignment} $\alpha$ is the vector
$\vect{p}\in\mathbb N^K$ defined by
\(p_v=|\{x\in I\setminus\{s\}:\alpha(x)=v\}|\).

\item A vector $\vect{p}\in\mathbb N^{K}$ is a \emph{feasible load vector} if it is the load vector of some leaf assignment.

\item For $w\in K$, let $\vect{e}_w$ denote the vector that is one at $w$ and zero at every other clique vertex.
\end{itemize}
\end{definition}

% !TEX root = ./main.tex
% A running example for leaf assignments and load vectors on a split graph.

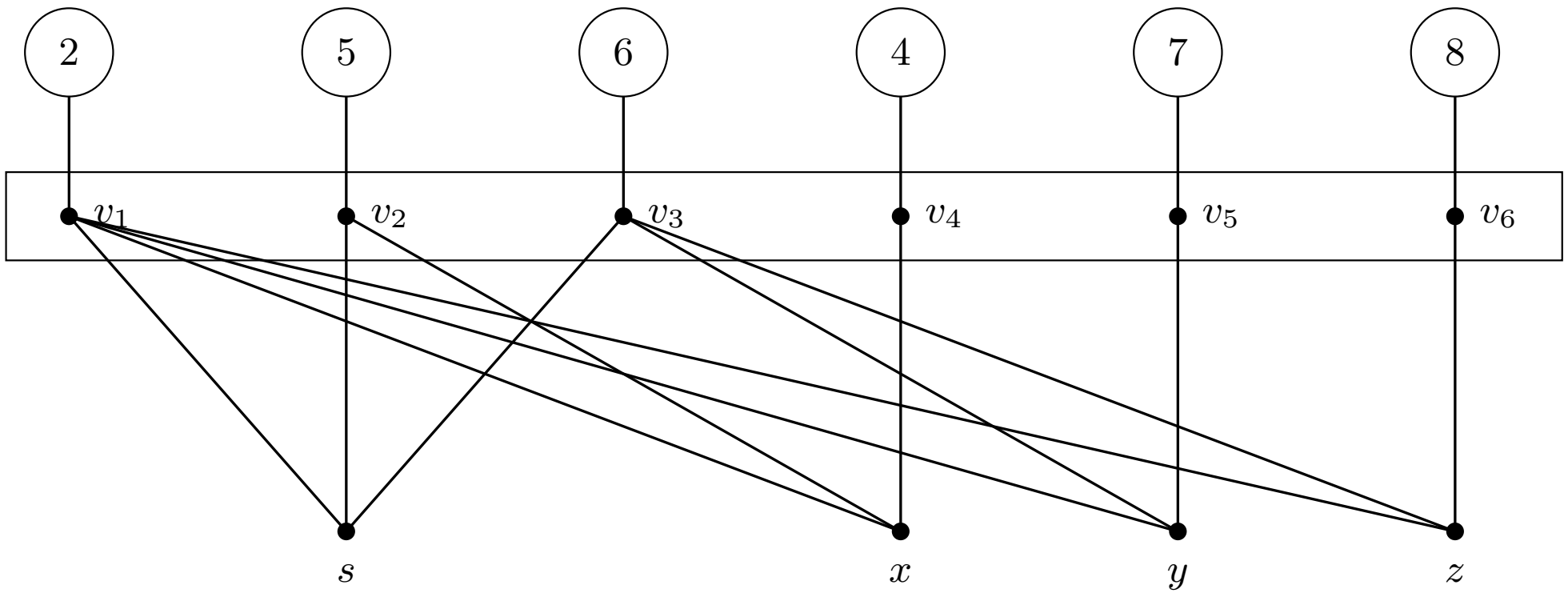
\begin{figure}[t]
\centering
\resizebox{0.92\textwidth}{!}{%
\begin{tikzpicture}[
  vertex/.style={circle,fill=black,minimum size=4pt,inner sep=0pt},
  pendant/.style={circle,draw=black,fill=white,minimum size=7mm,
                  inner sep=0pt,font=\small},
  edge/.style={black,line width=0.6pt},
  vlabel/.style={font=\small},
  ilabel/.style={font=\small}
]

% The rectangle denotes the clique; its internal edges are omitted.
\draw[line width=0.4pt] (-0.5,3.50) rectangle (11.85,4.20);

% Coordinates.
\foreach \i/\x in {1/0,2/2.2,3/4.4,4/6.6,5/8.8,6/11.0}
  \coordinate (c\i) at (\x,3.85);
\coordinate (ss) at (2.2,1.35);
\coordinate (xx) at (6.6,1.35);
\coordinate (yy) at (8.8,1.35);
\coordinate (zz) at (11.0,1.35);
\foreach \i/\x in {1/0,2/2.2,3/4.4,4/6.6,5/8.8,6/11.0}
  \coordinate (b\i) at (\x,5.15);

% Edges incident with the source and the three explicitly drawn vertices.
\draw[edge] (ss) -- (c1);
\draw[edge] (ss) -- (c2);
\draw[edge] (ss) -- (c3);
\draw[edge] (xx) -- (c1);
\draw[edge] (xx) -- (c2);
\draw[edge] (xx) -- (c4);
\draw[edge] (yy) -- (c1);
\draw[edge] (yy) -- (c3);
\draw[edge] (yy) -- (c5);
\draw[edge] (zz) -- (c1);
\draw[edge] (zz) -- (c3);
\draw[edge] (zz) -- (c6);
\foreach \i in {1,...,6}
  \draw[edge] (c\i) -- (b\i);

% Clique vertices: small filled circles with nearby names.
\foreach \i in {1,...,6}
  \node[vertex] at (c\i) {};
\foreach \i/\x in {1/0,2/2.2,3/4.4,4/6.6,5/8.8,6/11.0}
  \node[vlabel,right=2pt] at (c\i) {$v_\i$};

% The source and the explicitly drawn independent-set vertices.
\node[vertex] at (ss) {};
\node[vertex] at (xx) {};
\node[vertex] at (yy) {};
\node[vertex] at (zz) {};
\node[ilabel,below=4pt] at (ss) {$s$};
\node[ilabel,below=4pt] at (xx) {$x$};
\node[ilabel,below=4pt] at (yy) {$y$};
\node[ilabel,below=4pt] at (zz) {$z$};

% Each numbered circle abbreviates that many pendant vertices.
\node[pendant] at (b1) {$2$};
\node[pendant] at (b2) {$5$};
\node[pendant] at (b3) {$6$};
\node[pendant] at (b4) {$4$};
\node[pendant] at (b5) {$7$};
\node[pendant] at (b6) {$8$};

\end{tikzpicture}%
}
\caption{Each numbered circle gives the number of pendant vertices
whose unique neighbour is the clique vertex directly below it.
The rectangle marks the clique $K=\{v_1,\ldots,v_6\}$.
Assigning $x$ and $z$ to $v_1$, $y$ to $v_3$ and all pendant vertices
to their unique neighbours gives
$\vect{p}^{(\alpha)}=[4,5,7,4,7,8]$.
This assignment admits a tightening. Reassigning $y$ from $v_3$
to $v_1$ gives $[5,5,6,4,7,8]$.}
\label{fig:split-running-load-example}
\end{figure}

Figure~\ref{fig:split-running-load-example} illustrates a leaf assignment.
A protocol in leaf normal form induces a leaf assignment by assigning
each $x\in I\setminus\{s\}$ to its parent in $K$.
Its \emph{load vector} is the load vector of this assignment.
A protocol \emph{respects} $\alpha$ if it is in leaf normal form
and $\alpha(x)$ informs $x$ for every $x\in I\setminus\{s\}$.

Given an assignment $\alpha$, we can compute its load vector $\vect{p}$ directly. Conversely, given a feasible vector $\vect{q}$, we can construct in polynomial time an assignment that realises it.
To do so, construct a directed network with a source $\sigma$, a sink $\tau$, and one node for each vertex of $G$. Add an arc of capacity one from $\sigma$ to each vertex in $I\setminus\{s\}$. For every edge $xv\in E(G)$ with $x\in I\setminus\{s\}$ and $v\in K$, add an arc from $x$ to $v$ of capacity one. Finally, add an arc from each $v\in K$ to $\tau$ of capacity $q_v$.
Since $\vect{q}$ is feasible, the network admits a flow of value $|I\setminus\{s\}|$. All capacities are integral, so a maximum flow of this value can be found integrally in polynomial time. Such a flow saturates every arc from $\sigma$ to a vertex in $I\setminus\{s\}$. Since $\sum_{v\in K}q_v=|I\setminus\{s\}|$, it also saturates every arc from a vertex in $K$ to $\tau$. Assign each $x\in I\setminus\{s\}$ to the unique neighbour $v\in K$ to which it sends one unit of flow. This gives an assignment with load $q_v$ at every $v\in K$.

The following claim lets us move one feasible load vector towards a
second, fixed vector while preserving feasibility.
 
\begin{restatable}{claim}{splitSimulExchange}
\label{claim:-simultaneous-exchange}
There is a polynomial-time algorithm that, given an instance \((G, s, t)\) of \TB, two feasible load vectors \(\vect{p}\) and \(\vect{q}\), and a vertex \(u \in K\) for which $p_u \ge q_u + 1$, 
finds a vertex $v \in K \setminus \{u\}$ such that $p_v + 1 \le q_v$ and both
\(\vect{p}-\vect{e}_u+\vect{e}_v\) and
\(\vect{q}+\vect{e}_u-\vect{e}_v\)
are feasible load vectors.
\end{restatable}
\deferredproof{subsubsec:proof-simultaneous-exchange}

We introduce the following notions of balanced load vectors and assignments.

\begin{definition}[Balanced load vector and assignment]
\label{def:balanced-load-vector}
Consider an instance $(G,s,t)$ of \TB.
\begin{itemize}
  \item For a feasible load vector $\vect{p}$, a feasible vector
  $\vect{p}'$ is a \emph{tightening of $\vect{p}$} if there exist
  $u,v\in K$ such that $p_u\ge p_v+2$ and
  $\vect{p}'=\vect{p}-\vect{e}_u+\vect{e}_v$.
  \item A feasible load vector is \emph{balanced} if it admits no
  tightening. A leaf assignment is \emph{balanced} if its load vector
  is balanced.\footnote{For notational convenience, we use
  \emph{balanced assignment} instead of
  \emph{balanced leaf assignment}.}
\end{itemize}
\end{definition}

A tightening transfers one unit of load from $u$ to $v$.
Realising the new vector may require reassigning several leaves.
We use $\vect{p}$ and $\vect{q}$ for arbitrary feasible load vectors.
When the vectors under discussion are balanced, we denote them by
$\vect{b}$ and, when needed, $\bar{\vect{b}}$.

\Needspace{11\baselineskip}
\begin{restatable}[Properties of balanced load vectors]{claim}{propertiesBalancedLoad}
\label{claim:properties-balanced-load-vector} Consider an instance \((G, s, t)\) of \TB.
\begin{enumerate}
       \item \label{item:-balanced-coordinate-difference} 
       For any vertex \(v \in K\), 
       its loads in any two balanced assignments differ by at most one.
       \item \label{item:-balanced-sorted-loads}
       All balanced load vectors have the same sorted sequence.
       \item \label{item:-balanced-qudratic}
A feasible load vector $\vect{p}$ is balanced if and only if it minimises $\varphi(\vect{p})=\sum_{v\in K}p_v^2$ over all feasible load vectors.
       \item \label{item:-balanced-exponential}
A feasible load vector $\vect{p}$ is balanced if and only if it minimises $\mu(\vect{p})=\sum_{v\in K}2^{p_v}$ over all feasible load vectors.
\end{enumerate}
\end{restatable}
\deferredproof{subsubsec:-assignment-tools}

\Needspace{9\baselineskip}
The next claim is the analogue of Claim~\ref{claim:-simultaneous-exchange}
for balanced load vectors. If the vectors differ, we can keep one fixed
and make the other agree with it at two more vertices while preserving balance.

\begin{restatable}{claim}{balancedLoadExchange}
\label{claim:-balanced-exchange}
There is a polynomial-time algorithm that, given an instance \((G, s, t)\) of \TB, two balanced load vectors ${\vect{b}}$ and ${\bar{\vect{b}}}$, and a vertex $u\in K$ for which ${b_u \ge \bar b_u + 1}$, finds a vertex $v\in K\setminus\{u\}$ such that ${b_v +1 \le \bar b_v}$ and both vectors
\({\vect{b}'}={\vect{b}}-\vect{e}_u+\vect{e}_v\) and
\({\bar{\vect{b}}'}={\bar{\vect{b}}}+\vect{e}_u-\vect{e}_v\)
are balanced load vectors.
\end{restatable}
\deferredproof{subsubsec:proof-balanced-exchange}

\Needspace{6\baselineskip}
The following lemma gives a flow algorithm for computing a balanced assignment.

\begin{restatable}{lemma}{balancedAssignment}
\label{lem:-balanced-assignment-algorithm}
Given an instance $(G,s,t)$ of \TB, we can compute a balanced
assignment $\alpha:I\setminus\{s\}\to K$ in $O(n^4)$ time.
\end{restatable}
\deferredproof{subsubsec:proof:lem:-balanced-assignment-algorithm}

When $s\in K$, we use this algorithm directly. When $s\in I$, we modify
the arc costs to control the total load on the neighbours of $s$.
The next lemma shows why it suffices to consider balanced assignments in both cases.

\begin{lemma}
\label{lem:-balanced-assignment-equivalence}
An instance $(G,s,t)$ of \TB\ is a \yes-instance
if and only if there exists a balanced assignment $\alpha:I\setminus\{s\}\to K$ and a broadcast
from $s$ respecting $\alpha$ that finishes within $t$ rounds.
\end{lemma}
\begin{proof}
The backward direction is straightforward.
We prove the forward implication by showing that each tightening can be implemented without increasing the finishing time, and then repeating
the operation until the load vector is balanced.

If a broadcast finishes within $t$ rounds,
Lemma~\ref{lem:-leaf-normal-form} gives one in leaf normal form.
Let $\Pi$ be such a protocol.
Let $\vect{p}$ be its load vector. If $\vect{p}$ is balanced, then
$\Pi$ already has the required balanced assignment. Otherwise, $\vect{p}$ admits a tightening; choose one and denote it by $\vect{p}'=\vect{p}-\vect{e}_u+\vect{e}_v$, where $p_u\ge p_v+2$.
Since $\vect{p}'$ is feasible, fix a leaf assignment $\alpha':I\setminus\{s\}\to K$ with load vector $\vect{p}'$.
We shall use $\alpha'$ for the leaf calls in the modified protocol.

At each clique vertex, reorder the calls so that calls to clique children precede calls to assigned leaves.  
This can only inform clique vertices earlier and delays only leaves, which have no descendants.
Preserve the order among clique children and apply Observation~\ref{obs:no-waiting} to the reordered tree. Each clique vertex then calls its clique children in consecutive rounds immediately after it is informed, and the resulting protocol still finishes by round $t$.

For $w\in K$, let $a_w$ be the round in which $w$ is informed and let $k_w$ be its number of
clique children. If $s\in K$, set $a_s=0$. Since $w$ must make
$k_w+p_w$ calls after being informed, we have $a_w+k_w+p_w\le t$.
Set $\tau_w=t-p_w$.  
The clique calls of $w$ can therefore be completed by
round $\tau_w$, and its leaf calls can be placed in rounds
$\tau_w+1,\ldots,t$.
Make this placement at every clique vertex, leaving the clique calls fixed. Thus no leaf call occupies a round at or before its parent's $\tau_w$.

Now consider the tightening $\vect{p}'=\vect{p}-\vect{e}_u+\vect{e}_v$.  
Put $\rho=\tau_u+1$.
Since $p_u\ge p_v+2$, we have $\rho<\tau_v$.  Reserve the rounds $\rho+1,\ldots,t$ for the $p_u-1=p'_u$ leaf calls of $u$. 
Thus $u$ is free in round $\rho$, and the fact \(a_w+k_w+p_w\le t\) for any clique vertex $w$ ensures that it is already informed.  
Reserve the rounds $\tau_v+1,\ldots,t$ for $p_v$ of the
$p_v+1=p'_v$ leaf calls of $v$. 
We place the remaining leaf call of \(v\) in round \(\tau_v\). Since \(a_v+k_v+p_v\le t\), we have \(a_v\le\tau_v\).
Together with the placement of leaf calls, this gives exactly three possibilities in round $\tau_v$.
\begin{enumerate}
\item \emph{The vertex $v$ was informed earlier and is idle.}
Let $v$ make its remaining leaf call in that round.

\item \emph{The vertex $v$ calls a clique child $w$.}
Replace this call by $u\to w$ in round $\rho$, and let $v$ make its remaining leaf call in round $\tau_v$.

\item \emph{The vertex $v$ is informed in round $\tau_v$.}
Replace the call that informs $v$ by $u\to v$ in round $\rho$, and let $v$
make its remaining leaf call in round $\tau_v$.  
Here $a_v=\tau_v = t - p_v$, which implies $k_v=0$; hence advancing the call to $v$ does not interfere with any clique child.
\end{enumerate}
In the second and third cases, the replacement call follows an edge because its
endpoints lie in the clique.  Its recipient was originally informed in round
$\tau_v$ and is now informed earlier, in round $\rho<\tau_v$, so all
subsequent calls remain valid.

For each $w\in K$, use its $p'_w$ designated leaf-call rounds to inform the leaves in $\alpha'^{-1}(w)$.~\footnote{Here \(\alpha'^{-1}(w)=\{x\in I\setminus\{s\}:\alpha'(x)=w\}\).}
These calls follow edges by the definition of a
leaf assignment, and every leaf is informed exactly once.  Thus the modified
protocol has load vector $\vect{p}'$ and finishes by round $t$.

Repeated tightening must stop, because a tightening changes the sum of squared
loads $\sum_{w\in K}p_w^2$ by
\( (p_u-1)^2+(p_v+1)^2-p_u^2-p_v^2
 =-2(p_u-p_v-1)<0 \).
Starting with $\Pi$, apply the preceding transformation whenever the
current load vector is not balanced. Each step preserves the deadline and
strictly decreases the nonnegative integer $\sum_{w\in K}p_w^2$. The process
therefore terminates with a protocol in leaf normal form whose load vector
admits no tightening, and hence is balanced.
\end{proof}

\subsection{The algorithm for a source in the clique}
\label{subsec:-source-clique}

We characterise broadcasts from a clique source by a packing condition
that depends only on the load vector of the assignment.

\subsubsection{One-root packing}

We connect an instance \((G, s \in K, t)\) of \TB\ to a packing problem.
Fix a leaf assignment \(\alpha\) and let \(p_v=|\alpha^{-1}(v)|\) for every \(v\in K\).
A clique vertex $v$ must reserve $p_v$ rounds for its assigned leaves.
Each additional leaf reduces the time available for calls within the clique by one round
and doubles the weight $2^{p_v}$ used in the following test.

\begin{definition}
\label{def:one-root-packing}
Consider an instance $(G,s\in K,t)$ of \TB, and let $\alpha:I\to K$ be a leaf assignment.
Put $p_v=|\alpha^{-1}(v)|$ for every $v\in K$.
We say $(G,s\in K,t)$ admits a \emph{one-root packing} at \(\{s\}\) with respect to $\alpha$ if
\(\sum_{v\in K}2^{p_v}\le 2^t\).
\end{definition}

The sum is the star-matching cost of
Hovhannisyan~\cite[Definition~3.3.4]{Hovhannisyan24}.
The test places the items of sizes $2^{p_v}$ in a single bin of
capacity $2^t$ with designated root $s$. It can be checked by summing
the weights. We next prove that the bound is exact for each fixed
assignment.

\subsubsection{Reducing to one-root packing}

In this subsection, we show that the existence of a broadcast from a clique source is equivalent to the existence of a one-root packing with respect to some balanced assignment.

\begin{lemma}[Broadcasting as a one-root packing]
\label{lem:-one-root-packing}
An instance $(G,s\in K,t)$ of \TB\ is a \yes-instance if and only if there exists a balanced assignment $\alpha$ such that ${(G,s\in K,t)}$ admits a one-root packing at \(\{s\}\) with respect to $\alpha$.
\end{lemma}

\begin{proof}
We first prove a stronger statement for a fixed leaf assignment $\alpha$,
which need not be balanced. This allows us to restrict $\alpha$ to
smaller instances during the induction.

For the induction, let $H$ be a connected split graph with partition
$(Q,X)$, source $r\in Q$, deadline $h\ge0$, and a leaf assignment
$\alpha:X\to Q$. Put $p_v=|\alpha^{-1}(v)|$ for $v\in Q$.
We prove that a broadcast of $H$ from $r$ respecting $\alpha$ finishes
within $h$ rounds if and only if $\sum_{v\in Q}2^{p_v}\le2^h$.
The notation $(Q,X,r,h,\alpha)$ will also describe the recursive inputs
below: each uses a subset of the clique and the leaves assigned to it,
with the assignment restricted accordingly.

\smallskip
\noindent ($\Rightarrow$) We prove necessity by induction on $h$,
simultaneously for every clique $Q$, every source $r\in Q$, and every
leaf assignment $\alpha:X\to Q$.
If $h=0$, no call can be made.
Hence $Q=\{r\}$ and $X=\emptyset$, so $p_r=0$ and
$\sum_{v\in Q}2^{p_v}=1=2^h$.

Now let $h\ge1$ and assume the induction hypothesis for $h-1$.  
Consider a broadcast from $r$ that respects the assignment and finishes within $h$ rounds.  By
Observation~\ref{obs:no-waiting}, we may assume that no vertex with an
uncalled child waits.  If the broadcast makes no call, then again $Q=\{r\}$
and $p_r=0$, and the required inequality is immediate. 
Otherwise $r$ calls in round $1$.
We distinguish two cases according to the recipient of this call.

\emph{Case 1. The first call is to a leaf $x\in\alpha^{-1}(r)$.}
Since the broadcast respects $\alpha$, the leaf $x$ makes no calls.
Delete $x$ and its call, shift every later round one position earlier, and restrict $\alpha$ to $X\setminus\{x\}$.
This gives a broadcast of $H-x$ from $r$ within $h-1$ rounds in which $r$ has load $p_r-1$ and every other vertex keeps its load.  
The induction hypothesis applied to this broadcast gives
\(2^{p_r-1}+\sum_{v\ne r}2^{p_v}\le 2^{h-1}\).
Multiplying by two yields $2^{p_r}+2\sum_{v\ne r}2^{p_v}\le2^{h}$, and the
left-hand side is at least $\sum_{v\in Q}2^{p_v}$.

\emph{Case 2. The first call is to a clique vertex $w$.} Let $B$ be the branch rooted at
$w$, and put $Q_2=Q\cap B$ and $Q_1=Q\setminus Q_2$.  Because the broadcast
respects $\alpha$, every leaf in $\alpha^{-1}(Q_2)$ lies in $B$, whereas every
leaf in $\alpha^{-1}(Q_1)$ lies outside $B$.
Delete the call $r\to w$ and shift rounds $2,\ldots,h$ one position earlier.
Restricting the resulting schedule to $B$ and its complement gives two
broadcasts: one of $Q_2\cup\alpha^{-1}(Q_2)$ from $w$ and one of
$Q_1\cup\alpha^{-1}(Q_1)$ from $r$, each finishing within $h-1$ rounds and
respecting the corresponding restriction of $\alpha$.  The induction
hypothesis bounds each of
$\sum_{v\in Q_1}2^{p_v}$ and $\sum_{v\in Q_2}2^{p_v}$ by $2^{h-1}$, and adding
the two gives $\sum_{v\in Q}2^{p_v}\le2^{h}$.  This proves the forward direction.

\smallskip
\noindent ($\Leftarrow$) Assume that $\sum_{v\in Q}2^{p_v}\le 2^h$.
We prove sufficiency by induction on $h$, again for every choice of
clique, source and leaf assignment.
If $h=0$, then $\sum_{v\in Q}2^{p_v}\le1$.  
Every summand is at least $1$, so there is exactly one of them and it equals $1$; that is,
$Q=\{r\}$ and $p_r=0$.  
The source is informed at the outset, so there is nothing to do.

Consider $h\ge1$ and assume the induction hypothesis for $h-1$.
If \(|Q| = 1\) then $2^{p_r}\le2^{h}$, so $p_r\le h$.  Let $r$ call the leaves in $\alpha^{-1}(r)$ one per round.
In the remaining proof, we consider the case when $|Q|\ge2$.
Suppose $\sum_{v\in Q}2^{p_v}\le2^{h-1}$.  
The induction hypothesis applies to the instance on $Q$ with the same source and deadline $h-1$.
The resulting broadcast finishes within $h-1$ rounds and hence also within $h$ rounds.
Thus, whenever the current deadline is not tight, we may decrease it without changing the instance.

In the rest of the proof, we assume $|Q|\ge2$ and $\sum_{v\in Q}2^{p_v}>2^{h-1}$. 
The sum is too large for the induction hypothesis to be applied to $Q$ as a whole, so we partition $Q$ instead.
We require a partition into a part $Q_1$ containing $r$ and a part $Q_2$, with $\sum_{v\in Q_1}2^{p_v}\le2^{h-1}$ and $\sum_{v\in Q_2}2^{p_v}\le2^{h-1}$.
Given such a partition, $r$ can spend round $1$ calling a vertex of $Q_2$, and the induction hypothesis then gives a broadcast for each part within the remaining $h-1$ rounds.
We construct the partition greedily. 
Regard each vertex $v\in Q$ as an
item of size $2^{p_v}$, and create two bins of capacity $2^{h-1}$.  Process the
items in non-increasing order of size, placing each in either bin with
sufficient unused capacity.  Every item fits individually: the other
$|Q|-1\ge1$ items contribute at least one to the total, so $2^{p_v}<2^h$ and hence $2^{p_v}\le2^{h-1}$.
If an item of size $2^q$ fitted in neither bin, the unused capacity of each bin would be a multiple of $2^q$ smaller than $2^q$, and hence would be
zero.  Both bins would therefore be full.
This would contradict $\sum_{v\in Q}2^{p_v}\le2^h$, since the current item would still be unpacked.
Thus the greedy algorithm produces a packing $\pi$.

Let $Q_1$ be the vertices placed in the same bin as $r$, and let $Q_2=Q\setminus Q_1$.
Then $\sum_{v\in Q_1}2^{p_v}$ and $\sum_{v\in Q_2}2^{p_v}$ are each at most $2^{h-1}$. 
Moreover $Q_2\ne \emptyset$: otherwise $Q_1=Q$
and $\sum_{v\in Q}2^{p_v}\le2^{h-1}$, contrary to the assumption.  
%Both parts are cliques, being subsets of $Q$, and the sums over them are at most $2^{h-1}$.
Choose any vertex $w\in Q_2$.
Since $Q$ is a clique, $rw\in E(H)$, and because the
induction hypothesis holds for every source, it applies to $Q_2$ with source
$w$.  For $i\in\{1,2\}$, let $\alpha_i$ be the restriction of $\alpha$ to
$\alpha^{-1}(Q_i)$.  The induction hypothesis supplies a broadcast $\Pi_1$ of
$Q_1\cup\alpha^{-1}(Q_1)$ from $r$ within $h-1$ rounds and a broadcast
$\Pi_2$ of $Q_2\cup\alpha^{-1}(Q_2)$ from $w$ within $h-1$ rounds.  We combine
them as follows: in round $1$ the vertex $r$ calls $w$, and for
$2\le i\le h$ round $i$ consists of round $i-1$ of $\Pi_1$ together with
round $i-1$ of $\Pi_2$.

The combined schedule is a valid protocol.  Every call either joins two
vertices of $Q$ or goes from a clique vertex to one of its assigned leaves, so
it follows an edge of $H$.  From round $2$ onward, $\Pi_1$ uses only vertices
of $Q_1\cup\alpha^{-1}(Q_1)$, whereas $\Pi_2$ uses only vertices of
$Q_2\cup\alpha^{-1}(Q_2)$.  These two vertex sets are disjoint, so no
caller or receiver is used twice in the same round.  The only call in round
$1$ is $r\to w$.  At the start of round $2$, both $r$ and $w$ are informed,
so $\Pi_1$ and $\Pi_2$ can run in parallel for $h-1$ rounds.  Thus every
vertex of $Q$ and every assigned leaf is informed by the end of round $h$.
Whenever a recursive protocol finishes early, its remaining rounds are taken to be empty.
Both recursive broadcasts respect their restricted assignments, so their
combination respects $\alpha$.  
This completes the induction for a fixed assignment.

For the original instance, Lemma~\ref{lem:-balanced-assignment-equivalence}
gives a balanced assignment respected by a successful broadcast whenever
one exists. Necessity gives the one-root packing for this assignment.
Conversely, sufficiency constructs a broadcast from any balanced
assignment that passes the test.
\end{proof}

\subsubsection{Choosing a balanced assignment when \(s \in K\)}

The next lemma follows from
Claim~\ref{claim:properties-balanced-load-vector}(\ref{item:-balanced-exponential})
and Definition~\ref{def:one-root-packing}.

\begin{lemma}
\label{lem:-one-root-balanced-independence}
       Consider an instance ${(G,s\in K,t)}$ of \TB, and let 
       \(\alpha\) be a balanced assignment.
       If ${(G,s\in K,t)}$ admits a one-root packing at \(\{s\}\) with respect to $\alpha$, 
       then it admits a one-root packing {at} \(\{s\}\) with respect to any balanced assignment.
\end{lemma}

\subsubsection{The complete algorithm}
\label{subsubsec:-complete-clique}

Algorithm~\ref{alg:-clique-capacity} constructs the broadcast for a
fixed assignment. We store a schedule as a list of calls with their
rounds, treating any unused rounds at the end as empty.

\begin{algorithm}[t]
\caption{\textsc{CliqueBroadcast}($Q,X,r,h,\alpha$)}
\label{alg:-clique-capacity}
\begin{algorithmic}[1]
\Require A clique $Q$, a set $X$ of vertices assigned as leaves, a source $r\in Q$, a deadline $h\ge0$, and a leaf assignment $\alpha:X\to Q$.
\Ensure A broadcast from $r$ that respects $\alpha$ and finishes
        within $h$ rounds, or \textsc{No} if none exists.
    \State $m\gets |Q|+|X|$
    \If{$h=0$}
        \State \Return the empty schedule if $m=1$, and \textsc{No} otherwise
    \EndIf
    \If{$|Q|=1$}
        \State \Return calls from $r$ to $X$, one per round, if $|X|\le h$, and \textsc{No} otherwise
    \EndIf
    \If{$h\ge m-1$}
        \State \Return the schedule in which $r$ calls $Q\setminus\{r\}$, then each $x\in X$
               receives a call from $\alpha(x)$, with one call per round in total
    \EndIf
    \State $W\gets\sum_{v\in Q}2^{|\alpha^{-1}(v)|}$
    \If{$W>2^h$}
        \State \Return \textsc{No}
    \EndIf
    \While{$W\le 2^{h-1}$}
    \State $h\gets h-1$
    \EndWhile
    \State create two bins of capacity $2^{h-1}$
    \State process $v\in Q$ in non-increasing order of
           $|\alpha^{-1}(v)|$, placing each in a bin with at least
           $2^{|\alpha^{-1}(v)|}$ unused capacity; let $\pi(v)$ be its bin
    \State set $Q_1=\pi^{-1}(\pi(r))$ and $Q_2=Q\setminus Q_1$
    \State choose any vertex $w\in Q_2$
    \State for $i\in\{1,2\}$, set $X_i=\alpha^{-1}(Q_i)$ and let
           $\alpha_i$ be the restriction of $\alpha$ to $X_i$
    \State $\Pi_1\gets\Call{CliqueBroadcast}{Q_1,X_1,r,h-1,\alpha_1}$
    \State $\Pi_2\gets\Call{CliqueBroadcast}{Q_2,X_2,w,h-1,\alpha_2}$
    \State pad $\Pi_1$ and $\Pi_2$ with empty rounds at the end to length $h-1$
    \State let round $1$ of $\Pi$ consist of the call $r\to w$
    \For{$i=2,\ldots,h$}
        \State let round $i$ of $\Pi$ consist of round $i-1$ of $\Pi_1$ and
               round $i-1$ of $\Pi_2$, run in parallel
    \EndFor
    \State \Return $\Pi$
\end{algorithmic}
\end{algorithm}

%We now combine the balanced-assignment computation with the fixed-assignment clique-broadcast procedure to solve the clique-source case.
%The independent-source algorithm will reuse the fixed-assignment procedure within each branch, with the assignment restricted to that branch.

\Needspace{4\baselineskip}
\begin{theorem}
\label{thm:-clique-source-criterion}
For $s\in K$, we can decide \TB\ in $O(n^4)$ time and construct a
broadcast within $t$ rounds in the same time whenever one exists.
\end{theorem}
\begin{proof}
Compute a balanced assignment $\alpha$ using
Lemma~\ref{lem:-balanced-assignment-algorithm} and run
Algorithm~\ref{alg:-clique-capacity} on $(K,I,s,t,\alpha)$.

Consider a recursive call with $m=|Q|+|X|$ and any fixed assignment.
For $h=0$ only a single vertex is feasible. If $|Q|=1$, the source
must call all $|X|$ leaves itself. For $h\ge m-1$, informing the other
clique vertices first and then the leaves takes $m-1$ calls and
respects the assignment. In the remaining cases the algorithm
rejects exactly when the fixed-assignment test proved in
Lemma~\ref{lem:-one-root-packing} fails.

If the test passes, the loop decreases $h$ while the same assignment
remains feasible with deadline $h-1$. Since $|Q|\ge2$, the loop stops
with $h\ge1$ and $2^{h-1}<W\le2^h$. The two-bin construction in
Lemma~\ref{lem:-one-root-packing} then gives two nonempty parts.
After the first call, the two recursive schedules run in parallel.
Padding either schedule with empty rounds preserves its finishing
time. This proves correctness for a fixed assignment.

If ${(G,s\in K,t)}$ is a \yes-instance,
Lemma~\ref{lem:-one-root-packing} gives a balanced assignment
$\alpha'$ admitting a one-root packing.
Lemma~\ref{lem:-one-root-balanced-independence} implies that the
computed assignment $\alpha$ also admits a one-root packing.
Thus its load vector ${\vect{b}}$, given by ${b_v=|\alpha^{-1}(v)|}$, satisfies
${\sum_{v\in K}2^{b_v}}\le2^t$, and
Algorithm~\ref{alg:-clique-capacity} constructs a broadcast respecting
$\alpha$ that finishes within $t$ rounds.
Conversely, every broadcast returned by this algorithm meets the deadline.  

\emph{Running time.}
Let $n$ denote the size of the original graph, including when the
algorithm is called on a smaller branch. Each invocation that recurses
splits its clique into two disjoint nonempty parts. Hence a call
starting with clique $Q$ generates a full binary tree with at most
$|Q|$ leaves and at most $2|Q|-1$ invocations in total. Decreasing
the deadline in the loop creates no additional invocations.

Excluding recursive calls, each invocation takes at most $O(n^3)$
time. Computing the loads and the sum $W$ requires at most $n$
terms of $O(n)$ bits each. The loop makes at most $n$ comparisons
with powers of two. Sorting the vertices by load and placing them
in the two bins takes at most $O(n^2)$ comparisons and updates, each
costing at most $O(n)$ time. Combining the schedules only requires
shifting and copying at most $n-1$ call records.
Thus the fixed-assignment procedure takes $O(|Q|n^3)$ time.
For $Q=K$ this is $O(n^4)$, as is the initial computation of a balanced
assignment by Lemma~\ref{lem:-balanced-assignment-algorithm}.
\end{proof}

\subsection{The algorithm for a source in the independent set}
\label{subsec:-source-independent}

When the source lies in $I$, each of its calls starts a separate
branch. We first characterise the resulting packing problem in
Lemma~\ref{lem:-fixed-load-rooted-packing}. Here two balanced
assignments may give different answers, so the analogue of
Lemma~\ref{lem:-one-root-balanced-independence} fails.
Section~\ref{subsec:balanced-assignemt-independent} describes the loads
available at neighbours of the source. Section~\ref{subsec:-greedy}
shows how to choose the roots and their loads, and
Section~\ref{subsec:-independent-algorithm} gives the complete algorithm.

\subsubsection{Multi-root packing}
\label{subsubsec:multi-root-packing}

We connect the original instance ${(G,s\in I,t)}$ to a packing problem.
For now, fix a leaf assignment $\alpha$ and write $p_v=|\alpha^{-1}(v)|$ for $v\in K$.
Consider a broadcast respecting $\alpha$ that finishes within $t$ rounds.
Let $R$ be the set of neighbours that $s$ calls directly. Each call starts a
branch of the broadcast tree. By Observation~\ref{obs:no-waiting}, we
may schedule these calls in rounds $1,\ldots,|R|$.
We use \(\binom{N(s)}{\le t}\) for the family of nonempty subsets of \(N(s)\) of size at most \(t\).

The branch opened by the source's call in round $j$ has $t-j$ rounds remaining.  
We therefore associate with it a bin of capacity $2^{t-j}$.
The resulting bin capacities are $2^{t-1},2^{t-2},\ldots,2^{t-|R|}$.
As before, we represent each clique vertex $v$ by an item of size $2^{p_v}$.

\begin{definition}[Multi-root packings]
\label{def:rooted-packing}
Consider an instance ${(G,s\in I,t)}$ of \TB, a subset \(R \in \binom{N(s)}{\le t}\), and let
$\alpha:I\setminus\{s\}\to K$ be a leaf assignment.
Put $p_v=|\alpha^{-1}(v)|$ for every $v\in K$.
A \emph{multi-root packing} of ${(G,s\in I,t)}$ at \(R\) with respect to $\alpha$ consists of an ordered tuple $(r_1,\ldots,r_{|R|})$ of vertices of $R$ and a function $\pi:K\to\{1,\ldots,|R|\}$
such that
\[
 \pi(r_j)=j \qquad\text{and} \sum_{\substack{v\in K\\ \pi(v)=j}}2^{p_v}\le 2^{t-j}
 \qquad\text{for every }j\in\{1,\ldots,|R|\}.
\]
\end{definition}

% !TEX root = ./main.tex
% Example showing two balanced assignments with different multi-root packing outcomes.
\begin{figure}[t]
\centering
\resizebox{0.94\textwidth}{!}{%
\begin{tikzpicture}[
  vertex/.style={circle,fill=black,minimum size=4pt,inner sep=0pt},
  pendant/.style={circle,draw=black,fill=white,minimum size=7mm,
                  inner sep=0pt,font=\small},
  edge/.style={black,line width=0.6pt},
  vlabel/.style={font=\small},
  ilabel/.style={font=\small}
]

% The rectangle denotes the clique; its internal edges are omitted.
\draw[line width=0.4pt] (-0.5,3.50) rectangle (11.85,4.20);

% Clique vertices and pendant positions.
\foreach \i/\x in {1/0,2/2.2,3/4.4,4/6.6,5/8.8,6/11.0}
  \coordinate (c\i) at (\x,3.85);
\foreach \i/\x in {1/0,2/2.2,3/4.4,4/6.6,5/8.8,6/11.0}
  \coordinate (b\i) at (\x,5.15);
\coordinate (ss) at (2.2,1.15);
\coordinate (xx) at (5.1,1.15);

% Edges from the source and the flexible leaf.
\foreach \i in {1,2,3}
  \draw[edge] (ss) -- (c\i);
\draw[edge] (xx) -- (c1);
\draw[edge] (xx) -- (c4);
\foreach \i in {1,...,6}
  \draw[edge] (c\i) -- (b\i);

% Clique vertices and labels.
\foreach \i in {1,...,6}
  \node[vertex] at (c\i) {};
\foreach \i/\x in {1/0,2/2.2,3/4.4,4/6.6,5/8.8,6/11.0}
  \node[vlabel,right=2pt] at (c\i) {$v_\i$};

% Source and flexible independent-set vertex.
\node[vertex] at (ss) {};
\node[vertex] at (xx) {};
\node[ilabel,below=4pt] at (ss) {$s$};
\node[ilabel,below=4pt] at (xx) {$x$};

% Each numbered circle abbreviates that many private leaves.
\node[pendant] at (b1) {$6$};
\node[pendant] at (b2) {$4$};
\node[pendant] at (b3) {$5$};
\node[pendant] at (b4) {$6$};
\node[pendant] at (b5) {$7$};
\node[pendant] at (b6) {$4$};

\end{tikzpicture}%
}
\caption{Two balanced assignments for $t=9$. The rectangle marks
the clique $K=\{v_1,\ldots,v_6\}$. Each numbered circle counts the
private leaves assigned to the clique vertex directly below it.
Let $\alpha(x)=v_1$ and $\alpha'(x)=v_4$. Under $\alpha$, the source
calls its three neighbours $v_1,v_2,v_3$ in that order in rounds
$1,2,3$. The bins $\{v_1,v_5\}$, $\{v_2,v_4,v_6\}$ and $\{v_3\}$
have total weights $256$, $96$ and $32$, respectively, and give a
packing at $R=N(s)$. Under $\alpha'$, no allowed root set admits
a multi-root packing.}
\label{fig:split-rooted-packing-example}
\end{figure}
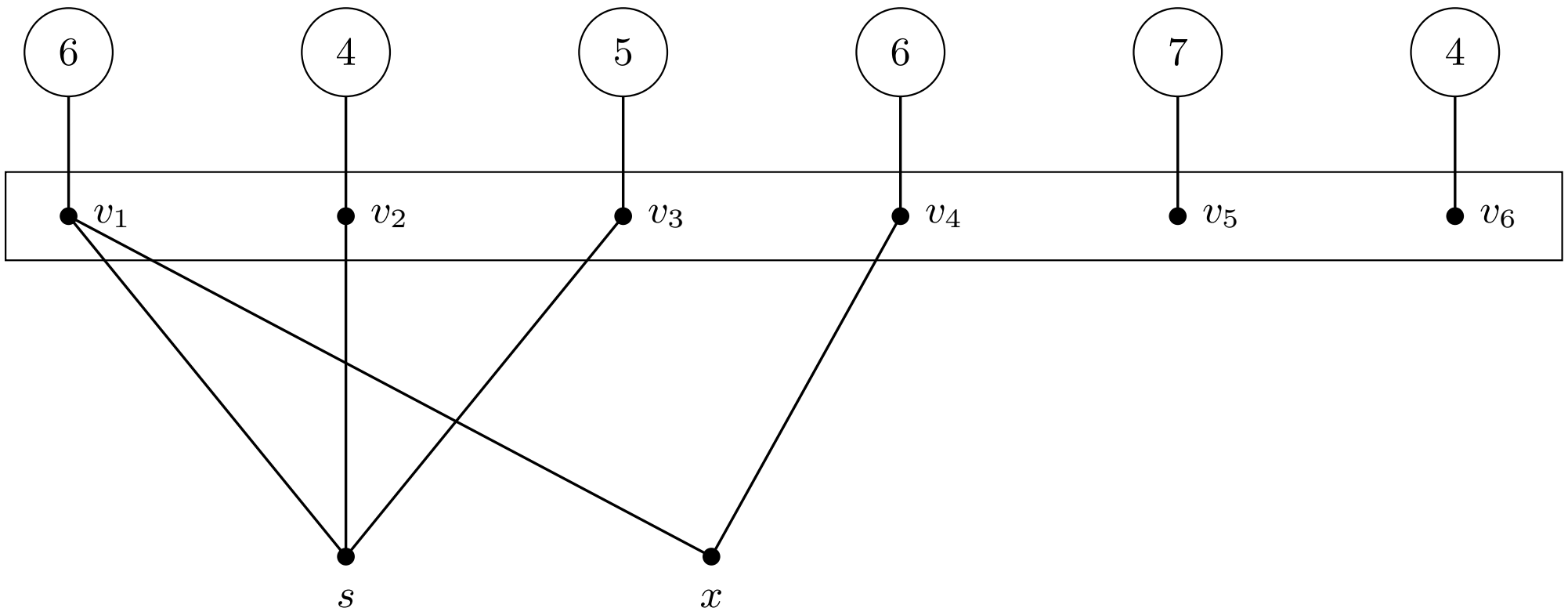

We call $R=\{r_1,\ldots, r_{|R|}\}$ the \emph{root set} of the packing.
Given $R$ and $\pi$, we recover $r_j$ as the unique vertex of $R$ mapped to $j$.
The index $j$ records the round in which the source calls $r_j$.
Thus $\pi(v)=j$ means that $v$ belongs to the branch rooted at $r_j$,
which has $t-j$ rounds remaining.

In Figure~\ref{fig:split-rooted-packing-example}, let $\alpha(x)=v_1$
and assign every private leaf to its unique neighbour. For $t=9$
and $R=N(s)=\{v_1,v_2,v_3\}$, the three bins have capacities
$256$, $128$ and $64$. The placement
$\{v_1,v_5\}$, $\{v_2,v_4,v_6\}$, $\{v_3\}$ uses $256$, $96$ and
$32$ units, respectively.

\Needspace{8\baselineskip}
For a given root set $R$, we must choose both the order of the roots
and the placement of the remaining clique vertices.

\begin{restatable}{lemma}{SplitAltRootedPacking}
\label{lem:-rooted-packing}
Given an instance $(G,s\in I,t)$ of \TB\ with $1\le t<n$,
a set $R\in\binom{N(s)}{\le t}$ and a leaf assignment
$\alpha:I\setminus\{s\}\to K$, we can construct a multi-root packing
at $R$ respecting $\alpha$, or decide that none exists, in $O(n^4)$ time.
\end{restatable}
\deferredproof{subsubsec:proof-rooted-packing}

For a fixed leaf assignment \(\alpha\) and root set \(R\), put \(p_v=|\alpha^{-1}(v)|\) for each \(v\in K\). The following inequalities characterise exactly when a multi-root packing at \(R\) with respect to \(\alpha\) exists:
\begin{equation}
\label{eq:-rooted-packing-test}
\begin{aligned}
&\text{for every }q\in\{0,\ldots,t-1\},\ 
  \max\{0,d_q+h_q-c_q\}\le \eta_q\le h_q,\text{ where}\\
&h_q=\min\{|R|,t-q\},\ \eta_q=|\{v\in R:p_v\ge q\}|,\
d_q=\frac{1}{2^q}\sum_{\substack{v\in K,\\ p_v\ge q}}2^{p_v},\text{ and}\  c_q=\frac{1}{2^q}\sum_{j=1}^{h_q}2^{t-j}.
\end{aligned}
\end{equation}
These quantities describe the packing at a fixed size threshold $2^q$. 
The bins with capacity at least $2^q$ are exactly the first $h_q$ bins, and their total capacity, measured in units of $2^q$, is $c_q$.
The total size of all items of size at least $2^q$, in the same units, is $d_q$.
At $q=t-1$, we have $h_q=c_q=1$, so the two inequalities give
$d_q\le\eta_q\le1$. An item of load at least $t$ would contribute
at least two to $d_q$, and is therefore excluded. With this size
bound, the upper inequalities $\eta_q\le h_q$ ensure that each root
fits its bin when the roots are ordered by non-increasing load.

The lower bound accounts for the space needed by the other roots. Each of the $h_q$ eligible bins must contain a root. Of these, $\eta_q$ roots are already counted among the large items; the other $h_q-\eta_q$ roots have size less than $2^q$. Since bin capacities and large-item sizes are multiples of $2^q$, the large items must leave at least one unit of size $2^q$ in each of those bins for its smaller root. Thus the large items can use at most $c_q-(h_q-\eta_q)$ units of capacity, which gives $d_q\le c_q-h_q+\eta_q$, exactly the lower bound.
The proof of Lemma~\ref{lem:-rooted-packing} constructs a packing whenever these inequalities hold.

For the second assignment $\alpha'$ in
Figure~\ref{fig:split-rooted-packing-example}, set $\alpha'(x)=v_4$.
The previous placement now puts $2^4+2^7+2^4=160$ units in bin 2,
whose capacity is $128$. In fact, no choice of root set or placement
works. At $q=7$, only $v_4$ and $v_5$ have load at least seven, and
neither is adjacent to $s$. Thus $d_7=2$ and $\eta_7=0$ for every
nonempty $R\subseteq N(s)$. The pair $(h_7,c_7)$ is $(1,2)$ if
$|R|=1$ and $(2,3)$ otherwise. In both cases
\eqref{eq:-rooted-packing-test} requires $\eta_7\ge1$, a contradiction.

\subsubsection{Reducing to multi-root packing}
\label{subsec:-fixed-assignment-roots}

The next lemma extends Lemma~\ref{lem:-one-root-packing} to a source
in the independent set.

\begin{lemma}[Broadcasting as a multi-root packing]
\label{lem:-fixed-load-rooted-packing}
An instance ${(G,s\in I,t)}$ of \TB\ with \(n\ge2\) is
a \yes-instance if and only if there exists a balanced assignment $\alpha$ and a set \(R \in \binom{N(s)}{\le t}\)
such that ${(G,s\in I,t)}$ admits a multi-root packing at \(R\) with respect to $\alpha$.
\end{lemma}
\begin{proof}
\noindent \((\Rightarrow)\)
Suppose that ${(G,s\in I,t)}$ is a \yes-instance.
By Lemma~\ref{lem:-balanced-assignment-equivalence}, there is
a balanced assignment $\alpha$ and a broadcast respecting $\alpha$
that finishes within $t$ rounds. Put $p_v=|\alpha^{-1}(v)|$ for $v\in K$. 
By Observation~\ref{obs:no-waiting}, we may assume that no vertex with an
uncalled child waits.  Let $d$ be the number of children of $s$ in the
broadcast tree.  The source calls these children in rounds $1,2,\ldots,d$;
denote the child called in round $j$ by $r_j$.  These vertices are distinct
members of $N(s)$, and $d\le\min\{t,|N(s)|\}$.

For each $j$, let $Q_j$ be the set of clique vertices in the branch rooted at
$r_j$.  The sets $Q_1,\ldots,Q_d$ partition $K$.  After the call to $r_j$,
the branch has $t-j$ rounds remaining.  Restricted to this branch, the
protocol broadcasts from $r_j$ to the vertices of $Q_j$ and to the leaves
assigned to them by $\alpha$. 
The fixed-assignment equivalence
proved in Lemma~\ref{lem:-one-root-packing}
therefore gives
\(\sum_{v\in Q_j}2^{p_v}\le 2^{t-j}\).
Assigning the items in $Q_j$ to bin $j$ yields a multi-root packing.

\noindent \((\Leftarrow)\) Suppose that a balanced assignment $\alpha$ and a multi-root packing of order $d$ of ${(G,s\in I,t)}$ with respect to $\alpha$ are given.
Put $p_v=|\alpha^{-1}(v)|$ for $v\in K$. 
Let $Q_j$ be the set of
clique vertices assigned to bin $j$, whose selected root is $r_j$.  Since
\(\sum_{v\in Q_j}2^{p_v}\le 2^{t-j}\),
the fixed-assignment equivalence proved in
Lemma~\ref{lem:-one-root-packing} guarantees a broadcast from
$r_j$ of $Q_j$ and its assigned leaves within $t-j$ rounds.
Algorithm~\ref{alg:-clique-capacity}, applied to $Q_j$, source $r_j$,
and the restriction of $\alpha$, constructs such a broadcast.  Let $s$ call $r_j$ in round $j$, and start the resulting
branch protocol in round $j+1$.  The sets
$Q_j\cup\alpha^{-1}(Q_j)$ are pairwise disjoint, so all branch protocols can run in parallel without
conflicting calls.  The resulting broadcast is in leaf normal form, informs
every $x\in I\setminus\{s\}$ from $\alpha(x)$, and finishes within $t$ rounds.
\end{proof}

The backward direction also constructs a broadcast from a packing.
The time bound in the proof of Theorem~\ref{thm:-clique-source-criterion}
is $O(|Q_j|n^3)$ for the branch with clique $Q_j$, where $n$ is the
order of the original graph. Since the $Q_j$ partition $K$, all
branch schedules together take $O(|K|n^3)=O(n^4)$ time to construct.

As mentioned before, the analogue of Lemma~\ref{lem:-one-root-balanced-independence} fails.
Our remaining task is therefore to find a
balanced assignment $\alpha$ and a subset \(R \in \binom{N(s)}{\le t}\) such that  \((G, s \in I, t)\) admits a multi-root packing at \(R\) with respect to \(\alpha\), or determine that no such choices exist.

\subsubsection{Finding two critical assignments when \(s \in I\)}
\label{subsec:balanced-assignemt-independent}

In Figure~\ref{fig:split-rooted-packing-example}, assigning $x$ to
$v_1$ or $v_4$ gives $v_1$ load $7$ or $6$, respectively.
Only the first choice admits a packing. To describe the choices
available to the source, we restrict the load vector to $N(s)$.

\Needspace{5\baselineskip}
\begin{definition}[Neighbour-load vector]
       Consider an instance \((G, s\in I, t)\) of \TB.
       For a leaf assignment with load vector $\vect{p}$, we call $[p_v:v\in N(s)]$ the \emph{neighbour-load vector}.
We call the entries of this vector in nondecreasing order the \emph{sorted neighbour-load list}.
\end{definition}

Consider the load vectors $\vect{p}^{\alpha}=[7,4,5,6,7,4]$ and $\vect{p}^{\alpha'}=[6,4,5,7,7,4]$.
Both assignments are balanced and, as implied by Claim~\ref{claim:properties-balanced-load-vector}~(\ref{item:-balanced-sorted-loads}), have the same sorted load list $\langle 4,4,5,6,7,7\rangle$.
The sorted neighbour-load lists in these cases are $\langle 4,5,7\rangle$ and $\langle 4,5,6\rangle$, respectively.
Claim~\ref{claim:properties-balanced-load-vector}~(\ref{item:-balanced-coordinate-difference}) shows that,
at any fixed clique vertex, the loads across all balanced assignments take at most two consecutive integer values.
We aim to represent the possible neighbour loads without enumerating all balanced assignments.
We compute a set $L_v$ for each vertex $v \in N(s)$,
with two guarantees.
\begin{enumerate}
\item For any choice $c_v\in L_v$ at every neighbour, some balanced assignment attains all these loads simultaneously.
\item Every sorted list of neighbour loads arising from a balanced assignment is attained by some permitted combination.
\end{enumerate}

Considering the first guarantee and Claim~\ref{claim:properties-balanced-load-vector}~(\ref{item:-balanced-coordinate-difference}), we know that
$L_v$ is a singleton set (i.e. $\{a_v\}$) or a pair of two consecutive integers (i.e. $\{a_v,a_v+1\}$). 
The second guarantee concerns sorted lists, rather than the loads at each named vertex.
Thus $L_v$ need not contain every load that $v$ can
receive in an arbitrary balanced assignment. 
In other words, take any balanced assignment and sort its loads on \(N(s)\). 
There must be some choice of one value \(c_v\in L_v\) for each \(v\in N(s)\) whose values, when sorted, give the same list.
The sorted list suffices because the packing test depends only on the
multiset of clique loads and the loads of the selected roots. All
balanced assignments have the same multiset of clique loads.

\begin{restatable}[Computing the allowed neighbour loads]{lemma}{feasibleBalancedLoads}
\label{lem:-neighbour-load-choices}
Given an instance $(G,s\in I,t)$ of \TB, we can compute in $O(n^4)$
time balanced assignments $\gamma,\delta$ and sets $L_v=\{a_v,b_v\}$
for every $v\in N(s)$, where $a_v=|\delta^{-1}(v)|$ and
$b_v=|\gamma^{-1}(v)|$, such that $a_v\le b_v\le a_v+1$ and the
following properties hold.
\begin{enumerate}
\item For every choice $c_v\in \{a_v,b_v\}$, 
$v\in N(s)$, we can construct in $O(n^3)$ time a balanced assignment
$\alpha_c$ satisfying $|\alpha_c^{-1}(v)|=c_v$ for every $v\in N(s)$.
\item Consider any balanced assignment \(\alpha\).
      The sorted neighbour-load list arising 
      from \(\alpha\) is the sorted list of some choice
      $c_v\in \{a_v,b_v\}$, for every $v\in N(s)$.
\end{enumerate}
\end{restatable}
\deferredproof{subsubsec:proof-neighbour-load-choices}

The assignments used to define these sets have distinct roles. The algorithm first computes balanced assignments $\beta$ and $\gamma$ that minimise and maximise, respectively, the total load on $N(s)$. It then obtains $\delta$ from $\beta$ by balanced exchanges that preserve the sorted neighbour-load list of $\beta$ and align its loads with those of $\gamma$. Thus, for each $v\in N(s)$, $a_v=|\delta^{-1}(v)|\le b_v=|\gamma^{-1}(v)|\le a_v+1$, and $L_v=\{a_v,b_v\}$. The full load vector of $\delta$ supplies the common sorted clique-load list $\vect{\ell}$. 

\subsubsection{Finding a balanced assignment and roots for multi-root packing}
\label{subsec:-greedy}

We now combine the two preceding results. 
By Lemma~\ref{lem:-fixed-load-rooted-packing}, an instance $(G,s\in I,t)$ is a \yes-instance of \TB\ if and only if there exist a balanced assignment $\alpha$ and a root set $R\in\binom{N(s)}{\le t}$ such that it admits a multi-root packing at $R$ with respect to $\alpha$.
For a fixed pair $(\alpha,R)$, Lemma~\ref{lem:-rooted-packing} determines in polynomial time whether such a packing exists and constructs one when it does.
The challenge is to find a suitable pair $(\alpha,R)$: an arbitrary balanced assignment need not admit a packing, and we cannot search by enumerating all balanced assignments. 
Algorithm~\ref{alg:-choose-roots} takes \((G,s,t)\) and the assignments \(\gamma,\delta\) and sets \(L_v\) guaranteed by Lemma~\ref{lem:-neighbour-load-choices}. It returns a balanced assignment, a root set, and a multi-root packing, or reports that no such assignment and root set exist.

The test in \eqref{eq:-rooted-packing-test} depends on the sorted list of all clique loads through \(d_q\), and on the selected root loads through \(\eta_q\). All balanced assignments have the same sorted clique-load list, so sorting \([|\delta^{-1}(v)|:v\in K]\) gives \(\vect{\ell}\), from which every \(d_q\) can be computed. For a candidate prefix of \(j\) roots with trial loads \(g_1,\ldots,g_j\), compute \(d_q=\sum_{\ell_i\ge q}2^{\ell_i-q}\), \(\eta_q=|\{i\le j:g_i\ge q\}|\), \(h_q=\min\{j,t-q\}\), and \(c_q=\sum_{k=1}^{h_q}2^{t-k-q}\), for every \(q\in\{0,\ldots,t-1\}\). Then check both inequalities in \eqref{eq:-rooted-packing-test}.
Since the number of roots is unknown, the algorithm tests each successive
prefix and stops as soon as one passes or no further root can be selected.

\begin{algorithm}[!htbp]
\caption{Choosing roots and their loads}
\label{alg:-choose-roots}
\begin{algorithmic}[1]
\Require An instance $(G,s\in I,t)$ of \TB\ with $1\le t<n$, balanced assignments $\gamma,\delta$, and sets $L_v=\{a_v,b_v\}$ for every $v\in N(s)$ returned by Lemma~\ref{lem:-neighbour-load-choices}
\Ensure A balanced assignment \(\alpha\), a set \(R \in \binom{N(s)}{\le t}\), and a multi-root packing \(\pi\) of \((G, s\in I, t)\) at \(R\) with respect to \(\alpha\); or \textsc{No} if no such choice exists.
    \State Sort \([|\delta^{-1}(v)| : v \in K ]\) in nondecreasing order to obtain \(\vect{\ell}\)
    \State \textbf{if} $\max_i\{\ell_i\}\ge t$ \textbf{then} \Return \textsc{No}
    \State Initialise $R\gets\emptyset$
    \For{$j=1,\ldots,\min\{t,|N(s)|\}$}
        \State set $E_j=\{v\in N(s)\setminus R:a_v\le t-j\}$
        \State \textbf{if} $E_j=\emptyset$ \textbf{then} \Return \textsc{No}
        \State choose $r_j\in E_j$ maximising $\min\{b_{r_j},t-j\}$,
               breaking ties by larger $a_{r_j}$
        \State set $g_j=\min\{b_{r_j},t-j\}$ and add $r_j$ to $R$
        %\pt{Critical change. for-loop ends here.}
        \If{the inequalities in \eqref{eq:-rooted-packing-test} hold for $(\vect{\ell},[g_1,\ldots,g_j],t)$}
            \State set $c_{r_i}=g_i$ for $1\le i\le j$ and $c_v=a_v$
       for $v\in N(s)\setminus R$
            \State using Lemma~\ref{lem:-neighbour-load-choices}(1), construct a balanced
                   assignment $\alpha$ with $|\alpha^{-1}(v)|=c_v$ for every $v\in N(s)$
       \State using Lemma~\ref{lem:-rooted-packing}
       find a multi-root packing \(\pi\) of \((G, s\in I, t)\) at $R$ with respect to $\alpha$ 
       \State \Return \(\alpha, R\) and \(\pi\)
       \EndIf
       \EndFor
    \State \Return \textsc{No}
\end{algorithmic}
\end{algorithm}

We explain the selection rule.
If \(\max_i\{\ell_i\}\ge t\), the corresponding item does not fit in the largest bin of capacity \(2^{t-1}\).
Otherwise, the algorithm selects one root at a time. For round $j$, it considers each neighbour $v\in N(s)$ not yet selected as a root. 
It is eligible if $a_v\le t-j$, and its largest allowed load for this round is \(g(v,j)=\min\{b_v,t-j\}\).
At step \(j\), the algorithm chooses an eligible neighbour \(r_j\) maximising \(g(v,j)=\min\{b_v,t-j\}\), breaking ties by larger \(a_v\) and then arbitrarily, and prescribes \(g_j=g(r_j,j)\). This is where we use \(b_v\in\{a_v,a_v+1\}\): because \(a_v\le t-j\), the truncated value \(\min\{b_v,t-j\}\) is either \(a_v\) or \(b_v\), so it belongs to \(L_v\). As \(j\) increases, the eligible set shrinks and the truncation threshold decreases; hence the selected loads \(g_j\) are non-increasing.

The bound $g_j\le t-j$ makes the root fit the bin
for round $j$. 
The tie rule leaves neighbours that allow smaller loads available for later rounds.
The following claim is the key step in the completeness proof.
For any feasible choice of roots listed in non-increasing order of load,
the greedy load at each position is at least the corresponding load in that list.
For the completeness argument, define the \emph{full greedy sequence} by continuing the root-selection rule after each prefix test, stopping only when no eligible neighbour remains or \(j=\min\{t,|N(s)|\}\). The algorithm itself may stop earlier, as soon as one prefix passes the packing test.

\Needspace{7\baselineskip}
\begin{restatable}{claim}{claimGreedyRoots}
\label{claim:-greedy-roots}
Consider an instance \((G,s\in I,t)\) of \TB, and let
\((r_1,g_1),\ldots,(r_{d'},g_{d'})\) be its full greedy sequence.
Suppose \(d\) distinct neighbours \(v_1,\ldots,v_d\in N(s)\) can be assigned integer loads \(z_i\in[a_{v_i},b_{v_i}]\) such that
\(z_1\ge z_2\ge\cdots\ge z_d\) and \(z_i\le t-i\) for every \(i\in\{1,\ldots,d\}\).
Then \(d'\ge d\), and \(g_i\ge z_i\) for every \(i\in\{1,\ldots,d\}\).
\end{restatable}
\deferredproof{subsubsec:proof-greedy-roots}

\begin{restatable}[Root selection]{lemma}{GreedyRootSelection}
\label{lemma:-greedy-algo}
Given an instance $(G,s\in I,t)$ of \TB\ with $1\le t<n$ and
balanced assignments $\gamma,\delta$ satisfying the guarantees of
Lemma~\ref{lem:-neighbour-load-choices}, Algorithm~\ref{alg:-choose-roots}
runs in $O(n^4)$ time and either
\begin{enumerate}
\item returns a balanced assignment \(\alpha\), a set \(R \in \binom{N(s)}{\le t}\), and a multi-root packing \(\pi\) of \((G, s\in I, t)\) at \(R\) with respect to \(\alpha\); or
\item correctly concludes that no balanced assignment and root set admit such a multi-root packing.
\end{enumerate}
\end{restatable}
\begin{proof}
\emph{Soundness.}
Suppose the algorithm returns \((\alpha,R,\pi)\) after testing the prefix
\((r_1,g_1),\ldots,(r_d,g_d)\). For each selected root, eligibility gives
\(a_{r_i}\le t-i\), and \(b_{r_i}\le a_{r_i}+1\). Hence
\(g_i=\min\{b_{r_i},t-i\}\) is either \(a_{r_i}\) or \(b_{r_i}\), so
\(g_i\in L_{r_i}\). The algorithm prescribes \(c_{r_i}=g_i\) and
\(c_v=a_v\) for every other neighbour. Lemma~\ref{lem:-neighbour-load-choices},
statement~1, constructs a balanced assignment realising these loads.
Its sorted clique-load list is \(\vect{\ell}\), so the tested inequalities
are exactly \eqref{eq:-rooted-packing-test} for this assignment and
\(R=\{r_1,\ldots,r_d\}\). Lemma~\ref{lem:-rooted-packing} therefore
returns a multi-root packing. Thus all three outputs are valid.

\emph{Completeness.}
Let $\widehat{\alpha}$ be a balanced assignment admitting a multi-root
packing with $d$ roots. List these roots as $r'_1,\ldots,r'_d$ in
non-increasing order of load and put $z_i=|\widehat{\alpha}^{-1}(r'_i)|$.
Each bin from $i$ onward has capacity at most
$2^{t-i}$. If $z_i>t-i$, then the first $i$ roots, each of size at least
$2^{z_i}$, cannot fit in those bins and would have to occupy the first
$i-1$ bins, which is impossible. Hence $z_i\le t-i$ for every $i$.

By statement~2 of Lemma~\ref{lem:-neighbour-load-choices}, there are choices $c_v\in L_v$ for all $v\in N(s)$ whose sorted list is the sorted list of loads on $N(s)$ under $\widehat{\alpha}$.
Thus we can choose distinct
$v_1,\ldots,v_d$ with $c_{v_i}=z_i$. Claim~\ref{claim:-greedy-roots}
then implies that the full greedy sequence has at least $d$ roots and
its first $d$ loads satisfy $g_i\ge z_i$.

For each threshold $q$, let
$\eta_q^z=|\{i\le d:z_i\ge q\}|$ and
$\eta_q^g=|\{i\le d:g_i\ge q\}|$. The common sorted clique-load list
fixes $d_q$, and $h_q,c_q$ depend only on $d$ and $t$. Since the given
packing exists, Lemma~\ref{lem:-rooted-packing} gives
$\eta_q^z\ge\max\{0,d_q+h_q-c_q\}$. The coordinatewise domination
$g_i\ge z_i$ preserves this lower bound for $\eta_q^g$. Also,
$g_i\le t-i$ implies $\eta_q^g\le\min\{d,t-q\}=h_q$. Therefore the
first $d$ greedy loads satisfy \eqref{eq:-rooted-packing-test}.

The algorithm checks successive prefixes until one passes, so it returns
a successful prefix of length at most $d$. Soundness then gives a valid
balanced assignment and multi-root packing.

\emph{Running time.}
There are at most $n$ prefixes. For each prefix, we scan at most $n$
neighbours and test the $t<n$ thresholds in
\eqref{eq:-rooted-packing-test}. Each threshold requires $O(n)$
terms to compute $d_q,\eta_q,h_q,c_q$. The powers of two and their
sums have $O(n)$ bits, so each term costs at most $O(n)$ time to
form and add. Thus all prefix tests together take $O(n^4)$ time.
Only the first successful prefix triggers the construction of an
assignment and a packing. These steps take $O(n^3)$ and $O(n^4)$
time, respectively, by Lemmas~\ref{lem:-neighbour-load-choices}(1)
and~\ref{lem:-rooted-packing}. The total time is $O(n^4)$.
\end{proof}

\subsubsection{The complete algorithm}
\label{subsec:-independent-algorithm}

\begin{theorem}
\label{thm:-independent-source-algorithm}
For $s\in I$, we can decide \TB\ in $O(n^4)$ time and construct a
broadcast within $t$ rounds in the same time whenever one exists.
\end{theorem}
\begin{proof}
Handle the trivial cases at the start of Section~\ref{sec:split-graphs}.
We may now assume $n\ge2$ and $1\le t<n-1$.
Invoke Lemma~\ref{lem:-neighbour-load-choices} to obtain the balanced assignments \(\gamma,\delta\) and the sets \(L_v=\{a_v,b_v\}\). Then run Algorithm~\ref{alg:-choose-roots} with these outputs. If it returns \textsc{No}, return \textsc{No}.
Otherwise, let \(\alpha\), \(R\), and \(\pi\) be the returned balanced assignment, root set, and multi-root packing. For each \(j\in\{1,\ldots,|R|\}\), put \(Q_j=\pi^{-1}(j)\), let \(r_j\) be the unique root in \(Q_j\), set \(X_j=\alpha^{-1}(Q_j)\), and let \(\alpha_j\) be the restriction of \(\alpha\) to \(X_j\). Run Algorithm~\ref{alg:-clique-capacity} on \((Q_j,X_j,r_j,t-j,\alpha_j)\) to obtain a branch broadcast \(\Pi_j\). If any call returns \textsc{No}, return \textsc{No}.
Construct the full schedule by having \(s\) call \(r_j\) in round \(j\), and starting \(\Pi_j\) in round \(j+1\). Run all active branch schedules in parallel, and return their combination with the calls made by \(s\).

\emph{Soundness.}
If the algorithm returns a broadcast, each source call \(s\to r_j\)
uses an edge because \(r_j\in N(s)\). Each branch \(\Pi_j\) respects
\(\alpha_j\), uses only vertices in \(Q_j\cup X_j\), and finishes by
round \(t\). The branch vertex sets are pairwise disjoint, so the branches
can run in parallel. Thus the returned schedule is a valid broadcast of
\(G\) within \(t\) rounds.

\emph{Completeness.}
Suppose that the instance is a \yes-instance and the trivial cases
have been handled. Lemma~\ref{lem:-fixed-load-rooted-packing}
gives a balanced assignment and a root set admitting a multi-root packing.
Lemma~\ref{lemma:-greedy-algo} therefore ensures that Algorithm~\ref{alg:-choose-roots}
returns some balanced assignment \(\alpha\), a root set \(R\), and a packing
\(\pi\). Write \(p_v=|\alpha^{-1}(v)|\). For each bin \(j\), the packing
satisfies
\(\sum_{v\in Q_j}2^{p_v}\le 2^{t-j}\).
The fixed-assignment equivalence proved in Lemma~\ref{lem:-one-root-packing}
therefore guarantees a broadcast of \(Q_j\cup X_j\) from \(r_j\), respecting
\(\alpha_j\), within \(t-j\) rounds. Algorithm~\ref{alg:-clique-capacity}
constructs each such branch broadcast. Combining these branches with the
source calls yields a broadcast of \(G\) within \(t\) rounds.

\emph{Running time.}
Computing the assignments and allowed loads by
Lemma~\ref{lem:-neighbour-load-choices} takes $O(n^4)$ time.
Lemma~\ref{lemma:-greedy-algo} gives the same bound for selecting the
roots and constructing a packing.

Let $d=|R|$. The $d$ calls to Algorithm~\ref{alg:-clique-capacity}
start with disjoint cliques $Q_1,\ldots,Q_d$ that partition $K$.
By the recursion-tree bound in the proof of
Theorem~\ref{thm:-clique-source-criterion}, the total number of
invocations, including the initial calls and all base cases, is at most
\[
   \sum_{j=1}^d(2|Q_j|-1)=2|K|-d.
\]
Each invocation takes $O(n^3)$ time excluding its recursive calls.
Thus all branches together take $O(n^4)$ time. Adding the $d$ source
calls and shifting the round numbers of the branch schedules processes
only $n-1$ calls in total. The overall running time is $O(n^4)$.
\end{proof}

Theorems~\ref{thm:-clique-source-criterion}
and~\ref{thm:-independent-source-algorithm} cover both possible source
locations. A split partition can be found in $O(n^2)$ time by
Section~\ref{sec:prelims}, completing the proof of
Theorem~\ref{thm:intro-split}.
\subsection{Deferred Proofs}
\label{subsub:defered-proofs}

\subsubsection{Alternative proof of Lemma~\ref{lem:-leaf-normal-form}}
\label{subsubsec:-leaf-normal-form-proof}

\leafNormalForm*

\begin{proof}
Consider a vertex $x\in I\setminus\{s\}$ that is not a leaf.  Its parent lies
in $K$, because no two vertices of $I$ are adjacent.  Similarly, all children
of $x$ lie in $K$.  Suppose that its parent $u$ informs $x$ in round $a$, and
that $x$ informs its children $v_1,\ldots,v_r$ in rounds
$a<b_1<b_2<\cdots<b_r$.
In particular, $r\ge1$.  
We use the last-called child $v_r$ to bypass
$x$; since $v_r$ is not informed before round $b_r$, it makes no calls in the
intervening rounds.  
We replace only these calls.  In round $a$, let $u$
call $v_r$ instead of $x$.  In round $b_i$, for $i<r$, let $v_r$ call $v_i$,
and in round $b_r$ let $v_r$ call $x$.

All replacement calls use edges of $G$.  Indeed, $u,v_1,\ldots,v_r$ all lie
in the clique $K$, and $(v_r,x)$ is an edge because $v_r$ was a child of $x$.
The vertex $v_r$ is informed in round $a$, so it can make all the new
calls.  Since it was originally uninformed before round $b_r$, these calls do
not conflict with any of its old calls.  Each $v_i$ with $i<r$ is informed in
the same round as before, while $v_r$ is informed earlier; consequently, all
subsequent calls made by these vertices remain valid.
Finally, $x$ is informed in round $b_r$ and becomes a leaf.
The finishing time has not increased. Since only clique vertices acquire
new calls, no other vertex of $I$ acquires a child.
Thus the number of non-leaf vertices in $I\setminus\{s\}$ decreases by one.
Repeating the operation therefore terminates and proves the lemma.
\end{proof}

\subsubsection{Proof of Claim~\ref{claim:-simultaneous-exchange}}
\label{subsubsec:proof-simultaneous-exchange}
\splitSimulExchange*
\begin{proof}
Choose leaf assignments $\alpha$ and $\beta$ with load vectors $\vect{p}$ and $\vect{q}$, respectively.
Construct a directed multigraph $\mathcal D$ on $K$.
For each leaf $x\in I\setminus\{s\}$ with $\alpha(x)\ne\beta(x)$, add an arc from $\alpha(x)$ to $\beta(x)$ labelled by $x$.
Since both assignments are valid, $x$ is adjacent to both endpoints of this arc.

Let $X$ be the set of vertices reachable from $u$ in $\mathcal D$.
No arc leaves $X$, since its endpoint would also be reachable
from $u$.
Thus every leaf assigned to a vertex of $X$ by $\alpha$ is also
assigned to a vertex of $X$ by $\beta$.
Counting these leaves gives
\(\sum_{w\in X}p_w\le\sum_{w\in X} q_w\).
Since $u\in X$ and $p_u >q_u$, there must be some $v\in X$ with $p_v < q_v$.

Choose a directed path \(u=w_0, w_1, \ldots, w_k=v\)
with no repeated vertices.
For $0\le i<k$, let $x_i$ label the arc $w_i\to w_{i+1}$. These
labels are distinct and satisfy $\alpha(x_i)=w_i$ and $\beta(x_i)=w_{i+1}$.
Define $\alpha'$ and $\beta'$ by
\(\alpha'(x_i)=w_{i+1}\) and
\(\beta'(x_i)=w_i\) for every \(0\le i<k\),
and leave all other leaf assignments unchanged.
Each new parent is a neighbour of the corresponding leaf, so both assignments are valid.
In $\alpha'$, vertex $u$ loses one leaf, vertex $v$ gains one, and every intermediate vertex loses one leaf and gains one.
The changes in $\beta'$ are reversed.
Their load vectors are therefore \(\vect{p}-\vect{e}_u+\vect{e}_v\) and \(\vect{q}+\vect{e}_u-\vect{e}_v\), respectively, proving that both vectors are feasible.

If only the vectors are given, the two maximum-flow computations
take $O(n^3)$ time. Each uses at most $n$ unit augmentations, and
each augmenting path can be found in $O(n^2)$ time.
If the two assignments are already available, no flow computation
is needed. The multigraph $\mathcal D$ has at most $n$ vertices and
$n$ arcs. We can construct it, find the labelled path and update the
assignments along that path in $O(n^2)$ time. When one assignment
must stay fixed, we apply the update only to the other assignment.
\end{proof}

\subsubsection{Proof of Claim~\ref{claim:properties-balanced-load-vector}}
\label{subsubsec:-assignment-tools}

\propertiesBalancedLoad*
\begin{proof}
\noindent\emph{Part~(\ref{item:-balanced-coordinate-difference}).}
Let ${\vect{b}}$ and ${\bar{\vect{b}}}$ be the load vectors of two balanced leaf
assignments. Suppose, for a contradiction, that ${b_v\ge\bar b_v+2}$ for some
$v\in K$.
By Claim~\ref{claim:-simultaneous-exchange}, there is a vertex $w\in K$ with
${b_w<\bar b_w}$ such that both
\({\vect{b}-\vect{e}_v+\vect{e}_w}\)
and \({\bar{\vect{b}}+\vect{e}_v-\vect{e}_w}\)
are feasible. Since neither balanced vector admits a tightening,
\({b_v\le b_w+1}\)
and
\({\bar b_w\le\bar b_v+1}\).
The loads are integers, so $b_w < \bar b_w$ implies
${b_w\le\bar b_w-1\le\bar b_v}$. Consequently,
\({b_v\le b_w+1\le\bar b_v+1}\),
contradicting ${b_v\ge\bar b_v+2}$.

\medskip
\noindent\emph{Part~(\ref{item:-balanced-sorted-loads}).}
The set of feasible load vectors is finite and nonempty. Choose a feasible
load vector $\vect{p}^\star$ whose coordinates, sorted in non-increasing order,
are lexicographically minimum. If $\vect{p}^\star$ admitted a tightening,
moving one unit from a load $p^\star_u$ to a load at most $p^\star_u-2$ would
make its sorted sequence lexicographically smaller. Hence $\vect{p}^\star$ is
balanced.

Let $\vect{b}$ be any balanced load vector. We show that it has the same sorted
sequence as $\vect{p}^\star$. Feasible load vectors have the same coordinate
sum, so if $\vect{b}\ne\vect{p}^\star$, there is a coordinate $u$ with
$b_u>p^\star_u$. By Claim~\ref{claim:-simultaneous-exchange}, there is
$v$ with $b_v<p^\star_v$ such that both exchanged vectors are feasible. Since
$\vect{b}$ and $\vect{p}^\star$ are balanced, we have
$b_u\le b_v+1$ and $p^\star_v\le p^\star_u+1$.
The strict inequalities and integrality give
\(p^\star_u+1\le b_u\le b_v+1\le p^\star_v\le p^\star_u+1\).
Thus equality holds throughout and $b_u=p^\star_v=p^\star_u+1=b_v+1$.
The feasible vector $\widehat{\vect{p}}=\vect{p}^\star+\vect{e}_u-\vect{e}_v$
therefore agrees with $\vect{b}$ at $u$ and $v$. It swaps the consecutive
loads $p^\star_u$ and $p^\star_v$, so it has the same sorted sequence as
$\vect{p}^\star$ and remains lexicographically minimum, hence balanced. Replace
$\vect{p}^\star$ by $\widehat{\vect{p}}$ and repeat. Each exchange decreases
by two the number of coordinates on which the vectors differ, so eventually
$\vect{p}^\star=\vect{b}$. Thus $\vect{b}$ has the same sorted sequence as
the initial $\vect{p}^\star$. Since $\vect{b}$ was arbitrary, all balanced
load vectors have the same sorted sequence.

\medskip
\noindent\emph{Part~(\ref{item:-balanced-qudratic}).}
Let $\varphi(\vect{p})=\sum_{v\in K}p_v^2$. If a feasible vector $\vect{p}$
admits a tightening $\vect{p}'=\vect{p}-\vect{e}_u+\vect{e}_v$, then
\(\varphi(\vect{p}')-\varphi(\vect{p})
=(p_u-1)^2+(p_v+1)^2-p_u^2-p_v^2
=-2(p_u-p_v-1)<0\).
Thus every global minimiser of $\varphi$ is balanced. A global minimiser exists
because the set of feasible load vectors is finite and nonempty. By
Part~(\ref{item:-balanced-sorted-loads}), every balanced vector has the same
sorted sequence as this minimiser, and hence the same value of $\varphi$. Therefore
every balanced vector also minimises $\varphi$.

\medskip
\noindent\emph{Part~(\ref{item:-balanced-exponential}).}
Let $\mu(\vect{p})=\sum_{v\in K}2^{p_v}$. If a feasible vector $\vect{p}$
admits a tightening $\vect{p}'=\vect{p}-\vect{e}_u+\vect{e}_v$, then
\(\mu(\vect{p})-\mu(\vect{p}')=2^{p_u-1}-2^{p_v}>0\),
where the strict inequality follows from $p_u\ge p_v+2$. 
Thus every global minimiser of $\mu$ is balanced. A global minimiser exists because the set of
feasible load vectors is finite and nonempty. By
Part~(\ref{item:-balanced-sorted-loads}), every balanced vector has the same
sorted sequence as this minimiser, and hence the same value of $\mu$. Therefore
every balanced vector also minimises $\mu$.
\end{proof}

\Needspace{8\baselineskip}
\subsubsection{Proof of Claim~\ref{claim:-balanced-exchange}}
\label{subsubsec:proof-balanced-exchange}
\balancedLoadExchange*
\begin{proof}
Run the polynomial-time algorithm of
Claim~\ref{claim:-simultaneous-exchange} on
$\vect{b},\bar{\vect{b}}$, and $u$. It returns a vertex
$v\in K\setminus\{u\}$ with $b_v<\bar b_v$ such that both
$\vect{b}'=\vect{b}-\vect{e}_u+\vect{e}_v$ and
$\bar{\vect{b}}'=\bar{\vect{b}}+\vect{e}_u-\vect{e}_v$ are feasible.
We show that they are balanced.

Since $\vect{b}$ is balanced and $\vect{b}'$ is feasible, transferring
one unit from $u$ to $v$ cannot be a tightening. Hence
$b_u\le b_v+1$. Similarly, balance of $\bar{\vect{b}}$ and feasibility of
$\bar{\vect{b}}'$ give $\bar b_v\le\bar b_u+1$.
The strict inequalities $b_u>\bar b_u$ and $b_v<\bar b_v$, together with
integrality of the loads, now yield
\(\bar b_u+1\le b_u\le b_v+1\le\bar b_v\le\bar b_u+1\).
The first and last quantities are equal, so equality holds throughout.
Consequently,
$b_u=\bar b_v=\bar b_u+1=b_v+1$, and the exchanged coordinates satisfy
\(b'_u=b_u-1=\bar b_u\), and \(b'_v=b_v+1=\bar b_v\),
and  \(\bar b'_u=\bar b_u+1=b_u\), \(\bar b'_v=\bar b_v-1=b_v\).
All other coordinates are unchanged.
Thus $\vect{b}'$ is obtained from $\vect{b}$ by swapping the two
consecutive loads $b_u$ and $b_v$, and $\bar{\vect{b}}'$ is obtained from
$\bar{\vect{b}}$ by the reverse swap. 
Consequently, both exchanges preserve the sum of squared loads.
By Claim~\ref{claim:properties-balanced-load-vector}~(\ref{item:-balanced-qudratic}), the original vectors minimise this sum over all feasible load vectors. 
The exchanged vectors are feasible and attain the same minimum, so they are also balanced.

The construction in Claim~\ref{claim:-simultaneous-exchange} therefore
gives a balanced exchange in $O(n^3)$ time from load vectors alone,
or $O(n^2)$ time when both assignments are available. In the latter
case, the labelled path gives the updated assignments directly.
\end{proof}

\subsubsection{Proof of Lemma~\ref{lem:-balanced-assignment-algorithm}}
\label{subsubsec:proof:lem:-balanced-assignment-algorithm}

\subparagraph*{Flow terminology.}
A \emph{directed network} is a directed multigraph $\mathcal H=(W,\mathcal A)$ in
which every arc $e\in\mathcal A$ is assigned a nonnegative capacity $u_e$
and a real cost $c_e$.
For distinct vertices $a,b\in W$, an $a$--$b$ flow
in $\mathcal H$ is a function
$f\colon\mathcal A\to\mathbb R_{\ge0}$ such that $f(e)\le u_e$ for every
$e\in\mathcal A$
and the total incoming and outgoing flows are equal at every vertex other
than $a$ and $b$.  Its \emph{value} is the total flow leaving $a$ minus the
total flow entering $a$.  
The flow is \emph{integral} if $f(e)$ is an integer
for every $e\in\mathcal A$.
The cost of a flow is
$\operatorname{cost}(f)=\sum_{e\in\mathcal A}c_e f(e)$.
All arcs in the following network have unit capacity.

Let $m=|I\setminus\{s\}|$ and $k=|K|$, and write
$I\setminus\{s\}=\{x_1,\ldots,x_m\}$ and $K=\{v_1,\ldots,v_k\}$.
Construct the directed network $\mathcal N$ depicted in
Figure~\ref{fig:-assignment-network}, with source $z$,
sink $z'$, one node for each $x\in I\setminus\{s\}$, and one node for each $v\in K$.
Add a capacity-one, cost-zero arc from $z$ to each $x\in I\setminus\{s\}$.  For every
$x\in I\setminus\{s\}$ and $v\in K$ with $xv\in E(G)$, add a capacity-one, cost-zero arc
from $x$ to $v$.  Finally, for every $v\in K$ and
$i\in\{1,\ldots,m\}$, add an arc $a_{v,i}$ from $v$ to $z'$ with capacity
one and cost $2i-1$. 
Hence every such arc carries either zero or one unit in
an integral flow.

For an integral $z$--$z'$ flow $f$ of value $m$, define the vector induced
by $f$, denoted by $\vect{p}(f)\in\mathbb N^K$, by
$p_v(f):=\sum_{i=1}^{m}f(a_{v,i})$ for every $v\in K$.
Thus $p_v(f)$ is the amount of flow routed through the clique vertex $v$.
Since no arc enters $z$, a flow of value $m$ saturates all $m$ capacity-one
arcs leaving $z$.  Thus every leaf receives one unit of flow.  By flow
conservation and integrality, for each such leaf $x$, exactly one arc from $x$
to a vertex $v\in K$ carries this unit.  Define $\alpha_f(x)=v$.  In this way, the fixed flow $f$
determines the map $\alpha_f:I\setminus\{s\}\to K$.

Every integral flow of value $m$ in this network therefore defines a leaf
assignment. We next show that an integral minimum-cost flow of value $m$
minimises $\varphi(\vect{p})=\sum_{v\in K}p_v^2$ and hence yields a
balanced assignment by Claim~\ref{claim:properties-balanced-load-vector}~(\ref{item:-balanced-qudratic}).
This construction does not use the deadline $t$.

\balancedAssignment*

\begin{proof}
Every vertex of $I\setminus\{s\}$ has a neighbour in $K$ because $G$
is connected. Hence a leaf assignment $\alpha_0$ exists. Let $\vect{p}^0$ be
its load vector.  Send one unit along
$z\longrightarrow x\longrightarrow\alpha_0(x)$ for every
$x\in I\setminus\{s\}$, and, for each $v\in K$, send the resulting
$p_v^0$ units from $v$ to $z'$ along
$a_{v,1},a_{v,2},\ldots,a_{v,p_v^0}$.  This gives an integral
$z$--$z'$ flow of value $m$ in $\mathcal N$.

\smallskip\noindent\emph{Algorithm.}
Construct the network $\mathcal N$ described above and compute an integral
minimum-cost $z$--$z'$ flow $f_{\mathrm{opt}}$ of value $m$ by the successive
shortest-path algorithm.  For each $x\in I\setminus\{s\}$, let $\alpha(x)$
be the unique vertex $v\in K$ for which $f_{\mathrm{opt}}(x,v)=1$, and return
$\alpha$.

The required flow exists by the preceding paragraph. All capacities
and costs are nonnegative integers. Starting from the zero flow, each
augmentation along a shortest residual path preserves optimality for
the new flow value. The algorithm therefore returns an integral
minimum-cost flow of value $m$~\cite[Theorems~4.10.5 and~4.10.6]{BangJensenGutin09}.

We now prove that the returned assignment is balanced.
Since $f_{\mathrm{opt}}$ is an integral flow of value $m$, it saturates every
arc from $z$ to $I\setminus\{s\}$.  Flow conservation and integrality imply
that, for every $x\in I\setminus\{s\}$, exactly one arc from $x$ to $K$
carries one unit of flow.  Such an arc $x\to\alpha(x)$ exists only when
$\alpha(x)\in N(x)$, and hence $\alpha$ is a leaf assignment.

Let $\vect{p}:=\vect{p}(f_{\mathrm{opt}})$.  For each $v\in K$, flow
conservation at $v$ gives
\(|\{x\in I\setminus\{s\}:\alpha(x)=v\}|
 =\sum_{i=1}^{m}f_{\mathrm{opt}}(a_{v,i})
 =p_v\).
Thus $\vect{p}$ is the load vector of $\alpha$.

For a fixed $v\in K$, exactly $p_v$ of the capacity-one arcs
$a_{v,1},\ldots,a_{v,m}$ carry one unit under $f_{\mathrm{opt}}$.  Their
distinct costs are chosen from $\{1,3,\ldots,2m-1\}$, so their total cost is
at least
$\sum_{i=1}^{p_v}(2i-1)=p_v^2$.  Since all other arcs have cost zero,
\[
 \operatorname{cost}(f_{\mathrm{opt}})\ge
 \sum_{v\in K}p_v^2=\varphi(\vect{p}).
\]
Conversely, send each unit corresponding to $x$ along
$z\longrightarrow x\longrightarrow\alpha(x)$ and, for every $v\in K$,
send the resulting $p_v$ units along
$a_{v,1},\ldots,a_{v,p_v}$.  This is an integral flow of value $m$ and cost
$\varphi(\vect{p})$.  The optimality of $f_{\mathrm{opt}}$ therefore yields
\[
 \operatorname{cost}(f_{\mathrm{opt}})=\varphi(\vect{p}).
\]

Now let $\vect{q}$ be any feasible load vector, and let $\beta$ be a leaf
assignment with load vector $\vect{q}$.  Sending one unit along
$z\rightarrow x\rightarrow\beta(x)$ for each
$x\in I\setminus\{s\}$ and then sending the $q_v$ units at each $v\in K$
along $a_{v,1},\ldots,a_{v,q_v}$ gives an integral flow
$f_{\vect{q}}$ of value $m$ and cost $\varphi(\vect{q})$.  Hence
\[
 \varphi(\vect{p})
 =\operatorname{cost}(f_{\mathrm{opt}})
 \le \operatorname{cost}(f_{\vect{q}})
 =\varphi(\vect{q}).
\]

The inequalities above show that $\vect{p}$ minimises $\varphi$ over all
feasible load vectors. By Part~(\ref{item:-balanced-qudratic}) of
Claim~\ref{claim:properties-balanced-load-vector}, $\vect{p}$ is balanced.
Therefore the returned assignment $\alpha$ is balanced.

\smallskip\noindent\emph{Running time.}
Let $n=|V(G)|$.  The network $\mathcal N$ has
$|I\setminus\{s\}|+|K|+2=O(n)$ vertices and at most
$m+|E(G)|+m|K|=O(n^2)$
arcs. Since $m=|I\setminus\{s\}|\le n$, the algorithm performs at most $n$
augmentations. 
Because reverse residual arcs may have negative costs, we use the Bellman--Ford algorithm, which permits negative arc costs.  Since
each intermediate flow is a minimum-cost flow, its residual graph has
no negative-cost cycle.  
Bellman--Ford uses $O(n^3)$ relaxations per augmentation.
Each arc cost has absolute value $O(n)$, and a shortest residual
path can be chosen simple. Thus the distances and the costs of the
paths used in the computation fit in $O(\log n)$ bits. Each relaxation
takes constant time in our model. The total time to compute the flow
and extract the assignment is $O(n^4)$.
\end{proof}

\Needspace{8\baselineskip}
\subsubsection{Proof of Lemma~\ref{lem:-rooted-packing}}
\label{subsubsec:proof-rooted-packing}

\SplitAltRootedPacking*

\begin{algorithm}[!htbp]
\algtext{EndFor}{\algorithmicend\ \algorithmicfor}
\algtext{EndIf}{\algorithmicend\ \algorithmicif}
\caption{Constructing a multi-root packing at $R$ with respect to $\alpha$}
\label{alg:-rooted-packing}
\begin{algorithmic}[1]
\Require An instance $(G,s\in I,t)$ of \TB\ with $1\le t<n$, a set
         $R\in\binom{N(s)}{\le t}$ and a leaf assignment
         $\alpha:I\setminus\{s\}\to K$.
\Ensure A multi-root packing $\pi\colon K\to\{1,\ldots,|R|\}$ with root set $R$, or \textsc{No} if no such packing exists.
    \State compute $p_v=|\alpha^{-1}(v)|$ for every $v\in K$
    \State compute $h_q,\eta_q,d_q,c_q$ for every $q\in\{0,\ldots,t-1\}$
    \State \Return \textsc{No} if \eqref{eq:-rooted-packing-test} fails for some $q$
    \State create bins $1,\ldots,|R|$, where bin $j$ has capacity $2^{t-j}$
    \State list the roots as $r_1,\ldots,r_{|R|}$ so that
           $p_{r_1}\ge\cdots\ge p_{r_{|R|}}$
    \State $\mathcal C\gets\emptyset$
    \For{$j=1,\ldots,|R|$}
        \State $\pi(r_j)\gets j$
        \If{$p_{r_j}<t-j$}
            \For{$k=p_{r_j},\ldots,t-j-1$}
                \State add to $\mathcal C$ a compartment $b_{j,k}$ of bin $j$
                       with capacity $2^k$
            \EndFor
        \EndIf
    \EndFor
    \State list the vertices of $K\setminus R$ in non-increasing order of load
    \ForAll{$v\in K\setminus R$, in this order}
        \State choose a compartment $b_{j,k}\in\mathcal C$ whose unused
               capacity is at least $2^{p_v}$
        \State place $v$ in $b_{j,k}$ and set $\pi(v)\gets j$
    \EndFor
    \State \Return $\pi$
\end{algorithmic}
\algtext*{EndFor}
\algtext*{EndIf}
\end{algorithm}

\begin{proof}
We prove that a multi-root packing of \((G, s\in I, t)\) at $R$ with respect to \(\alpha\) exists if and only if Equation~(\ref{eq:-rooted-packing-test}) is satisfied.
Recall that the bins with capacity at least $2^q$ are exactly the first $h_q$ bins, and their total capacity, measured in units of $2^q$, is $c_q$.
The total size of all items of size at least $2^q$, in the same units, is $d_q$.

The algorithm first computes these quantities and checks
\eqref{eq:-rooted-packing-test}. 
If an inequality fails, the
necessity argument below shows that it may return \textsc{No}. 
Otherwise,  the sufficiency argument constructs a packing in $O(n^4)$ time using Algorithm~\ref{alg:-rooted-packing}.

\medskip
\noindent(\emph{Necessity.})
Suppose that a multi-root packing with root set $R$ exists, and fix
$0\le q<t$. The $\eta_q$ roots of size at least $2^q$ occupy distinct
bins of capacity at least $2^q$, so $\eta_q\le h_q$.
Each of the other $h_q-\eta_q$ such bins contains a root of positive size
less than $2^q$. Its capacity and all items of size at least $2^q$ are
multiples of $2^q$. Consequently, those large items leave at least one
unit of scaled capacity for its smaller root. Summing over the eligible
bins gives \(d_q\le c_q-(h_q-\eta_q)\).
Rearranging and using $\eta_q\ge0$ yields the lower inequality in
\eqref{eq:-rooted-packing-test}.

\smallskip \noindent(\emph{Sufficiency and construction.})
Suppose \eqref{eq:-rooted-packing-test} holds.
At $q=t-1$, we have $h_{t-1}=c_{t-1}=1$, and therefore
$d_{t-1}\le\eta_{t-1}\le1$. An item of size at least $2^t$ would
contribute at least $2$ to $d_{t-1}$, so every item has size at most
$2^{t-1}$.

List the roots as $r_1,\ldots,r_{|R|}$ in non-increasing order of load
and place $r_j$ in bin $j$. Every root fits. Indeed, if the $i$-th root
had load $a=p_{r_i}>t-i$, then $0\le a<t$ and
$\eta_a\ge i$, whereas $h_a=\min\{|R|,t-a\}<i$, contradicting
$\eta_a\le h_a$.

For the construction, subdivide the space left in each bin after placing its root. Suppose bin \(j\) has capacity \(2^c\) and its root has size \(2^a\). Since every root fits in its bin, \(a\le c\). If \(a=c\), the root fills the bin and no compartment is needed. If \(a<c\), then the remaining capacity is
\(2^c-2^a=2^{c-1}+2^{c-2}+\cdots+2^{a+1}+2^a\).
Divide it into compartments of capacities \(2^{c-1},2^{c-2},\ldots,2^{a+1},2^a\). Each compartment remains part of bin \(j\), so placing an item in it assigns that item to bin \(j\). We use the compartments only as a bookkeeping device in the greedy construction below; they do not create additional bins.

For $0\le q<t$, put
\(S_q=\sum_{\substack{v\in R, p_v\ge q}}2^{p_v-q}\).
The non-root items of size at least $2^q$ have total scaled demand
$d_q-S_q$. To calculate the available scaled capacity, consider a bin
of capacity $2^c$ containing a root of size $2^a$, where $c\ge q$.
If $a\ge q$, its compartments of capacity at least $2^q$ have total
scaled capacity $2^{c-q}-2^{a-q}$. If $a<q$, their total scaled capacity
is $2^{c-q}-1$. Bins with $c<q$ contribute nothing. Since the large
roots occupy eligible bins, summing these contributions gives total
scaled compartment capacity
\(c_q-S_q-(h_q-\eta_q)\).

For \(0\le q<t\), let \(D_q=d_q-S_q\) be the total size of non-root items of size at least \(2^q\), measured in units of \(2^q\), and let \(C_q=c_q-S_q-(h_q-\eta_q)\) be the total capacity of compartments of capacity at least \(2^q\), in the same units. The lower inequality in \eqref{eq:-rooted-packing-test} gives \(d_q\le c_q-h_q+\eta_q\), and hence \(D_q\le C_q\). For \(q\ge t\), both quantities are zero.

Process the non-root items in non-increasing order of size, placing each in any compartment with enough unused capacity. Suppose the first item that cannot be placed has size \(2^q\). Every item placed before it has size at least \(2^q\), so it lies in a compartment of capacity at least \(2^q\). Each such compartment has capacity and used size that are multiples of \(2^q\). Since the unplaced item does not fit, the unused capacity in each such compartment is less than \(2^q\), and hence is zero. Thus all compartments of capacity at least \(2^q\) are full.

The previously placed items of size at least \(2^q\) therefore have total size \(2^q C_q\). The unplaced item also contributes to the non-root demand \(2^qD_q\), so \(2^qD_q\ge 2^q(C_q+1)\), contradicting \(D_q\le C_q\). The greedy procedure never gets stuck and places every non-root item. Assign each item to the original bin containing its compartment. Together with \(\pi(r_j)=j\), this gives a multi-root packing with root set \(R\) and implements Algorithm~\ref{alg:-rooted-packing}.

\smallskip\noindent\emph{Running time.}
Since $t<n$, the number of thresholds is at most $n$.
The algorithm creates at most $|R|\cdot t=O(n^2)$ compartments and processes at most
$n$ non-root items. 
Computing and checking the quantities in
\eqref{eq:-rooted-packing-test} uses $O(n^2)$ arithmetic
operations. A direct implementation of the greedy packing scans at most
$O(n^2)$ compartments for each of at most $n$ non-root items, and hence
uses $O(n^3)$ arithmetic operations and comparisons. All capacities have
$O(n)$ bits.
Each such operation is charged $O(n)$ time, giving a total running time of $O(n^4)$.
\end{proof}

\subsubsection{Proof of Lemma~\ref{lem:-neighbour-load-choices}}
\label{subsubsec:proof-neighbour-load-choices}
We first construct two extreme assignments and align their loads
on $N(s)$.

\begin{lemma}
\label{lem:-align-extremes}
Given an instance $(G,s\in I,t)$ of \TB, we can compute in $O(n^4)$
time balanced assignments $\beta,\gamma,\delta$ with the following properties.
\begin{enumerate}
       \item \label{item:extreme-assignments} The load vectors $\vect{b}^\beta$ and $\vect{b}^\gamma$  minimise and maximise, respectively, $\psi(\vect{p})=\sum_{v\in N(s)}p_v$ over all balanced assignments.
       \item \label{item:align-extremes} $\delta$ has the same sorted list of loads on $N(s)$ as $\beta$, and for every $v\in N(s)$, we have $|\delta^{-1}(v)| \in \{|\gamma^{-1}(v)| - 1, |\gamma^{-1}(v)| \}$.
\end{enumerate}
\end{lemma}
\begin{proof}
\emph{Item~\ref{item:extreme-assignments}.}
Put $m=|I\setminus\{s\}|$.
Write $\varphi(\vect{p})=\sum_{v\in K}p_v^2$.
By Claim~\ref{claim:properties-balanced-load-vector}~(\ref{item:-balanced-qudratic}), the balanced load vectors
are exactly the feasible vectors minimising $\varphi$.
Moreover, $0\le \psi(\vect{p})\le m$ for every feasible vector.
It follows that minimising either
\((m+1)\cdot\varphi(\vect{p})+\psi(\vect{p})\)
or 
\((m+1)\cdot\varphi(\vect{p})-\psi(\vect{p})\)
first minimises $\varphi$: an increase of at least one in $\varphi$ increases
the objective by at least $(m+1)-m=1$, regardless of the change in $\psi$.
Among the minimisers of $\varphi$, the first objective minimises $\psi$ and the second maximises it.

Use the leaf-assignment network of
Lemma~\ref{lem:-balanced-assignment-algorithm}.
For the first optimisation, give the $i$th unit-capacity arc leaving a
clique vertex $v$ cost
$(m+1)\cdot(2i-1)+\mathbf{1}_{v\in N(s)}$.
For the second, give it cost
$(m+1)\cdot(2i-1)-\mathbf{1}_{v\in N(s)}$.
All other arc costs remain zero.
For either choice of sign, the costs at $v$ increase strictly with $i$.
An integral minimum-cost flow of value $m$ that sends $p_v$ units through
$v$ therefore uses the first $p_v$ outgoing arcs of $v$. Their total cost is
$(m+1)\cdot p_v^2\pm\mathbf{1}_{v\in N(s)}p_v$.
Summing over $K$ gives the two objectives above, so the two integral
minimum-cost flows yield the required assignments.
The modified costs are nonnegative integers of order $O(n^2)$.
Residual shortest paths have at most $O(n)$ arcs when chosen simple,
so their costs still fit in $O(\log n)$ bits. The network sizes and
numbers of augmentations are unchanged. The two computations together
take $O(n^4)$ time by Lemma~\ref{lem:-balanced-assignment-algorithm}.
If $m=0$, the empty assignment is returned in both computations.

\smallskip
\noindent\emph{Item~\ref{item:align-extremes}.}
Start with $\eta=\beta$ and keep $\gamma$ fixed. Write
$\vect{b}^{\eta}$ and $\vect{b}^{\gamma}$ for their load vectors.
While some $u\in N(s)$ satisfies $b_u^\eta>b_u^\gamma$, apply
Claim~\ref{claim:-balanced-exchange} to
$(\vect{b}^{\eta},\vect{b}^{\gamma},u)$ in this order. Update only
$\eta$ along the labelled path from the proof of
Claim~\ref{claim:-simultaneous-exchange}. Stop when no such $u$ exists
and call the resulting assignment $\delta$.

We maintain that $\eta$ has the same total load on $N(s)$ as
$\beta$, which is minimum among all balanced assignments. This holds
initially. If $b_u^{\eta}>b_u^{\gamma}$ for some $u\in N(s)$, the
exchange decreases $b_u^{\eta}$ by one and increases $b_v^{\eta}$ by one
for some $v$ with $b_v^{\eta}<b_v^{\gamma}$. If $v\notin N(s)$, the
exchange would decrease the total load on $N(s)$ below its minimum.
Therefore $v\in N(s)$.

The balance and feasibility conditions in the exchange imply
\(b_u^{\gamma}+1\le b_u^{\eta}\le b_v^{\eta}+1
 \le b_v^{\gamma}\le b_u^{\gamma}+1\).
Thus equality holds throughout, so the exchange swaps the consecutive
loads at $u$ and $v$. Since both vertices are in $N(s)$, the sorted
neighbour-load list and the total load there remain unchanged. The
exchange also makes both changed loads agree with $\gamma$.
At termination, put $a_v=|\delta^{-1}(v)|$ and $b_v=|\gamma^{-1}(v)|$
for $v\in N(s)$. The stopping condition gives $a_v\le b_v$.
Since $\delta$ and $\gamma$ are balanced assignments,
Claim~\ref{claim:properties-balanced-load-vector}~(\ref{item:-balanced-coordinate-difference}) gives
$|b_v-a_v|\le1$. Together with $a_v\le b_v$ and integrality, this implies
$b_v\in\{a_v,a_v+1\}$, proving the required coordinate bounds.

Each exchange fixes two coordinates that disagree with the load
vector of $\gamma$, so at most $|K|$ exchanges are needed.
We maintain both assignments throughout, so each exchange takes
$O(n^2)$ time by the proof of Claim~\ref{claim:-balanced-exchange}.
The alignment takes $O(n^3)$ time.
\end{proof}

The aligned assignments now define the choices used in our search.

\feasibleBalancedLoads*
\begin{proof}
Apply Lemma~\ref{lem:-align-extremes} to compute $\beta,\gamma,\delta$.
For every $v\in N(s)$, set $a_v=|\delta^{-1}(v)|$,
$b_v=|\gamma^{-1}(v)|$ and $L_v=\{a_v,b_v\}$. We prove the two
guarantees for these sets.
We remark that the proof uses $b_v\in\{a_v,a_v+1\}$ in both statements below.
In Statement~1, every requested increase from $a_v$ to $b_v$ is exactly one
unit and can therefore be completed by one balanced exchange. In
Statement~2, the same property gives a common ordering of the lower and
upper loads and ensures that every integer between $a_v$ and $b_v$ belongs
to $L_v$.

\medskip
\noindent\emph{Statement~1.}
Write $\vect{b}^{\gamma}$ for the load vector of $\gamma$ and
$\vect{b}^{\eta}$ for the load vector of the current assignment $\eta$,
initially $\eta=\delta$.
Fix integers $c_v\in L_v$ for $v\in N(s)$.
Keep $\gamma$ fixed.
We maintain a balanced assignment whose current loads satisfy
\(a_v\le {b_v^{\eta}}\le c_v\le b_v\) for every \(v\in N(s)\).
This holds initially because $b_v^{\eta}=a_v$.

If some $u\in N(s)$ has ${b_u^{\eta}<c_u}$, then
${b_u^{\eta}=a_u}$ and $c_u=b_u=a_u+1$.
In particular, ${b_u^{\eta}<b_u^{\gamma}}$.
Apply Claim~\ref{claim:-balanced-exchange} to
${\vect{b}^{\gamma}\text{ and }\vect{b}^{\eta}}$, in that order.
It allows us to increase ${b_u^{\eta}}$ by one and decrease ${b_w^{\eta}}$ by one
at a vertex $w$ with ${b_w^{\eta}>b_w^{\gamma}}$, while preserving balance.
Since
\(b_v^{\eta}\le c_v\le b_v=b_v^{\gamma}\) for \(v\in N(s)\), we have $w\notin N(s)$.
Update only $\eta$ along the labelled exchange path, keeping
$\gamma$ fixed. Thus $u$ reaches its requested load, all other loads on $N(s)$
remain unchanged, and the invariant is preserved.
Each exchange brings one more vertex of $N(s)$ to its prescribed load,
without changing the loads at other vertices of $N(s)$.
Thus, after at most $|N(s)|$ exchanges, we obtain a balanced assignment
$\alpha_c$ with load $c_v$ at every $v\in N(s)$.

\medskip
\noindent\emph{Statement~2.}
Put $k=|N(s)|$. 
Order $v_1,\ldots,v_k$ by nondecreasing $a_v$, breaking ties
by nondecreasing $b_v$.
This also orders the $b_v$ nondecreasingly: if $a_u<a_v$,
Lemma~\ref{lem:-align-extremes}~(\ref{item:align-extremes}) and integrality give
\(b_u\le a_u+1\le a_v\le b_v\).
Fix a balanced assignment $\varepsilon$ with load vector $\vect{b}^{\varepsilon}$, and let $z_1\le\cdots\le z_k$ be its sorted loads on $N(s)$.
Keep $\varepsilon$ fixed throughout both comparisons below.

For the lower bound, let $\eta$ be a copy of $\delta$ and write
$\vect{b}^{\eta}$ for its load vector.
The construction in the proof of Lemma~\ref{lem:-align-extremes}~(\ref{item:align-extremes}) preserves the
sorted loads of $\beta$ on $N(s)$.
Thus, by Lemma~\ref{lem:-align-extremes}~(\ref{item:extreme-assignments}),
$\delta$ also minimises the total load on $N(s)$ among
balanced assignments.

If $b_u^{\eta}>b_u^{\varepsilon}$ for some $u\in N(s)$, apply
Claim~\ref{claim:-balanced-exchange} to
$\vect{b}^{\eta}\text{ and }\vect{b}^{\varepsilon}$, in that order.
It gives a balanced load vector
${\vect{b}^{\eta}-\vect{e}_u+\vect{e}_w}$ for some $w$ with
$b_w^{\eta}<b_w^{\varepsilon}$.
Replace $\eta$ by a balanced assignment realising the exchanged load vector.
The vertex $w$ must lie in $N(s)$; otherwise, this exchange
would decrease the total load on $N(s)$ below its minimum.
The proof of Claim~\ref{claim:-balanced-exchange} shows that the
exchange swaps the loads at $u$ and $w$ and makes both agree
with $\varepsilon$.
It therefore preserves the sorted loads
$a_{v_1},\ldots,a_{v_k}$ and removes two load disagreements
with $\varepsilon$.
Repeating this step eventually gives
$b_v^{\eta}\le b_v^{\varepsilon}$ for every $v\in N(s)$.
Sorting these inequalities yields $a_{v_i}\le z_i$.

For the upper bound, let $\eta$ be a copy of $\gamma$. Thus
$b_v^{\eta}=b_v$ for every $v\in N(s)$.
This initial assignment maximises the total load on $N(s)$
by Lemma~\ref{lem:-align-extremes}~(\ref{item:extreme-assignments}).
If $b_u^{\eta}<b_u^{\varepsilon}$ for some $u\in N(s)$, apply
Claim~\ref{claim:-balanced-exchange} to
${\vect{b}^{\varepsilon}\text{ and }\vect{b}^{\eta}}$, in that order.
It gives a balanced load vector
${\vect{b}^{\eta}+\vect{e}_u-\vect{e}_w}$ for some $w$ with
${b_w^{\eta}>b_w^{\varepsilon}}$.
Replace $\eta$ by a balanced assignment realising this exchanged vector.
Here $w$ must lie in $N(s)$, since otherwise the total load
on $N(s)$ would exceed its maximum.
By the same exchange lemma, this step swaps two loads
within $N(s)$ and removes two load disagreements with $\varepsilon$.
Thus the sorted loads remain $b_{v_1},\ldots,b_{v_k}$,
and the process ends with ${b_v^{\eta}\ge b_v^{\varepsilon}}$ for every $v\in N(s)$.
Sorting gives $z_i\le b_{v_i}$.

Combining the two bounds, we obtain \(a_{v_i}\le z_i\le b_{v_i}\) for \(1\le i\le k\).
Applying Statement~1 with $c_{v_i}=z_i$ gives a balanced assignment with load $z_i$ at each $v_i$, and hence the same sorted loads on $N(s)$ as $\varepsilon$.

\medskip
\noindent \emph{Construction and running time.}
The construction for Statement~1 starts with $\delta$ and keeps
$\gamma$ fixed. Both assignments are available, so each of the at most
$|N(s)|$ exchanges takes $O(n^2)$ time by the proof of
Claim~\ref{claim:-balanced-exchange}. Thus constructing $\alpha_c$
takes $O(n^3)$ time. The comparisons with $\varepsilon$ in Statement~2
only establish existence and need not be performed by the algorithm.
Sorting the loads of $\delta$ gives the common sorted clique-load
list in $O(n\log n)$ time by Claim~\ref{claim:properties-balanced-load-vector}~(\ref{item:-balanced-sorted-loads}).
Computing $\beta$, $\gamma$ and $\delta$ takes $O(n^4)$ time by
Lemma~\ref{lem:-align-extremes}, which dominates the total running time.
\end{proof}

\subsubsection{Proof of Claim~\ref{claim:-greedy-roots}}
\label{subsubsec:proof-greedy-roots}

\claimGreedyRoots*

\begin{proof}
We first show that the greedy loads are non-increasing. If the greedy rule selects $r_{j+1}$
at step $j+1$, that neighbour was also eligible at step $j$. Therefore,
\[
 g_{j+1}
 =\min\{b_{r_{j+1}},t-j-1\}
 \le \min\{b_{r_{j+1}},t-j\}
 \le g_j.
\]
The last inequality follows because the greedy rule chose the
largest available load at step $j$. Also,
$g_j=\min\{b_{r_j},t-j\}\le t-j$.

\smallskip\noindent\emph{Induction statement.}
Let ${\mathcal L_0}=((v_1,z_1),\ldots,(v_d,z_d))$ be the original list
satisfying the hypotheses of the claim.
We prove by induction on $j$, for $0\le j\le d$,
that the first $j$ greedy choices exist and satisfy
$g_i\ge z_i$ for $1\le i\le j$. We also prove that the remaining
$d-j$ positions can be filled with distinct roots from
$N(s)\setminus\{r_1,\ldots,r_j\}$, giving the root in position $i$
load $z_i$ for $j<i\le d$. Together with the first $j$ greedy
choices, these roots form a list ${\mathcal L_j}$ with loads
\(g_1,\ldots,g_j,z_{j+1},\ldots,z_d\).
Each load in ${\mathcal L_j}$ lies in the {allowed-load set} of the root at that position.
The loads are non-increasing, and the load at position $i$ is at
most $t-i$. For $j<d$, the root in position $j+1$ of ${\mathcal L_j}$
will be eligible at the next greedy step.

\smallskip\noindent\emph{Base case ($j=0$).}
No greedy choices are required. The original list ${\mathcal L_0}$
has distinct roots with allowed loads $z_1\ge\cdots\ge z_d$
satisfying $z_i\le t-i$ for every $1\le i\le d$.
Thus the induction statement holds for $j=0$.

\smallskip\noindent\emph{Inductive step.}
Let $1\le j\le d$ and assume the statement holds for $j-1$.
By the induction hypothesis, let ${\mathcal L_{j-1}}$ be a list of $d$
distinct roots whose first $j-1$ pairs are
$(r_1,g_1),\ldots,(r_{j-1},g_{j-1})$ and whose remaining
positions have loads $z_j,\ldots,z_d$.
Let $u$ be the root in position $j$ of ${\mathcal L_{j-1}}$.
The root $u$ is distinct from $r_1,\ldots,r_{j-1}$ and satisfies
$a_u\le z_j\le t-j$. Thus $u$ is eligible at step $j$, so the
greedy rule can make its $j$-th selection. Since $u$ can take
load $z_j$, the greedy choice has load $g_j\ge z_j$.

We construct ${\mathcal L_j}$ from ${\mathcal L_{j-1}}$ by placing $(r_j,g_j)$
in position $j$. The root $r_j$ is not among the first $j-1$
greedy roots, so it cannot occur before position $j$ in ${\mathcal L_{j-1}}$.
The two cases depend on where $r_j$ occurs in ${\mathcal L_{j-1}}$.

\smallskip\noindent
\emph{Case 1: $r_j=u$ or $r_j$ does not occur as a root
in ${\mathcal L_{j-1}}$.}
Obtain ${\mathcal L_j}$ by replacing the pair $(u,z_j)$ in position $j$
of ${\mathcal L_{j-1}}$ by $(r_j,g_j)$. Keep every other entry unchanged.
The roots in ${\mathcal L_j}$ remain distinct.

\smallskip\noindent
\emph{Case 2: $r_j$ occurs at a later position in ${\mathcal L_{j-1}}$.}
Let that position be $k>j$. The pair there is $(r_j,z_k)$.
Construct ${\mathcal L_j}$ by making the following two replacements:
\[
\begin{array}{c|cc}
 & {\mathcal L_{j-1}} & {\mathcal L_j}\\
\text{position }j & (u,z_j) & (r_j,g_j)\\
\text{position }k & (r_j,z_k) & (u,z_k)
\end{array}
\]
Keep every other entry unchanged. The roots in ${\mathcal L_j}$ remain
distinct, and the load at position $k$ remains $z_k$.
We must show that $z_k\in{L_u}$. Since $k>j$, the original
load order gives $z_k\le z_j$. The root $u$ has allowed load
$z_j$ in ${\mathcal L_{j-1}}$, so
\(a_u\le z_j\le b_u\).
Thus $z_k\le b_u$ already holds. It remains to prove
$z_k\ge a_u$. We consider the two possibilities for
$g_j\ge z_j$.

Suppose $g_j>z_j$. The greedy rule chooses
$g_j\in L_{r_j}$.
In Case 2, the root $r_j$ has load $z_k$ in ${\mathcal L_{j-1}}$,
so the induction hypothesis gives
$z_k\in L_{r_j}$.
This is the second place in the greedy argument where the consecutive-values property is essential.
Any two loads in this set differ by at most one, so
$z_k\ge g_j-1$. Since the loads are integers,
$g_j>z_j$ also gives $g_j-1\ge z_j$. Therefore,
\(z_k\ge g_j-1\ge z_j\).
Together with $z_k\le z_j$, this gives $z_k=z_j$.
Hence $z_k\ge a_u$.

If $g_j=z_j$, the largest load that $u$ can offer at step $j$
satisfies
\(\min\{b_u,t-j\}\ge z_j=g_j\).
It cannot exceed $g_j$, since the greedy rule chose the
largest load among all eligible roots. Thus $u$ and $r_j$
offer the same maximum load. The tie rule selects the root
with the larger lower endpoint, so $a_{r_j}\ge a_u$.
Since $z_k$ is allowed for $r_j$ in ${\mathcal L_{j-1}}$,
\(z_k\ge a_{r_j}\ge a_u\).
This proves that $z_k$ is allowed for $u$ in both subcases.

In either case, ${\mathcal L_j}$ contains $d$ distinct roots, and its first
$j$ pairs are the greedy choices. At position $j$, the greedy
rule guarantees that $g_j\in L_{r_j}$ and $g_j\le t-j$.

In Case 2, position $k$ now contains $(u,z_k)$. We have proved
that $z_k\in{L_u}$. The inequality $z_k\le t-k$ follows
from the induction hypothesis for ${\mathcal L_{j-1}}$, since the load
at position $k$ has not changed.

All other pairs are unchanged from ${\mathcal L_{j-1}}$. At each such
position $i$, the load therefore remains within its root's allowed-load set and is at most $t-i$.

The loads before position $j$ are $g_1,\ldots,g_{j-1}$.
They are non-increasing and are all at least $g_j$, as proved
at the start of the proof. The loads after position $j$ are
$z_{j+1},\ldots,z_d$. They retain their original non-increasing
order, and each is at most $z_j\le g_j$. Therefore, placing
$g_j$ between these two parts preserves the non-increasing
order of the entire list ${\mathcal L_j}$.

We have shown that the $j$-th greedy choice exists,
that $g_j\ge z_j$, and that ${\mathcal L_j}$ satisfies all the required
conditions. This completes the inductive step.

Taking $j=d$ proves that the full greedy sequence contains at
least $d$ roots and satisfies $g_i\ge z_i$ for every $1\le i\le d$.
\end{proof}

\FloatBarrier
\Needspace{9\baselineskip}
% !TEX root = ./main.tex
\section{\texorpdfstring{\NP}{NP}-completeness on Interval Graphs}
\label{sec:interval-graphs}

We prove the following result.

\begin{theorem}
\label{thm:interval-NP}
\TB\ is \NP-complete on interval graphs $G$ even when the source $s$ is
universal, $G-s$ is a disjoint union of paths, and $G$ has feedback
vertex set number one, pathwidth two, and diameter two.
\end{theorem}

We adapt the reduction of Egami et al.~\cite[Section~3.1]{DBLP:conf/mfcs/EgamiGHKLMNOV025}
for cactus graphs. Here the source can call any vertex of a path, allowing
the message to spread in both directions. We choose the path sizes so
that every broadcast finishing within $t$ rounds uses exactly two source
calls on each target path.

\defproblem{\textsc{Numerical Matching with Target Sums} (\textsc{NMTS})}{Three
sets $A=\{a_i:i\in[m]\}$, $B=\{b_i:i\in[m]\}$ and $C=\{c_i:i\in[m]\}$,
each containing $m\ge 1$ positive integers, with
$\sum_{i=1}^m a_i+\sum_{i=1}^m b_i=\sum_{i=1}^m c_i$.}{Can the $3m$ numbers
be partitioned into $m$ triples $(a,b,c)\in A\times B\times C$ with $a+b=c$?}

\Needspace{6\baselineskip}
\begin{lemma}\label{lem:nmts-structured}
\textnormal{\textsc{NMTS}} is strongly \NP-hard even when
\begin{enumerate}[(i)]
\item all $3m$ integers are even and pairwise distinct,
\item $\max(A\cup B)<\min(C)$, and
\item\label{item:separation} whenever $u,v\in A\cup B$ and $u+v\in C$,
one of $u,v$ belongs to $A$ and the other to $B$.
\end{enumerate}
\end{lemma}

\begin{proof}
We start from the \NP-complete restriction of \textsc{NMTS} that
Egami et al.~\cite[Section~3, p.~42:6]{DBLP:conf/mfcs/EgamiGHKLMNOV025}
derive from the result of Hulett, Will and
Woeginger~\cite[Appendix, Corollary~8]{hulett2008multigraph} for distinct integers.
The three sets are disjoint and the integers are given in unary.
The elements of $A$ are even and those of $B\cup C$ are odd.

Let $M=\max(A\cup B\cup C)$. Form $A',B',C'$ by replacing each
$a\in A$, $b\in B$ and $c\in C$, respectively, by
\[
  a'=2(a+M),\qquad b'=2(b+3M),\qquad c'=2(c+4M).
\]
The sum condition is preserved since each side is doubled and
increased by $8mM$. Moreover, $a'+b'=c'$ if and only if $a+b=c$,
so the transformation preserves matchings in both directions.

Each map is injective and produces even integers. The three ranges
$(2M,4M]$, $(6M,8M]$ and $(8M,10M]$ are disjoint and ordered,
giving (i) and (ii). Two elements of $A'$ sum to at most $8M$,
whereas two elements of $B'$ sum to more than $12M$. Neither sum
lies in $C'$, proving (iii). All output numbers are at most $10M$,
so the transformation takes polynomial time even in unary.
\end{proof}

\begin{proof}[Proof of Theorem~\ref{thm:interval-NP}]
An ordered broadcast tree as in Section~\ref{sec:prelims} provides a
polynomial-size certificate verifiable in polynomial time. Thus
\TB\ belongs to \NP.

For hardness, take an instance $(A,B,C)$ of \textsc{NMTS} with unary
integers satisfying the conditions of Lemma~\ref{lem:nmts-structured}.
Set the deadline $t=\tfrac{1}{2}\min(C)$.
As all integers are even and $\max(A \cup B) < \min(C)$, we have
$a_i, b_j \le \max(A \cup B) \le \min(C) - 2 = 2t - 2$ and
$c_k \ge \min(C) = 2t$ for all $i, j, k$.
Let $R=\{a/2:a\in A\}\cup\{b/2:b\in B\}$. Then $R\subseteq[t-1]$
and $|R|=2m$ by distinctness. In particular, $t\ge 2m+1$.

\smallskip\noindent\emph{Construction.}
We build $G$ from pairwise disjoint paths and a universal source.
\begin{itemize}
\item For every $c_k\in C$, add a \emph{target path} $P_k$ on $c_k$ vertices.
\item For every $r\in[t-1]\setminus R$, add a \emph{filler path} $Q_r$
on $2r$ vertices.
\item Add an isolated vertex $w_0$.
\item Add the source $s$ and join it to every other vertex.
\end{itemize}
Output the instance $(G,s,t)$. The vertex $w_0$ accounts for the last
round, when a vertex called by $s$ has no time to make calls of its own.

To obtain an interval representation of $G$, represent each component
of $G-s$ in a separate region of the real line. For each path, place
closed unit intervals in path order so that two distinct intervals
intersect exactly when their vertices are consecutive. Give $w_0$ a
single interval in its own region. One interval spanning all the regions
represents $s$.

We also verify the three structural bounds in the theorem.  Deleting
$s$ leaves a forest, so the feedback vertex set number is at most one.  For
each path component with vertices $v_1,\ldots,v_h$ in path order, take the
bags $\{s,v_i,v_{i+1}\}$ for $i\in[h-1]$, in this order. Concatenate these
bag sequences over all nontrivial paths and append the bag $\{s,w_0\}$.
This is a path decomposition of width at most two.  Finally, because $s$ is
universal, every two vertices are at distance at most two.  The graph contains
a triangle consisting of $s$ and two consecutive vertices of a target path,
and $w_0$ is nonadjacent to every target-path vertex.  Hence the feedback
vertex set number is exactly one, the pathwidth is exactly two, and the
diameter is exactly two.

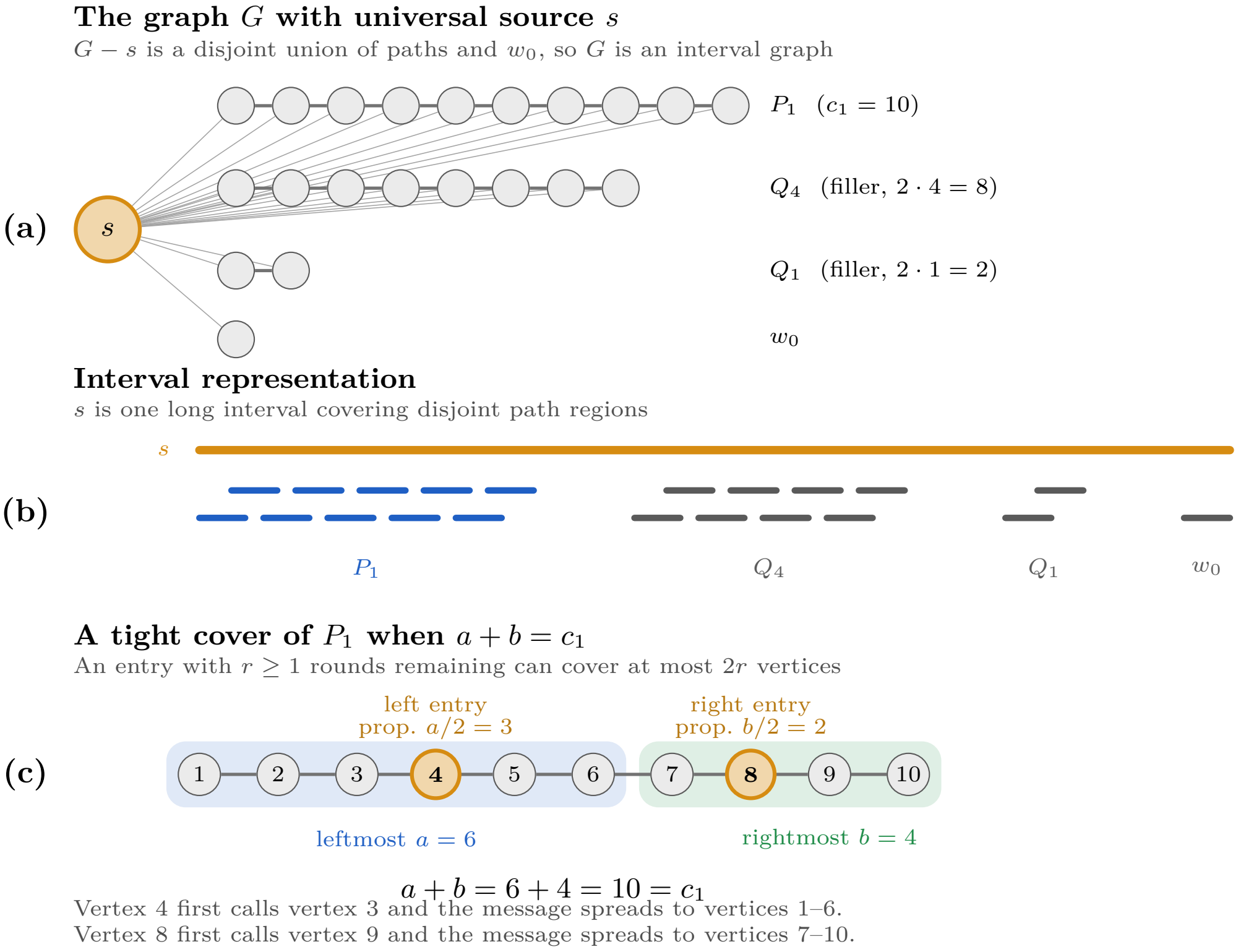
Figure~\ref{fig:interval-hardness} illustrates the construction, its interval
representation and a broadcast that meets the deadline.
% ============================================================================
% Figure: NP-hardness reduction (structured NMTS -> TB) on interval graphs.
%
% REQUIREMENTS (loaded by preamble.tex):
%     \usetikzlibrary{positioning,arrows.meta,fit,backgrounds}
% xcolor (svgnames) and graphicx are already loaded in your preamble.
%
% USAGE: \input{fig-interval-hardness} inside the proof of
% Theorem~\ref{thm:interval-NP}, near the construction.
% ============================================================================

% colours for the construction and the two entry segments
\definecolor{rcol}{RGB}{31,95,196}   % blue  (leftmost a vertices)
\definecolor{lcol}{RGB}{30,140,72}   % green (rightmost b vertices)
\definecolor{scol}{RGB}{214,140,18}  % orange (source / entries)
\definecolor{ncol}{RGB}{90,90,90}    % neutral path nodes / fillers

\begin{figure}[!htbp]
\centering
\resizebox{0.95\textwidth}{!}{%
\begin{tikzpicture}[
  pnode/.style={circle,draw=ncol,fill=ncol!12,minimum size=4mm,inner sep=0pt},
  cnode/.style={circle,draw=ncol,fill=ncol!12,minimum size=4.6mm,inner sep=0pt,font=\scriptsize},
  entry/.style={circle,draw=scol,fill=scol!35,very thick,minimum size=5.2mm,inner sep=0pt,font=\scriptsize\bfseries},
  snode/.style={circle,draw=scol,fill=scol!35,very thick,minimum size=7mm,inner sep=0pt,font=\small},
  sedge/.style={ncol!55,line width=0.3pt},
  pedge/.style={ncol!85,line width=1pt},
  ptitle/.style={font=\small\bfseries,anchor=west},
  sub/.style={font=\scriptsize,anchor=west,text=black!70},
  plab/.style={font=\bfseries}
]

% ---- PANEL (a): the graph G ----------------------------------------------
\begin{scope}[yshift=0cm]
  \node[plab] at (-1.9,-1.35) {(a)};
  \node[ptitle] at (-1.5,0.95) {The graph $G$ with universal source $s$};
  \node[sub]    at (-1.5,0.6)
    {$G-s$ is a disjoint union of paths and $w_0$, so $G$ is an interval graph};
  \node[snode] (s) at (-1.0,-1.35) {$s$};
  \foreach \i in {1,...,10}{\pgfmathsetmacro{\xx}{0.4+(\i-1)*0.6}
     \node[pnode] (P\i) at (\xx,0) {};}
  \foreach \i [evaluate=\i as \j using int(\i+1)] in {1,...,9}{\draw[pedge] (P\i)--(P\j);}
  \node[font=\scriptsize,anchor=west] at (6.1,0) {$P_1$ \ ($c_1=10$)};
  \foreach \i in {1,...,8}{\pgfmathsetmacro{\xx}{0.4+(\i-1)*0.6}
     \node[pnode] (F\i) at (\xx,-0.9) {};}
  \foreach \i [evaluate=\i as \j using int(\i+1)] in {1,...,7}{\draw[pedge] (F\i)--(F\j);}
  \node[font=\scriptsize,anchor=west] at (6.1,-0.9) {$Q_4$ \ (filler, $2\cdot4=8$)};
  \foreach \i in {1,2}{\pgfmathsetmacro{\xx}{0.4+(\i-1)*0.6}
     \node[pnode] (G\i) at (\xx,-1.8) {};}
  \draw[pedge] (G1)--(G2);
  \node[font=\scriptsize,anchor=west] at (6.1,-1.8) {$Q_1$ \ (filler, $2\cdot1=2$)};
  \node[pnode] (W) at (0.4,-2.55) {};
  \node[font=\scriptsize,anchor=west] at (6.1,-2.55) {$w_0$};
  \begin{scope}[on background layer]
    \foreach \n in {P1,P2,P3,P4,P5,P6,P7,P8,P9,P10,F1,F2,F3,F4,F5,F6,F7,F8,G1,G2,W}{
       \draw[sedge] (s)--(\n);}
  \end{scope}
\end{scope}

% ---- PANEL (b): interval representation ----------------------------------
\begin{scope}[yshift=-4.5cm]
  \node[plab] at (-1.9,0.05) {(b)};
  \node[ptitle] at (-1.5,1.5) {Interval representation};
  \node[sub]    at (-1.5,1.17)
    {$s$ is one long interval covering disjoint path regions};
  \begin{scope}[xscale=0.5]
    \foreach \i in {0,...,9}{\pgfmathsetmacro{\x}{\i*0.7}\pgfmathsetmacro{\yy}{0.30*mod(\i,2)}
       \draw[rcol,line width=2pt,line cap=round] (\x,\yy)--(\x+1.0,\yy);}
    \node[font=\scriptsize,rcol] at (3.65,-0.55) {$P_1$};
    \foreach \i in {0,...,7}{\pgfmathsetmacro{\x}{9.5+\i*0.7}\pgfmathsetmacro{\yy}{0.30*mod(\i,2)}
       \draw[ncol,line width=2pt,line cap=round] (\x,\yy)--(\x+1.0,\yy);}
    \node[font=\scriptsize,ncol] at (12.45,-0.55) {$Q_4$};
    \foreach \i in {0,1}{\pgfmathsetmacro{\x}{17.6+\i*0.7}\pgfmathsetmacro{\yy}{0.30*mod(\i,2)}
       \draw[ncol,line width=2pt,line cap=round] (\x,\yy)--(\x+1.0,\yy);}
    \node[font=\scriptsize,ncol] at (18.45,-0.55) {$Q_1$};
    \draw[ncol,line width=2pt,line cap=round] (21.5,0)--(22.5,0);
    \node[font=\scriptsize,ncol] at (22.0,-0.55) {$w_0$};
    \draw[scol,line width=2.6pt,line cap=round] (0,0.74)--(22.5,0.74);
    \node[font=\scriptsize,scol,anchor=east] at (-0.4,0.74) {$s$};
  \end{scope}
\end{scope}

% ---- PANEL (c): entry coverage on P_1  (a + b = c) ------------------------
\begin{scope}[yshift=-7.3cm]
  \node[plab] at (-1.9,0) {(c)};
  \node[ptitle] at (-1.5,1.5) {A tight cover of $P_1$ when $a+b=c_1$};
  \node[sub]    at (-1.5,1.17)
    {An entry with $r\geq1$ rounds remaining can cover at most $2r$ vertices};
  \foreach \i in {1,...,10}{\pgfmathsetmacro{\xx}{(\i-1)*0.86}
     \node[cnode] (C\i) at (\xx,0) {\i};}
  \foreach \i [evaluate=\i as \j using int(\i+1)] in {1,...,9}{\draw[pedge] (C\i)--(C\j);}
  \node[entry] (C4) at (3*0.86,0) {4};
  \node[entry] (C8) at (7*0.86,0) {8};
  \begin{scope}[on background layer]
    \node[fill=rcol!14,rounded corners=6pt,fit=(C1)(C6),inner sep=3.5pt] {};
    \node[fill=lcol!14,rounded corners=6pt,fit=(C7)(C10),inner sep=3.5pt] {};
  \end{scope}
  \node[font=\scriptsize,scol!85!black,align=center] at (3*0.86,0.62)
       {left entry\\[-1pt]prop.\ $a/2=3$};
  \node[font=\scriptsize,scol!85!black,align=center] at (7*0.86,0.62)
       {right entry\\[-1pt]prop.\ $b/2=2$};
  \node[font=\scriptsize,rcol,align=center] at (2.5*0.86,-0.7) {leftmost $a=6$};
  \node[font=\scriptsize,lcol,align=center] at (8.0*0.86,-0.7) {rightmost $b=4$};
  \node[font=\small,align=center] at (4.5*0.86,-1.25) {$a+b=6+4=10=c_1$};
  % ---- meaning of a/2, b/2, then the schedule as a table ----
  \node[sub,align=left] at (-1.5,-1.62)
    {Vertex $4$ first calls vertex $3$ and the message spreads to vertices $1$--$6$.\\
     Vertex $8$ first calls vertex $9$ and the message spreads to vertices $7$--$10$.};
  \node[ptitle,scale=0.8,anchor=west] at (-1.5,-2.14) {Calls made by $s$ in the five rounds};
  \node[sub] at (-1.5,-2.42) {propagation time $r=t-\text{round}=5-\text{round}$};
  \node[font=\scriptsize\bfseries,anchor=west] at (-1.5,-2.80) {round};
  \node[font=\scriptsize\bfseries,anchor=west] at (-0.35,-2.80) {$s$ informs};
  \node[font=\scriptsize\bfseries,anchor=west] at (2.6,-2.80) {prop. time $r$};
  \node[font=\scriptsize\bfseries,anchor=west] at (4.85,-2.80) {tight capacity};
  \draw[gray!45,line width=0.4pt] (-1.62,-2.96)--(6.6,-2.96);
  \foreach \yy/\rd/\who/\rr/\rc/\cl in {%
      -3.18/1/{vertex $5$ of $Q_4$}/{$4$}/{$8$}/black,
      -3.44/2/{vertex $4$ of $P_1$}/{$3=\tfrac{a}{2}$}/{$6=a$}/rcol,
      -3.70/3/{vertex $8$ of $P_1$}/{$2=\tfrac{b}{2}$}/{$4=b$}/lcol,
      -3.96/4/{vertex $2$ of $Q_1$}/{$1$}/{$2$}/black,
      -4.22/5/{$w_0$}/{$0$}/{$1$}/black}{
    \node[font=\scriptsize,anchor=west] at (-1.5,\yy) {\rd};
    \node[font=\scriptsize,anchor=west] at (-0.35,\yy) {\who};
    \node[font=\scriptsize,anchor=west] at (2.6,\yy) {\rr};
    \node[font=\scriptsize,\cl,anchor=west] at (4.85,\yy) {\rc};
  }
  \draw[gray!45,line width=0.4pt] (-1.62,-4.38)--(6.6,-4.38);
\end{scope}

\end{tikzpicture}%
}
\caption{The reduction in Theorem~\ref{thm:interval-NP} for $A=\{6\}$,
$B=\{4\}$ and $C=\{10\}$, with deadline $t=5$.
\textbf{(a)}~Deleting $s$ leaves the target path $P_1$, the fillers
$Q_4$ and $Q_1$, and $w_0$. Number the vertices of each path from
left to right starting at $1$.
\textbf{(b)}~The interval for $s$ meets every other interval.
\textbf{(c)}~The entries at vertices $4$ and $8$ of $P_1$ have three
and two rounds remaining, respectively. Their subtrees cover the
disjoint segments of six and four vertices shown above.}
\label{fig:interval-hardness}
\end{figure}

\smallskip\noindent\emph{Vertex count.}
Since $\sum_{k}c_k=\sum_{a\in A}a+\sum_{b\in B}b=\sum_{r\in R}2r$, we have
\begin{equation}
 |V(G)\setminus\{s\}|=\sum_{r\in R}2r+\sum_{r\in[t-1]\setminus R}2r+1
 = \sum_{r=1}^{t-1}2r+1=t(t-1)+1.
\label{eq:interval-count}
\end{equation}
Thus $G$ has $O(t^2)$ vertices and edges, since $G-s$ is a forest.
The unary input has length at least $\min(C)=2t$, so we can construct
$(G,s,t)$ in polynomial time.

\smallskip\noindent\emph{Capacity of the source.}
Consider any protocol that informs all vertices by round $t$.
Delete the root $s$ from its broadcast tree. Each resulting subtree
is rooted at a vertex that was informed directly by $s$, and it is contained
in one component of $G-s$.  We call its root an \emph{entry}.  If $s$ informs
an entry $v$ in round $\rho$, then its \emph{propagation time} is
$r=t-\rho$, the number of rounds remaining after $v$ becomes informed.

We bound the number of vertices that can belong to the subtree rooted at $v$.
If $r=0$, this subtree contains only $v$.  Suppose that $r\ge1$.  In the first
remaining round, only $v$ is informed in its subtree, so at most one new vertex
can be informed.  The subtree is a connected subgraph of a component of
$G-s$, hence a path segment.  In every later round, its informed segment can
grow by at most one vertex at each end. Thus, by the deadline, the subtree contains at most
$1+1+2(r-1)=2r$ vertices.  Consequently, an entry with propagation time
$r$ accounts for at most
$\max\{1,2r\}$ vertices of $G-s$.

As $s$ informs at most one entry per round over the rounds $1, \ldots, t$, the
entries have pairwise distinct propagation times, all lying in
$\{0, 1, \ldots, t-1\}$.
Therefore the total number of vertices other than $s$ that can be informed is
at most
\begin{equation}
1 + \sum_{r=1}^{t-1} 2r = t(t-1) + 1 .
\label{eq:interval-capacity}
\end{equation}

To attain the bound of $2r$ vertices for a single entry with $r\ge1$,
choose a vertex of a $2r$-vertex segment whose distances from the two
ends are $r$ and $r-1$. In the first remaining
round, the entry calls towards the end at distance $r$. In each subsequent
round, the two informed fronts advance in opposite directions.  After $r$
rounds, the fronts have advanced $r$ and $r-1$ edges, respectively, so all
$2r$ vertices are informed.

\smallskip\noindent
We claim $(A,B,C)$ is a \yes-instance of \textnormal{\textsc{NMTS}} if and only if
$(G, s, t)$ is a \yes-instance of \TB.

\smallskip\noindent$(\Rightarrow)$
Suppose the triples $(a_i, b_j, c_k)$ with $a_i + b_j = c_k$ form a solution.
We specify one vertex that $s$ calls in each round, or equivalently one entry
for each propagation time in $\{0,1,\ldots,t-1\}$.  For every solution triple
$(a_i,b_j,c_k)$, use two entries in $P_k$. Place the left entry at distance
$a_i/2$ from the left end and give it propagation time $a_i/2$. Place the
right entry at distance $b_j/2$ from the right end and give it propagation
time $b_j/2$. By the path schedule described above, the left entry covers
the leftmost $a_i$ vertices and the right entry covers the rightmost $b_j$ vertices. These two
segments are disjoint and together contain all
$c_k=a_i+b_j$ vertices of $P_k$.

For every $r\in[t-1]\setminus R$, use one entry with
propagation time $r$ in $Q_r$, placed at distance $r$ from one end.  The same
path schedule informs all $2r$ vertices of $Q_r$.  Finally, the entry with
propagation time $0$ is the vertex $w_0$.
Because the triples partition $A$, $B$, $C$, every value of
$R$ is used exactly once as a propagation time, so together
with $w_0$ and the fillers each propagation time in $\{0, \ldots, t-1\}$ is used
exactly once.  The entry with propagation time $r$ is called by $s$ in round
$t-r$.  Hence $s$ makes exactly one call in every round, and every vertex is
informed by the end of round $t$.

\smallskip\noindent$(\Leftarrow)$
Suppose $(G, s, t)$ admits a protocol informing all vertices within $t$ rounds.
By \eqref{eq:interval-count} the graph has exactly $t(t-1)+1$ vertices
besides $s$, matching the capacity bound in \eqref{eq:interval-capacity}.
Every round contributes a positive term to this bound. If $s$ skipped
a round or any entry covered fewer vertices than its capacity, the
disjoint entry subtrees could not cover $G-s$. Thus the entries use
every propagation time in $\{0,1,\ldots,t-1\}$ exactly once, and each
entry attains its capacity.

We count how the $t$ entries are distributed among the components of $G - s$.
The component $w_0$ needs at least one entry.
Each filler $Q_r$ needs at least one entry.
Each path $P_k$ needs at least two entries, because a single entry informs at most
$2(t-1) = 2t - 2 < 2t \le c_k$ vertices, fewer than the $c_k$ vertices of $P_k$.
Counting $w_0$, the $m$ target paths and the $(t-1)-2m$ fillers,
we need at least
$1 + 2m + \bigl((t-1) - 2m\bigr) = t$ entries.
As exactly $t$ entries are available, $w_0$ and
each $Q_r$ receive exactly one entry, and each $P_k$ receives exactly two.

Now we identify the propagation times.
The single entry of $w_0$ accounts for only one vertex.  Since every entry
attains its individual capacity, this entry must have propagation time $0$.
The single entry of a filler $Q_r$ has positive propagation time $r'$
and covers all $2r$ vertices. Tightness gives $2r'=2r$, so $r'=r$.
The remaining propagation times are exactly the $2m$ values of $R$,
two per target path.
If $P_k$ receives entries with propagation times $r_1,r_2\in R$,
then by tightness they inform exactly $2r_1$ and $2r_2$ vertices without
overlap, so $2r_1 + 2r_2 = c_k$.
Writing $u = 2r_1$ and $v = 2r_2$, we have $u, v \in A \cup B$ and
$u + v = c_k \in C$. By property~(\ref{item:separation}) of
Lemma~\ref{lem:nmts-structured}, one of $u, v$ lies in $A$ and the other in $B$.
Thus each $P_k$ yields a valid triple, and since every value of
$R$ is used exactly once, these triples partition $A$, $B$,
and $C$.
Hence $(A,B,C)$ is a \yes-instance of \textnormal{\textsc{NMTS}}.
\end{proof}

\FloatBarrier
% !TEX root = ./main.tex
\section{Conclusion}
\label{sec:conclusion}
We resolve the question of Jansen and
M{\"u}ller~\cite{DBLP:journals/tcs/JansenM95} by giving an $O(n^4)$-time
algorithm for single-source \TB\ on split graphs
(Theorem~\ref{thm:intro-split}).

On interval graphs, \TB\ remains \NP-complete even with a single
universal source whose deletion leaves a disjoint union of paths
(Theorem~\ref{thm:interval-NP}). The graphs in our reduction have
feedback vertex set number one, pathwidth two, and diameter two.
Together, these results give the example sought by
Galby et al.~\cite[Section~8]{DBLP:journals/algorithmica/GalbyMSST24}.
A natural direction for future work is to explore whether our
algorithm extends to other subclasses of chordal graphs.
Our hardness result for interval graphs also leaves open whether
\TB\ is polynomial-time solvable on \emph{proper interval graphs}.

\clearpage
\pdfbookmark[1]{References}{wg-references}
\wgBibliography
\end{document}